\documentclass[12pt,onecolumn]{IEEEtran}

\usepackage[utf8]{inputenc}
\usepackage[T1]{fontenc}

\usepackage{amsmath,amssymb,amsthm,mathtools,bm}
\usepackage{bbm,latexsym}
\usepackage{float}
\usepackage{graphicx,epic,eepic,epsfig}
\usepackage{xcolor}

\usepackage{enumerate,enumitem}
\usepackage{cite,booktabs,tabularx}
\usepackage{verbatim,microtype,lipsum}
\usepackage{tcolorbox}
\tcbuselibrary{breakable}
\usepackage{amsmath}
\allowdisplaybreaks[4]
\usepackage[
colorlinks=true,
linkcolor=blue,
anchorcolor=blue,
citecolor=red
]{hyperref}

\allowdisplaybreaks[4]
\theoremstyle{plain}
\newtheorem{theorem}{Theorem}[section]

\newtheorem{lemma}[theorem]{Lemma}
\newtheorem{proposition}[theorem]{Proposition}
\newtheorem{corollary}[theorem]{Corollary}

\theoremstyle{definition}
\newtheorem{definition}[theorem]{Definition}

\theoremstyle{remark}

\title{
Quantum Channel Simulation:\\Exact Strong Converse Exponent and an Explicit Uniform Protocol}
\author{Zhiwen Lin\textsuperscript{*}, 
Shi-Bing Li\textsuperscript{$\dagger$}, 
and Ke Li\textsuperscript{$\ddagger$}\\[0.5em]
	{\normalsize Institute for Advanced Study in Mathematics,}\\
	{\normalsize Harbin Institute of Technology, Harbin, Heilongjiang, 150001, China
}}
\hypersetup{
	pdftitle={Strong Converse Exponents via Quantum Convex Splitting},
	pdfauthor={}
}

\begin{document}
\maketitle
\renewcommand{\thefootnote}{\fnsymbol{footnote}}

\footnotetext[1]{\texttt{21b912029@stu.hit.edu.cn}}
\footnotetext[2]{\texttt{shibingli10@gmail.com}}
\footnotetext[3]{\texttt{carl.ke.lee@gmail.com}}

\begin{abstract}
We determine the exact strong-converse exponent for
entanglement-assisted simulation of arbitrary finite-dimensional
quantum channels using one-way classical communication,
characterizing the exponential decay of the optimal worst-input
squared fidelity below the communication threshold.
The exponent is given by a single-letter formula
in terms of the sandwiched R\'enyi channel mutual information
of orders $\frac12\le\alpha\le1$, thereby providing an operational
interpretation of this quantity.
Furthermore, for every blocklength, we construct a simulation
protocol that works uniformly for all inputs, and the
worst-input squared fidelity is exactly characterized by a
semidefinite program.
At any fixed communication rate, the protocol attains the
exact strong-converse exponent as the blocklength tends
to infinity.
\end{abstract}

\section{Introduction}
Quantum channel simulation concerns the minimum amount of noiseless communication required to reproduce a noisy quantum process.
The simulation must approximate the channel uniformly over all input states, including those entangled with an external reference.
It is the reverse of channel coding, in which a noisy channel is used to transmit information reliably.
With unlimited preshared entanglement, the quantum reverse Shannon theorem identifies the asymptotic classical communication cost of simulating a  channel $\mathcal N_{A\to B}$ with vanishing error as its channel mutual information $I(\mathcal N)$~\cite{BennettEtAl2014,BertaChristandlRenner2011}, equivalently its entanglement-assisted classical capacity by the entanglement-assisted classical channel coding theorem~\cite{BennettEtAl1999,Holevo2002}.
Quantum channel simulation provides an operational measure of the communication content of a quantum channel and, together with the channel coding theorem, reveals the reversibility of resource conversion.

Although the reverse Shannon theorem determines the threshold
for asymptotically faithful simulation, it does not by itself
describe the optimal performance when communication is insufficient.
At a fixed rate below $I(\mathcal N)$, the optimal simulation fidelity is known to vanish exponentially~\cite{BennettEtAl2014}.
The exact rate of this exponential decay, known as the strong converse exponent, quantifies how much fidelity can be retained at a given communication deficit.
This also naturally raises the question of how to construct a single explicit protocol that attains this exponent uniformly over all inputs.

Several developments have advanced our understanding of quantum
channel simulation. 
The reliability function has been determined for a range of rates above the communication threshold, with achievability
derived from the connection between quantum information
decoupling and state splitting~\cite{LiYao2025Reliability}.
The exact strong-converse exponent for quantum information
decoupling has also been characterized in terms of sandwiched
R\'enyi divergences of orders between $1/2$ and
$1$~\cite{LiYao2024}.
A minimax argument further connects channel simulation in
fidelity directly to quantum state splitting and yields tighter one-shot
bounds~\cite{CaoJainTomamichel2024}.
More generally, R\'enyi-entropy methods provide a systematic
approach to strong-converse bounds, clarifying how entropic
quantities limit the fidelity achievable in quantum
information-processing tasks~\cite{LeditzkyWildeDatta2016}.

For the strong-converse exponents of channel simulation, recent work has also made important progress.
For classical channels, exact strong-converse exponents have
been determined under total-variation distance and
R\'enyi divergence~\cite{OufkirEtAl2024Classical,LiLiYu2025}.
For classical--quantum channels, an exact characterization
has also been obtained for entanglement-assisted simulation
in worst-case purified distance~\cite{OufkirYaoBerta2026}.
These results do not extend directly to general quantum
channels, because the simulation must work uniformly
for inputs that may be entangled with a reference system
and across channel uses.
In a complementary approach, Oufkir, Fawzi, and Berta~\cite{OufkirFawziBerta2026} developed a
rounding method comparing non-signalling-assisted simulation
with entanglement-assisted protocols,
which implies that the two forms of assistance yield the same
strong-converse exponent for classical--quantum channels.
However, their bounds for general quantum channels do not
determine the exact exponent, because additive approximation
losses can overwhelm the exponentially small fidelity.
Although they also derive a multiplicative estimate, this additionally requires an exponentially larger message alphabet as the number of channel uses increases.
More recently, Li and Xu proved additivity of the sandwiched
R\'enyi mutual information of quantum channels for every
$\alpha\in[1/2,1)$, providing a basis for a single-letter
characterization. They also conjectured that this quantity
characterizes the strong-converse exponent of quantum
channel simulation~\cite{LiXu2026}.

In this work, we determine the strong-converse exponent for entanglement-assisted
simulation of quantum channels under worst-input squared
fidelity or, equivalently, channel purified distance.
At a classical communication rate $r$, we show that the strong converse exponent is
\begin{equation}\label{eq:intro-strong-converse}
	\sup_{\frac12\leq\alpha\le 1}
	\frac{1-\alpha}{\alpha}
	\bigl[\widetilde{I}_{\alpha}(\mathcal{N})-r\bigr],
\end{equation}
where $\widetilde{I}_{\alpha}(\mathcal{N})$ denotes the channel's sandwiched R\'enyi mutual information. 
This gives a single-letter characterization of the exponential
decay of the optimal worst-input squared fidelity below capacity,
extends the purified-distance strong-converse exponent from classical and
classical--quantum channels to general quantum channels,
and establishes an operational interpretation of the sandwiched
R\'enyi channel mutual information for $\alpha\in[\frac{1}{2},1]$.
Additionally, the strong-converse exponent remains unchanged under
non-signalling assistance, and teleportation
and superdense coding with free entanglement yield the
corresponding exponent for one-way quantum communication
by replacing the classical rate $r$ with twice the quantum rate.

For every finite blocklength and message budget, we also
construct an explicit simulation protocol that works uniformly
for all inputs.
The shared entangled resource and Bob's decoding maps depend
only on the output system, blocklength, and message budget.
Alice's measurement is recovered from an optimal solution
of a finite semidefinite program whose coefficients depend
only on the target channel, blocklength, and message budget.
The worst-input squared fidelity of each protocol is determined
exactly by the optimal value of the corresponding semidefinite
program.
At any fixed classical communication rate, the resulting
sequence of protocols attains the exact strong-converse
exponent as the blocklength tends to infinity.

The achievability proof relies on several technical advances.
First, we establish a polynomial rounding theorem, distinct from that of Oufkir, Fawzi, and Berta~\cite{OufkirFawziBerta2026}, by directly comparing the simulated channel with the target channel and introducing an intermediate pointwise relaxation.
At the same message budget as the relaxed problem,
the fidelity loss incurred by our approach is limited to
a polynomial multiplicative factor, preserving the exponential
scale of the fidelity in the strong-converse regime.
Furthermore, we organize the tensor-power Stinespring isometry into a polynomial-size family of mutually orthogonal branch operators through its Schur-Weyl decomposition, and establish an explicit Choi domination bound for each branch.
Finally, we establish two uniform bounds: a single-block moment bound relating the branch operators to the sandwiched R\'enyi channel mutual information, and a joint operator bound for product POVMs that remains valid for inputs entangled across blocks.
Together, these key technical ingredients establish achievability.

The remainder of the paper is organized as follows. Section~\ref{sec:Preliminaries} introduces the notation, information measures, and representation-theoretic tools. Section~\ref{sec:main-result} formulates the simulation problem and states the main theorem. 
Section~\ref{ach:section} establishes a finite-blocklength achievability bound through an existence proof based on polynomial rounding and an orthogonal branch construction.
Section~\ref{mv:section} proves the converse, identifies the exact strong-converse
exponent, and extends the result to other simulation settings.
Section~\ref{up:section} presents the explicit uniform protocol and its exact semidefinite characterization. Auxiliary proofs are deferred to the appendices.

\section{Notation and Preliminaries}
\label{sec:Preliminaries}
\subsection{Basic notation}
Let $H$ be a finite-dimensional Hilbert space. We denote by
$\mathcal L(H)$ and $\mathcal P(H)$ the sets of linear and positive
semidefinite operators on $H$, respectively, and by
$\mathcal S(H):=\{\rho\in\mathcal P(H):\operatorname{Tr}\rho=1\}$
the set of quantum states on $H$.
The set of unitary operators on \(H\) is denoted by \(\mathcal U(H)\). 
We denote the range of a linear operator $L$ by
$\operatorname{Ran}L$ and the support of a positive semidefinite
operator $Q$ by $\operatorname{supp}Q$.
We write $d_H:=\dim H$ for the dimension of $H$,
$I_H$ for the identity operator on $H$, and
$\pi_H:=I_H/d_H$ for the maximally mixed state on $H$.
We identify quantum systems with their associated Hilbert spaces, so the same notation applies to systems such as \(A\), \(B\), \(E\), etc.
A quantum measurement on \(H\) is described by a positive operator-valued measure (POVM), namely a collection of positive semidefinite operators \(\{\Lambda_x\}_{x\in\mathcal X}\) satisfying \(\sum_{x\in\mathcal X}\Lambda_x=I_H\).
For Hermitian operators $Z_1$ and $Z_2$ on $H$, the relation $Z_1\ge Z_2$ means $Z_1-Z_2\in\mathcal P(H)$.
A pure state $|\psi\rangle\langle\psi|$ is also denoted by $\psi$. 
For every integer $n\ge1$, write $[n]:=\{1,\ldots,n\}$. For $T\in\mathbb N$, we write
$\mathbf{x}=(x_1,\ldots,x_T)$ for a vector with $T$ components.

A quantum channel
$\mathcal N_{A\to B}:\mathcal L(A)\to\mathcal L(B)$
is a completely positive trace-preserving (CPTP) map.
It admits a Stinespring isometry
$V_{\mathcal N}:A\to B\otimes E$ such that
$\mathcal N(Q)=\operatorname{Tr}_E
(V_{\mathcal N}QV_{\mathcal N}^\dagger),$
where $E$ is an environment system. The identity channel on a reference system $R$ is denoted by
$\operatorname{id}_R$; system labels and identity channels are omitted
when they are clear from the context.
For a linear map $\mathcal T:\mathcal L(X)\to\mathcal L(Y)$,
let $R\simeq X$ and fix corresponding orthonormal bases.
Define the unnormalized maximally entangled vector
$|\Gamma_X\rangle:=\sum_i|i\rangle_R|i\rangle_X$.
The Choi operator of $\mathcal T$ is
$J_{\mathcal T}:=(\operatorname{id}_R\otimes\mathcal T)
(|\Gamma_X\rangle\langle\Gamma_X|).$
The map $\mathcal T$ is CPTP if and only if
$J_{\mathcal T}\ge0$ and
$\operatorname{Tr}_YJ_{\mathcal T}=I_R$.
In particular, for a linear operator $L:X\to Y\otimes E$,
we also write $J_L$ for the Choi operator of the completely
positive map $Q\mapsto\operatorname{Tr}_E(LQL^\dagger)$.
For any system $X'$ and any linear operator $Z:X'\to X$,
the Choi operator associated with the composite operator
$LZ:X'\to Y\otimes E$ satisfies
\begin{equation}
\label{mp:choi-rules}
J_{LZ}
=
(Z^{\mathsf T}\otimes I_Y)J_L
(\overline Z\otimes I_Y),
\end{equation}
where $Z^{\mathsf T}:X\to X'$ and $\overline Z:X'\to X$
denote the transpose and entrywise complex conjugate of $Z$,
respectively, with respect to the chosen bases of $X'$ and $X$.

Let $X$ denote the input system, and let $R\simeq X$ be a reference system. For each state $\rho\in\mathcal S(R)$, define its canonical purification $|\phi^\rho\rangle:=(\sqrt{\rho}\otimes I_X)|\Gamma_X\rangle$ and the associated density operator $\phi^\rho:=|\phi^\rho\rangle\langle\phi^\rho|$. The reduced states are $\phi_R^\rho=\rho$ and $\phi_X^\rho=\rho^{\mathsf T}$.
We adopt $\rho^{\mathsf T}$ as the input marginal so that, for any channel
$\mathcal T_{X\to Y}$, the output admits the Choi representation
$(\operatorname{id}_R\otimes\mathcal T)(\phi^\rho)
=(\sqrt \rho\otimes I_Y)J_{\mathcal T}(\sqrt \rho\otimes I_Y)$,
which involves the reference marginal $\rho$ directly, without transposition.
This convention does not restrict the inputs: since transposition is a bijection, when \(\rho\) ranges over \(\mathcal S(R)\), its transpose \(\rho^{\mathsf T}\) ranges over all of \(\mathcal S(X)\).

For states $\rho$ and $\sigma$ on the same system, we define the squared fidelity as $F(\rho,\sigma):=\|\sqrt\rho\sqrt\sigma\|_1^2$.
The corresponding root fidelity is $f(\rho,\sigma):=\sqrt{F(\rho,\sigma)}$, and the purified distance is $\mathrm P(\rho,\sigma):=\sqrt{1-F(\rho,\sigma)}$.
For $Q\in\mathcal L(H)$ and $1\le p<\infty$, the Schatten
$p$-norm is defined by
$\|Q\|_p:=(\operatorname{Tr}|Q|^p)^{1/p}$,
where $|Q|:=\sqrt{Q^\dagger Q}$.
The operator norm is denoted by $\|Q\|_\infty$.

For a Hermitian operator $Z=\sum_a z_aP_a$, where the $z_a$ are its
distinct eigenvalues and $\{P_a\}_a$ are the corresponding spectral
projections with $\sum_aP_a=I$, define the spectral pinching by
$\mathcal E_Z(Q):=\sum_aP_aQP_a.$

Throughout the paper, all logarithms are taken to base two, and $[x]_+:=\max\{x,0\}$.

\subsection{Entropies and Information Divergences}
Let $\alpha\in(0,1)\cup(1,\infty)$.
For a state $\rho$ and a positive semidefinite operator $\sigma$
on the same Hilbert space, the sandwiched R\'enyi divergence
\cite{MullerLennertEtAl2013,WildeWinterYang2014} is defined as
\begin{equation*}
\widetilde D_\alpha(\rho\|\sigma)
:=\frac{1}{\alpha-1}\log\operatorname{Tr}
\left(
\sigma^{\frac{1-\alpha}{2\alpha}}
\rho
\sigma^{\frac{1-\alpha}{2\alpha}}
\right)^\alpha,
\end{equation*}
if either $\alpha<1$ and $\rho\not\perp\sigma$, or $\alpha>1$ and
$\operatorname{supp}(\rho)\subseteq\operatorname{supp}(\sigma)$.
Otherwise, it is set to $+\infty$.
The sandwiched R\'enyi divergence satisfies the data-processing
inequality for $\alpha\ge1/2$
\cite[Theorem~1]{FrankLieb2013}.
It is also monotonically nondecreasing in the R\'enyi parameter
\cite[Theorem~7]{MullerLennertEtAl2013}, i.e.,
$\widetilde D_\alpha(\rho\|\sigma)
\le\widetilde D_\beta(\rho\|\sigma)$ whenever $\alpha\le\beta$.

For a bipartite state $\rho_{RB}$, its sandwiched
R\'enyi mutual information is
\begin{equation}
\label{eq:ofstate}
 \widetilde I_\alpha(R:B)_\rho
 :=\inf_{\sigma_B\in\mathcal S(B)}
 \widetilde D_\alpha(\rho_{RB}\|\rho_R\otimes\sigma_B).
\end{equation}
For a channel $\mathcal N_{A\to B}$, let $R\simeq A$ and, for
$\rho\in\mathcal S(R)$, set
$\omega_{\mathcal N}(\rho):=(\operatorname{id}_R\otimes\mathcal N)(\phi^\rho)$,
where $\phi^\rho_{RA}$ is the canonical purification of $\rho_R$. The sandwiched
R\'enyi mutual information of $\mathcal N$ is defined as
\begin{equation}
\label{mp:channelI}
 \widetilde I_\alpha(\mathcal N)
 :=\sup_{\rho\in\mathcal S(R)}
 \widetilde I_\alpha(R:B)_{\omega_{\mathcal N}(\rho)}.
\end{equation}

At $\alpha=1$, these quantities reduce to the Umegaki relative entropy, the quantum mutual information, and the channel mutual information, respectively:
\[
\begin{aligned}
D(\rho\|\sigma)
&:=\operatorname{Tr}\rho(\log\rho-\log\sigma),\\
I(R:B)_\rho
&:=D(\rho_{RB}\|\rho_R\otimes\rho_B),\\
I(\mathcal N)
&:=\sup_{\rho\in\mathcal S(R)}
I(R:B)_{\omega_{\mathcal N}(\rho)}.
\end{aligned}
\]
The same notation is used for probability distributions by identifying them with diagonal density operators.

We will use the following additivity theorem of Li and Xu for
the sandwiched R\'enyi mutual information of quantum channels.

\begin{theorem}[Additivity
{\cite[Theorem~4]{LiXu2026}}]
\label{mp:additivity-theorem}
Let $\mathcal{N}_1:\mathcal{L}(A_1)\to\mathcal{L}(B_1)$
and $\mathcal{N}_2:\mathcal{L}(A_2)\to\mathcal{L}(B_2)$
be two quantum channels.
For any $\alpha\in\left[\frac{1}{2},1\right)$, it holds that
\begin{equation}
\widetilde I_\alpha(\mathcal{N}_1\otimes\mathcal{N}_2)
=
\widetilde I_\alpha(\mathcal{N}_1)+\widetilde I_\alpha(\mathcal{N}_2).
\end{equation}
\end{theorem}

\subsection{Permutation Groups, Schur--Weyl Duality, and a Universal State}
\label{sec:schur-weyl duality}
This subsection collects representations of permutation groups,
the Schur--Weyl decomposition, polynomial counting bounds,
a universal permutation-invariant state, and related material.
For a rigorous mathematical treatment, see
\cite[Lectures~4 and~6]{FultonHarris1991}, and for their extensive
applications in quantum information theory, see
\cite[Sec.~4.4]{Hayashi2017Representation} and
\cite[Sec.~6.2]{Hayashi2017GroupTheoretic}.

For $n\geq 1$, the symmetric group $\mathfrak S_n$ consists of all permutations of
$\{1,\ldots,n\}$. 
Its natural unitary representation on $H^{\otimes n}$ is given by
\[
U_H(g)(x_1\otimes\cdots\otimes x_n)
=x_{g^{-1}(1)}\otimes\cdots\otimes x_{g^{-1}(n)},
\qquad g\in \mathfrak S_n.
\]
Let $\mathcal Y_{d,n}$ denote the set of Young diagrams with
$n$ boxes and at most $d$ rows.
Schur--Weyl duality gives the following decomposition
\begin{equation}
\begin{aligned}
H^{\otimes n}
\cong
\bigoplus_{\lambda\in\mathcal Y_{d_H,n}}
U_\lambda^{(H)}\otimes\mathcal V_\lambda,\qquad
U_H(g)=
\bigoplus_{\lambda\in\mathcal Y_{d_H,n}}
I_{U_\lambda^{(H)}}\otimes D_\lambda(g).
\end{aligned}
\label{pre:sw-decomposition}
\end{equation}
Here $U_\lambda^{(H)}$ and $\mathcal V_\lambda$ are the irreducible
representation spaces of $\mathrm{SU}(d_H)$ and $\mathfrak S_n$
associated with $\lambda$, respectively, with $U_\lambda^{(H)}$
serving as the multiplicity space of $\mathcal V_\lambda$.
The map $D_\lambda:\mathfrak S_n\to\mathcal U(\mathcal V_\lambda)$
is the corresponding unitary representation of $\mathfrak S_n$.
The models $(\mathcal V_\lambda,D_\lambda)$ are chosen
independently of $H$. 
Let $m_\lambda^{(H)}:=\dim U_\lambda^{(H)}$ and
$f_\lambda:=\dim\mathcal V_\lambda$, and let
$\pi_\lambda:=I_{\mathcal V_\lambda}/f_\lambda$
denote the maximally mixed state on $\mathcal V_\lambda$.
We denote by $P_\lambda^{(H)}$ the orthogonal projector onto
$U_\lambda^{(H)}\otimes\mathcal V_\lambda$.

Let $\mathcal A_{H,n}:=\operatorname{Comm}(U_H(\mathfrak S_n))$
denote the commutant of the permutation representation $U_H$.
Explicitly,
\[
\mathcal A_{H,n}
=
\left\{
Z\in\mathcal L(H^{\otimes n}):
[Z,U_H(g)]=0
\text{ for all }g\in\mathfrak S_n
\right\}.
\]
Schur's lemma gives
$\mathcal A_{H,n}\cong\bigoplus_\lambda
\mathcal L(U_\lambda^{(H)})\otimes I_{\mathcal V_\lambda}$.
As a vector space, $\mathcal A_{H,n}$ is isomorphic to
$\operatorname{Sym}^n(\mathcal L(H))$, the subspace of
$\mathcal L(H)^{\otimes n}$ consisting of tensors invariant
under all permutations.
Let $c_d(n):=\binom{n+d^2-1}{d^2-1}$, so that
$c_d(n)\le(n+1)^{d^2-1}$.
It follows that
\[
\dim\mathcal A_{H,n}
=\sum_\lambda (m_\lambda^{(H)})^2
=c_{d_H}(n).
\]
Thus any family of nonzero, pairwise orthogonal projections in
$\mathcal A_{H,n}$ is linearly independent and therefore has at most
$c_{d_H}(n)$ members.
In particular, this bound applies to the nonzero joint spectral
projections of any commuting family of Hermitian elements of
$\mathcal A_{H,n}$.
In addition, define the number of Schur blocks
$h_H(n):=|\mathcal Y_{d_H,n}|$
and the multiplicity sum
$\ell_H(n):=\sum_\lambda m_\lambda^{(H)}$. It follows that $$h_H(n)\le\ell_H(n)\le c_{d_H}(n).$$

Every permutation-invariant state $\rho_n\in\mathcal S(H^{\otimes n})$
has the form $\rho_n=\bigoplus_\lambda S_\lambda\otimes\pi_\lambda$,
where $S_\lambda\ge 0$
and $\sum_\lambda\operatorname{Tr}S_\lambda=1$.
A convenient choice of a universal permutation-invariant state is
\begin{equation}
\sigma_{\mathrm u,H,n}
:=\frac{1}{\ell_H(n)}
\bigoplus_\lambda I_{U_\lambda^{(H)}}\otimes\pi_\lambda
=\frac{1}{\ell_H(n)}
\sum_\lambda\frac{P_\lambda^{(H)}}{f_\lambda}.
\label{pre:sw-universal-state}
\end{equation}
Since $S_\lambda\le I_{U_\lambda^{(H)}}$ for every $\lambda$,
each permutation-invariant state $\rho_n$ satisfies $\rho_n\le\ell_H(n)\sigma_{\mathrm u,H,n}.$
Choosing an orthonormal eigenbasis for each $S_\lambda$ and retaining
the eigenvectors with positive eigenvalues gives the decomposition
\begin{equation}
\rho_n=\sum_{i=1}^L w_i\pi_i,
\qquad
\pi_i:=\frac{P_i}{\operatorname{Tr}P_i},
\qquad
w_i>0,\quad \sum_{i=1}^L w_i=1,\quad L\le\ell_H(n).
\label{pre:sw-irrep-mixture}
\end{equation}
Each $P_i$ projects onto an irreducible $\mathfrak S_n$-invariant
subspace of the form $\operatorname{span}\{u\}\otimes\mathcal V_\lambda$,
where $u$ is an eigenvector of $S_\lambda$ with eigenvalue $w_i$.
These projections are pairwise orthogonal and sum to the support
projection of $\rho_n$.

Finally, the permutation average $\mathcal W_{H,n}$ and the
Schur-block pinching $\mathcal E_{H,n}$ are the CPTP maps on
$\mathcal L(H^{\otimes n})$ defined by
\begin{equation}
\begin{aligned}
\mathcal W_{H,n}(Z)
&:=\frac{1}{n!}\sum_{g\in\mathfrak S_n}
U_H(g) Z U_H(g)^\dagger,\\
\mathcal E_{H,n}(Z)
&:=\sum_\lambda P_\lambda^{(H)} Z P_\lambda^{(H)}.
\end{aligned}
\label{pre:sw-averaging}
\end{equation}

\section{Problem Statement and Main Result}
\label{sec:main-result}
Quantum channel simulation concerns how accurately Alice and Bob can reproduce the action of a quantum channel using preshared entanglement and one-way classical communication. Here, the target channel is \(\mathcal N_{A\to B}^{\otimes N}\), and the simulation must be uniform over all input states, including states entangled with an arbitrary reference system.

For $N,M\in\mathbb N$, an $M$-message entanglement-assisted
simulation of $\mathcal N_{A\to B}^{\otimes N}$ consists of the
following operations.
\begin{definition}[$M$-message entanglement-assisted simulation]\label{mp:EA}
Before receiving the input, Alice and Bob share a state
$\eta_{LK}\in\mathcal S(LK)$ on finite-dimensional systems $L$ and $K$,
held by Alice and Bob, respectively.
Alice performs a POVM $\{\Lambda_x\}_{x=1}^M$ on $A^{\otimes N}L$,
and sends the outcome $x\in[M]$ to Bob.
Upon receiving $x$, Bob applies a CPTP map
$\mathcal D_x:\mathcal L(K)\to\mathcal L(B^{\otimes N})$.
The channel implemented by the protocol is
\begin{equation}\label{mp:protocol-channel}
 \mathcal T_{\eta,\Lambda,\mathcal D}(Q)
 :=\sum_{x=1}^M\mathcal D_x\!\left(
 \operatorname{Tr}_{A^{\otimes N}L}
 \left[(\sqrt{\Lambda_x}\otimes I_K)(Q\otimes\eta_{LK})
 (\sqrt{\Lambda_x}\otimes I_K)\right]\right).
\end{equation}
We denote by $\operatorname{EA}_N(M)$ the set of all channels
obtained in this way.
\end{definition}
Formula \eqref{mp:protocol-channel} also represents arbitrary local
instruments at Alice's side after her residual output is discarded,
because only the corresponding POVM effects determine Bob's conditional
state. Equivalently, Alice's measurement can be represented by the
scalar-valued completely positive (CP) maps
$\mathcal E_j(Z):=\operatorname{Tr}(\Lambda_j Z)$,
which satisfy $\sum_{j=1}^M\mathcal E_j=\operatorname{Tr}$.
These maps induce the CP maps
$\mathcal Z_j(Q)
:=
(\mathcal E_j\otimes\operatorname{id}_K)(Q\otimes\eta_{LK}),$
so that the implemented channel is
$
\mathcal T
=
\sum_{j=1}^M\mathcal D_j\circ\mathcal Z_j.
$

We next quantify the performance of an entanglement-assisted
simulation protocol.
Let $X=A^{\otimes N}$ and $R\simeq X$.
For each $\rho\in\mathcal S(R)$, consider the canonical purification
$\phi^\rho$ and denote the corresponding target output by
$\omega_N(\rho):=(\operatorname{id}_R\otimes\mathcal N^{\otimes N})(\phi^\rho)$.
For a simulation channel $\mathcal T\in\operatorname{EA}_N(M)$,
define the squared fidelity for this input as
$F_\rho(\mathcal T):=F\bigl(\omega_N(\rho),
(\operatorname{id}_R\otimes\mathcal T)(\phi^\rho)\bigr)$.
We then optimize the worst-input performance over all protocols
satisfying the message constraint.

\begin{definition}[Performance functions]\label{mp:performance}
For $N,M\in\mathbb N$, define
\begin{equation}\label{mp:A}
\begin{aligned}
 A_N(M)
 &:= \sup_{\mathcal T\in\operatorname{EA}_N(M)}
     \inf_{\rho\in\mathcal S(R)} F_\rho(\mathcal T),\\
 \varepsilon_N(M)
 &:= \inf_{\mathcal T\in\operatorname{EA}_N(M)}
     \sup_{\rho\in\mathcal S(R)}
     \mathrm P\bigl(\omega_N(\rho),
       (\operatorname{id}_R\otimes\mathcal T)(\phi^\rho)\bigr).
\end{aligned}
\end{equation}
Thus, $A_N(M)$ is the optimal worst-input squared fidelity, and
$\varepsilon_N(M)$ is the optimal channel purified-distance error. Moreover, the two quantities are related by
$
\varepsilon_N(M)=\sqrt{1-A_N(M)}.
$
\end{definition}

These optimizations capture the worst-case performance over all
input states and reference systems.
Indeed, any mixed input can be purified, and discarding the
purifying system cannot decrease fidelity or increase purified
distance.
By the Schmidt decomposition and invariance under isometries on
the reference, it therefore suffices to consider pure inputs
with a reference system $R\simeq X$.
Every such input is related to some $\phi^\rho$ by a unitary on $R$,
which leaves both fidelity and purified distance unchanged.

The classical communication rate of an $M$-message protocol for
simulating $\mathcal N^{\otimes N}$ is $(\log M)/N$ bits per channel use.
Bennett et al.~\cite[Sec.~IV-E1]{BennettEtAl2014} showed that,
at any fixed rate $r$ below the entanglement-assisted classical
capacity $I(\mathcal N)$, the optimal worst-input squared fidelity decays at least
exponentially in $N$.
The strong-converse exponent quantifies this asymptotic decay rate
and is defined as follows.

\begin{definition}[Strong-converse exponent]\label{mp:strong-converse}
For a classical communication rate $r\ge0$, let
$M_N:=\lfloor 2^{Nr}\rfloor$.
The strong-converse exponent of entanglement-assisted simulation
of $\mathcal N$ at rate $r$ is defined as
\begin{equation}\label{mp:operational-exponent}
 E_{\mathrm{sc}}^{\mathrm{sim}}(\mathcal N,r)
 :=
 \lim_{N\to\infty}
 -\frac{1}{N}\log A_N(M_N).
\end{equation}
\end{definition}

Equivalently, the strong-converse exponent can be defined through
the exponential decay of $1-\varepsilon_N(M_N)$, which quantifies
how the optimal purified-distance error approaches one in the
strong-converse regime.
Indeed, since $0\le A_N(M)\le1$ and
$\varepsilon_N(M)=\sqrt{1-A_N(M)}$, it follows that
$
 \frac{A_N(M)}{2}
 \le 1-\varepsilon_N(M)
 \le A_N(M).
$
Thus, $A_N(M_N)$ and $1-\varepsilon_N(M_N)$ have the same
asymptotic exponential decay rate.

We now state our main result, which determines the exact
strong-converse exponent of quantum channel simulation.
\begin{theorem}[Strong-converse exponent]\label{mp:main}
For any quantum channel $\mathcal N_{A\to B}$ and classical communication rate $r\ge0$, we have
\begin{equation}\label{mp:limit}
\begin{aligned}
 E_{\mathrm{sc}}^{\mathrm{sim}}(\mathcal N,r)
 =\sup_{1/2\le\alpha\le 1}
 \frac{1-\alpha}{\alpha}
 \bigl\{\widetilde I_\alpha(\mathcal N)-r\bigr\}.
\end{aligned}
\end{equation}
\end{theorem}

\section{Finite-Blocklength Achievability for Channel Simulation}
\label{ach:section}

This section proves the achievability direction of
Theorem~\ref{mp:main}. More precisely, we establish an upper bound on the negative logarithm
of the optimal worst-input squared fidelity in the finite-blocklength
setting, namely, for the simulation of $\mathcal N^{\otimes N}$
at any integer blocklength $N\ge1$.

Let $V:A\to B\otimes E$ be a Stinespring isometry of $\mathcal N$,
and write $V_k:=V^{\otimes k}$, regrouping its output as
$B^{\otimes k}\otimes E^{\otimes k}$.
For $s\in[0,1]$, let
$h(s):=s\widetilde I_{1/(1+s)}(\mathcal N)$, and define
\begin{equation}
\label{mp:E}
E_*(r):=\sup_{0\le s\le1}\{h(s)-sr\}
=\sup_{1/2\le\alpha\le 1}
\frac{1-\alpha}{\alpha}
\bigl\{\widetilde I_\alpha(\mathcal N)-r\bigr\}.
\end{equation}
Using the counting function $c_d(n)$ from the preliminaries, set
$\mathfrak P_N:=2c_{d_A}(N)^2c_{d_B}(N)c_{d_Ad_B}(N)^2$,
$L_0:=\log(d_Ad_B)$, and
$\Gamma:=(d_Bd_E)^2+d_B^2+(d_Ad_B)^2-3$.
The finite-blocklength achievability bound is as follows.

\begin{theorem}[Finite-blocklength achievability]
\label{ach:finite-blocklength}
For every classical communication rate $r\ge0$,
blocklength $N\in\mathbb N$, and auxiliary integer
$k\in\{1,\ldots,N\}$, the optimal worst-input squared fidelity
satisfies the finite-blocklength bound
\begin{equation}
\label{mp:finite}
\begin{aligned}
-\log A_N(\lfloor2^{Nr}\rfloor)
\le{}&NE_*(r)
+\Gamma\left\lceil\frac Nk\right\rceil\log(k+1)+\frac{L_0}{2}\sqrt{Nk}+\log\mathfrak P_N+2.
\end{aligned}
\end{equation}
In particular,
\begin{equation}
\label{ach:limsup}
\limsup_{N\to\infty}
-\frac1N\log A_N(\lfloor2^{Nr}\rfloor)\le E_*(r).
\end{equation}
\end{theorem}

The proof proceeds in three steps. Subsection~\ref{me:section} establishes a polynomial rounding theorem,
which bounds the optimal fidelity of genuine entanglement-assisted
protocols using the pointwise-relaxed value,
up to a polynomial factor.
Subsection~\ref{ms:section} constructs orthogonal branches of the tensor-power Stinespring isometry and combines their Choi bounds across blocks.
The rounding theorem then yields an operational fidelity lower bound in terms of the smallest eigenvalue of a positive operator.
Subsection~\ref{ma:section} estimates this eigenvalue using a single-block moment bound
and a separate joint bound valid for inputs entangled across blocks.
Choosing suitable block lengths then completes the proof.

\subsection{Polynomial Rounding of Simulation Relaxations}
\label{me:section}
In this subsection, we introduce two successive relaxations to facilitate the analysis of the optimal worst-input fidelity achievable by entanglement-assisted protocols, yielding the non-signalling-assisted value and the pointwise-relaxed value. These relaxed quantities naturally serve as upper bounds for the original entanglement-assisted value. We further show that dividing either relaxed value by a polynomial factor in the blocklength yields a lower bound.

For a block length \(N\), set the input system
$
X:=A^{\otimes N}$ and the output system $
Y:=B^{\otimes N}.
$
 Let \(R\simeq X\) be the corresponding reference
system. Recall that, for \(\rho\in\mathcal S(R)\) and a simulation channel
\(\mathcal T:X\to Y\), the input-dependent squared fidelity is
$
F_\rho(\mathcal T)
:=
F\bigl(
\omega_N(\rho),
(\operatorname{id}_R\otimes\mathcal T)(\phi^\rho)
\bigr).
$
The optimal worst-input squared fidelity over all
\(M\)-message entanglement-assisted simulation protocols for
\(\mathcal N^{\otimes N}\) is
\begin{equation}
A_N(M)
:=
\sup_{\mathcal T\in\operatorname{EA}_N(M)}
\inf_{\rho\in\mathcal S(R)}F_\rho(\mathcal T).
\label{me:operational}
\end{equation}
We refer to \(A_N(M)\) as the {entanglement-assisted value}.
Directly analyzing this quantity is difficult because membership in
\(\operatorname{EA}_N(M)\) is specified through the full protocol
realization, including the shared entangled state, Alice's measurement,
and Bob's conditional decoding maps. We therefore introduce two
successive relaxations.

The first relaxation discards the requirement of an explicit
entanglement-assisted realization and replaces it with a
Choi-operator domination condition. Specifically, let
\[
 \operatorname{NS}_N(M):=
 \{\mathcal T:\mathcal L(X)\to\mathcal L(Y)\ \ {\rm CPTP}|\ \exists\sigma\in\mathcal S(Y),\
 J_{\mathcal T}\le M I_R\otimes\sigma\}.
\]
In fact, \(\operatorname{NS}_N(M)\) is precisely the class of channels
realizable by \(M\)-message non-signalling-assisted protocols
for simulating \(\mathcal N^{\otimes N}\)~\cite[Theorem 2]{DuanWinter2016}. The corresponding non-signalling-assisted value is
\begin{equation}
R_N(M)
:=
\sup_{\mathcal T\in\operatorname{NS}_N(M)}
\inf_{\rho\in\mathcal S(R)}F_\rho(\mathcal T).
\label{me:choi-relaxation}
\end{equation}
The second relaxation allows the optimization to be performed separately for each input state. For a fixed \(\rho\), define
\begin{equation}
g_{N,M}(\rho)
:=
\max_{\substack{
\sigma\in\mathcal S(Y),\
\tau\in\mathcal S(R\otimes Y)\\
\tau\le M \rho\otimes\sigma}}
F\bigl(\omega_N(\rho),\tau\bigr).
\label{me:pointwise}
\end{equation}
Both \(\tau\) and \(\sigma\) are optimized pointwise in the input
\(\rho\). Moreover,
the approximating state
\(\tau\) need not be realizable as
\((\operatorname{id}_R\otimes\mathcal T)(\phi^\rho)\) for any channel
\(\mathcal T\); it is required only to satisfy the stated
domination constraint.
Taking the worst case over the input states defines the
pointwise-relaxed value
\begin{equation}
G_N(M)
:=
\inf_{\rho\in\mathcal S(R)}g_{N,M}(\rho).
\label{me:smoothing}
\end{equation}

We are now ready to formulate the main theorem of this subsection.
\begin{theorem}[Polynomial rounding]
\label{me:rounding}
For all integers $N,M\ge1$, the {entanglement-assisted value} $A_N(M)$, the non-signalling-assisted value $R_N(M)$ and the
pointwise-relaxed value $G_N(M)$ satisfy
\begin{equation}
\frac{G_N(M)}{\mathfrak P_N}
\le A_N(M)\le R_N(M)\le G_N(M),
\label{me:rounding-bound}
\end{equation}
where $\mathfrak P_N=2c_{d_A}(N)^2c_{d_B}(N)c_{d_Ad_B}(N)^2.$
\end{theorem}

The proof of the upper bound is natural and is given directly by the following lemma.

\begin{lemma}[the upper bound]
\label{me:cap}
For integers $N,M\ge1$,
\[
\operatorname{EA}_N(M)\subseteq\operatorname{NS}_N(M),
\qquad A_N(M)\le R_N(M)\le G_N(M).
\]
\end{lemma}

\begin{proof}
Let $\mathcal T\in\operatorname{EA}_N(M)$ be realized as
$\mathcal T=\sum_{j=1}^M\mathcal D_j\circ\mathcal Z_j$, and let
\(\eta_K:=\operatorname{Tr}_L\eta_{LK}\) be Bob's marginal of the
shared entangled state.
The completeness of Alice's measurement gives
\[
\sum_{j=1}^M\mathcal Z_j(Q)=\operatorname{Tr}(Q)\eta_K.
\]
Taking Choi operators gives
$
\sum_jJ_{\mathcal Z_j}
=
I_R\otimes\eta_K.
$ Since each \(\mathcal Z_j\) is completely positive,
\(J_{\mathcal Z_j}\ge0\), and therefore \(J_{\mathcal Z_j}\le I_R\otimes\eta_K\) for every \(j\). Applying Bob's decoding maps yields
\begin{align}
J_{\mathcal T}
=
\sum_j
(\operatorname{id}_R\otimes\mathcal D_j)
\bigl(J_{\mathcal Z_j}\bigr) \le
\sum_j
(\operatorname{id}_R\otimes\mathcal D_j)
\bigl(I_R\otimes\eta_K\bigr) =
I_R\otimes\sum_j\mathcal D_j(\eta_K)=
M I_R\otimes\sigma.
\label{me:cap-proof}
\end{align}
where $\sigma=M^{-1}\sum_j\mathcal D_j(\eta_K)$ belongs to
\(\mathcal S(Y)\).
Hence \(\mathcal T\in\operatorname{NS}_N(M)\), which proves
\(\operatorname{EA}_N(M)\subseteq\operatorname{NS}_N(M)\) and consequently
\(A_N(M)\le R_N(M)\).

It remains to show \(R_N(M)\le G_N(M)\). Let
\(\mathcal T\in\operatorname{NS}_N(M)\), and choose
\(\sigma\in\mathcal S(Y)\) such that
\(J_{\mathcal T}\le M I_R\otimes\sigma\). For every
\(\rho\in\mathcal S(R)\),
\[
(\operatorname{id}_R\otimes\mathcal T)(\phi^\rho)
=
(\sqrt \rho\otimes I_Y)J_{\mathcal T}(\sqrt \rho\otimes I_Y)
\le
M \rho\otimes\sigma.
\]
Hence \((\operatorname{id}_R\otimes\mathcal T)(\phi^\rho)\) is feasible
for the optimization defining \(g_{N,M}(\rho)\), and
$
F_\rho(\mathcal T)\le g_{N,M}(\rho).
$
Taking the infimum over \(\rho\) and then the supremum over
\(\mathcal T\in\operatorname{NS}_N(M)\) gives
$
R_N(M)\le G_N(M).
$
\end{proof}

The remainder of this section is devoted to proving the lower bound of Theorem~\ref{me:rounding}.
We first present three auxiliary lemmas, which will be used in the
proofs below and concern, respectively, reducing a message alphabet,
obtaining one uniform performance value from fixed-input protocols,
and controlling the fidelity lost when off-diagonal blocks are
removed. 
The proofs of the first two lemmas are collected in
Appendix~\ref{app:rounding}.
The third is proved in terms of root fidelity in
\cite[Lemma~30]{LiYao2024}; squaring both sides yields
the form stated here.
\begin{lemma}[Message thinning]
\label{me:thinning}
Let $1\le m\le K$ be integers. For every
$\mathcal T\in\operatorname{EA}_N(K)$, there exists
$\mathcal T'\in\operatorname{EA}_N(m)$ such that
\[
\mathcal T'\ge_{\mathrm{CP}}\frac mK\mathcal T,
\qquad
A_N(m)\ge\frac mK A_N(K).
\]
Here $\mathcal S\ge_{\mathrm{CP}}\mathcal R$ means that
$\mathcal S-\mathcal R$ is completely positive.
\end{lemma}

The sketch of the proof is to use shared randomness to choose an
$m$-element subset of the original message alphabet. Selected
outcomes retain their original decoders; all other outcomes are
assigned to a fixed selected message. Every original outcome is
retained with probability $m/K$, and the reassigned outcomes
contribute an additional completely positive map.

\begin{lemma}[Root-fidelity minimax~\cite{CaoJainTomamichel2024}]
\label{me:minimax}
For an integer $K\ge1$, let
$b_K(\rho):=\sup_{\mathcal T\in\operatorname{EA}_N(K)}
\sqrt{F_\rho(\mathcal T)}$. Then
\begin{equation}
\sqrt{A_N(K)}
=\inf_{\rho\in\mathcal S(R)}b_K(\rho)
=\inf_{\substack{\rho\in\mathcal S(R)\\
[\rho,U_R(g)]=0\ \text{for all }g\in\mathfrak S_N}}
b_K(\rho).
\label{me:minimax-eq}
\end{equation}
Here $U_R(g)$ denotes the unitary that permutes the \(N\) tensor
factors of \(R\) according to \(g\).
\end{lemma}

\begin{lemma}[Reverse pinching for fidelity~{\cite[Lemma~30]{LiYao2024}}]
\label{me:reverse-pinch}
Let $\{P_j\}_{j=1}^h$ be mutually orthogonal projections on a
finite-dimensional Hilbert space $\mathcal H$ with
$\sum_{j=1}^h P_j = I_{\mathcal H}$, and put
$\mathcal E(Z)=\sum_{j=1}^hP_jZP_j$. If
$\omega,\kappa\in\mathcal S(\mathcal H)$ and
$\mathcal E(\kappa)=\kappa$, then
\[
F\bigl(\mathcal E(\omega),\kappa\bigr)\le hF(\omega,\kappa).
\]
\end{lemma}

We now construct an explicit \(M\)-message entanglement-assisted protocol for a fixed input purification, drawing on the ideas of convex splitting~\cite{AnshuDevabathiniJain2017} and port-based teleportation~\cite{IshizakaHiroshima2008,IshizakaHiroshima2009}, both of which have been employed in quantum channel simulation~\cite{PirandolaEtAl2019,OufkirFawziBerta2026}. The protocol bounds the simulation fidelity from below by the fidelity between a port mixture and a product state. This fidelity bound is further analyzed in Lemma~\ref{me:entropy}. Finally, both the protocol and its fidelity analysis will be used directly in Lemma~\ref{me:irreducible}.

\begin{lemma}[Direct port protocol: encoder and decoder]
\label{me:port}
Let \(\omega_{RB}\in\mathcal S(R\otimes B)\) have marginal
\(\omega_R=\rho\), and let \(|\phi\rangle_{RX}\) be a purification of
\(\rho\). Fix a state \(\sigma_B\in\mathcal S(B)\) and an integer
\(M\ge1\), and introduce \(M\) copies
\(B_1,\ldots,B_M\simeq B\). Define the states
$S
:=
\rho_R\otimes\sigma_B^{\otimes M}
$ and $\Omega_\omega
:=
\frac1M\sum_{j=1}^M
\omega_{RB_j}\otimes\sigma_{B_{\ne j}}
,
$
where
\(\sigma_{B_{\ne j}}
:=\bigotimes_{k\in[M]\setminus\{j\}}\sigma_{B_k}\).
Then there exists an \(M\)-message entanglement-assisted channel
\(\mathcal T_{\omega,\rho,\sigma}:X\to B\) such that
\begin{equation}
F\bigl(
\omega_{RB},
(\operatorname{id}_R\otimes
\mathcal T_{\omega,\rho,\sigma})(|\phi\rangle\langle\phi|)
\bigr)
\ge
F(\Omega_\omega,S).
\label{me:port-bound}
\end{equation}
\end{lemma}

\begin{proof}

Write $\mathbf B:=B_1\cdots B_M$ for Bob's $M$ port systems, and for
each $j$ choose a purification $|\sigma\rangle_{C_jB_j}$ of
$\sigma_{B_j}$. Setting $A_0:=C_1\cdots C_M$ for Alice's register
of purifying systems, the parties preshare
$|\eta\rangle_{A_0\mathbf B}
:=\bigotimes_{j=1}^M|\sigma\rangle_{C_jB_j}$.Combining this with the input purification yields the initial global
state
$$
|\Psi_0\rangle
:=|\phi\rangle_{RX}\otimes|\eta\rangle_{A_0\mathbf B}.
$$ It follows that
$
\operatorname{Tr}_{XA_0}|\Psi_0\rangle\langle\Psi_0|
=\rho_R\otimes\sigma_B^{\otimes M}=S.
$

Choose a purification $|\omega\rangle_{REB}$ of $\omega$.
For each $j$, embed $E\otimes\bigotimes_{\ell\ne j}C_\ell$
isometrically into a common sufficiently large system $D$ on Alice's side, and denote
the corresponding purification of
$\omega_{RB_j}\otimes\sigma_{B_{\ne j}}$ by
$|\chi_j\rangle_{RD\mathbf B}$. With an $M$-dimensional label
register $J$, define
\[|\Omega\rangle_{RJD\mathbf B}
:=\frac{1}{\sqrt{M}}\sum_{j=1}^M|j\rangle_J|\chi_j\rangle_{RD\mathbf B}.\]
The orthogonality of the port labels gives
$
\operatorname{Tr}_{JD}|\Omega\rangle\langle\Omega|
=
\Omega_\omega.
$

The vectors \(|\Psi_0\rangle_{RXA_0\mathbf B}\) and \(|\Omega\rangle_{RJD\mathbf B}\) are therefore
purifications of \(S\) and \(\Omega_\omega\), respectively, on the
common system \(R\mathbf B\). 
Enlarging $D$ if needed, Uhlmann's theorem supplies an isometry
$W:XA_0\to JD$ such that
\begin{equation*}
|\Psi_W\rangle:=(I_R\otimes W\otimes I_{\mathbf B})|\Psi_0\rangle,
\qquad
|\langle\Omega|\Psi_W\rangle|^2=F(\Omega_\omega,S).
\end{equation*}

Alice applies $W$, measures $J$, and sends its outcome $j$ to Bob.
Equivalently, she uses the POVM
\[
\Lambda_j=W^\dagger(|j\rangle\langle j|_J\otimes I_D)W,
\qquad \sum_{j=1}^M\Lambda_j=I_{XA_0}.
\]
Her scalar-valued outcome maps are
$\mathcal E_j(Z)=\operatorname{Tr}(\Lambda_jZ)$.
On receiving $j$, Bob applies
$\mathcal D_j=\operatorname{Tr}_{B_{\ne j}}$, identifying $B_j$ with
the output system $B$. Thus the induced channel is
\begin{equation}
\mathcal T_{\omega,\rho,\sigma}(Q)
=\sum_{j=1}^M\mathcal D_j\!\left[
(\mathcal E_j\otimes\operatorname{id}_{\mathbf B})(Q\otimes\eta)
\right].
\label{me:port-encoder}
\end{equation}
This is a channel of the required entanglement-assisted form, with
exactly $M$ available message labels.

To verify its fidelity, apply to both vectors $|\Omega\rangle$  and $|\Psi_W\rangle$ the same CPTP map: measure $J$, discard $D$,
retain the selected port, and discard the other ports. On
$|\Omega\rangle$, each selected port has joint state $\omega_{RB}$,
so the resulting state is $\omega_{RB}$. On $|\Psi_W\rangle$, the
result is precisely
$(\operatorname{id}_R\otimes
\mathcal T_{\omega,\rho,\sigma})(\phi)$.
Fidelity cannot decrease under this map~\cite{Barnum1996}, and hence
\begin{equation}
F(\omega_{RB},(\operatorname{id}_R\otimes
\mathcal T_{\omega,\rho,\sigma})(\phi))
\ge |\langle\Omega|\Psi_W\rangle|^2
=F(\Omega_\omega,S).
\label{me:port-DPI}
\end{equation}
\end{proof}

The following lemma further estimates the fidelity term in
Lemma~\ref{me:port} using an auxiliary state and relative entropies.
 Its proof is given in Appendix~\ref{app:entropy}.

\begin{lemma}[Entropy bound for the port protocol]
\label{me:entropy}
Let \(\omega,\rho,\sigma,M,\Omega_\omega\), and \(S\) be as defined in Lemma~\ref{me:port}.
For every state \(t_{RB}\in\mathcal S(R\otimes B)\), the following
bound holds:
\begin{align}
-\log F(\Omega_\omega,S)
\le
D(t\|\omega)
+
D(t_R\|\rho)
+
D(t\|t_R\otimes\sigma) -
D\left(
t\middle\|
\frac{t+(M-1)t_R\otimes\sigma}{M}
\right).
\label{me:entropy-difference}
\end{align}
\end{lemma}

The following lemma converts the pointwise relaxation for an invariant target state with an irreducible reference
into an $M$-message entanglement-assisted protocol, with only a polynomial loss in fidelity.
In the proof of Theorem~\ref{me:rounding}, a permutation-invariant input is decomposed into maximally mixed states on irreducible reference blocks.
The lemma is applied separately to each block, and the resulting protocols
are combined to construct a simulation protocol for that input.

\begin{lemma}[Irreducible-reference rounding]
\label{me:irreducible}
Fix integers $N,M\ge1$, and let $R\simeq A^{\otimes N}$ and
$Y:=B^{\otimes N}$ carry their natural permutation representations
$U_R$ and $U_Y$.
Let $R_0\subseteq R$ be an irreducible invariant subspace of the
permutation representation $U_R$, and write
$U_{R_0}(g):=U_R(g)|_{R_0}$ for $g\in\mathfrak S_N$.
Suppose that $\omega_{R_0Y}\in\mathcal S(R_0\otimes Y)$ is invariant
under $U_{R_0}(g)\otimes U_Y(g)$ for every $g\in\mathfrak S_N$.
Then $\omega_{R_0}=\pi_{R_0}:=I_{R_0}/d_{R_0}$.
Define
\[
g_M(\omega):=
\max_{\substack{
\sigma\in\mathcal S(Y),\
\tau\in\mathcal S(R_0\otimes Y)\\
\tau\le M\pi_{R_0}\otimes\sigma}}
F(\omega,\tau).
\]
For any purification $\phi_{R_0X_0}$ of $\pi_{R_0}$, where
$X_0\simeq R_0$, there exists an $M$-message entanglement-assisted
channel $\mathcal T:X_0\to Y$ such that its output
$\kappa_{R_0Y}:=
(\operatorname{id}_{R_0}\otimes\mathcal T)(\phi)$ satisfies
\[
F(\omega,\kappa)
\ge
\frac{g_M(\omega)}
{2c_{d_B}(N)c_{d_Ad_B}(N)^2}.
\]
\end{lemma}

\begin{proof}
We first restrict the optimization to invariant feasible pairs.
Write $W_g:=U_{R_0}(g)\otimes U_Y(g)$.
For any feasible pair $(\tau,\sigma)$, define
\[
\tau':=\frac1{N!}\sum_{g\in\mathfrak S_N}
W_g\tau W_g^\dagger,
\qquad
\sigma':=\frac1{N!}\sum_{g\in\mathfrak S_N}
U_Y(g)\sigma U_Y(g)^\dagger.
\]
Then $\tau'\le M\pi_{R_0}\otimes\sigma'$, and Schur's lemma gives
$\tau'_{R_0}=\pi_{R_0}$.
Concavity of root fidelity and invariance of
$\omega$ imply
\begin{equation}
f(\omega,\tau')
\ge
\frac1{N!}\sum_{g\in\mathfrak S_N}
f(\omega,W_g\tau W_g^\dagger)
=
f(\omega,\tau).
\label{me:twirl}
\end{equation}
Fix such an invariant maximizing pair and retain the notation
$(\tau,\sigma)$.

Let $\mathcal E_\sigma$ be the spectral pinching of $\sigma$.
Since $\sigma$ is permutation invariant, 
each of its spectral
projections belongs to $\mathcal A_{B,N}$.
Thus the number $h_\sigma$ of projections defining $\mathcal E_\sigma$
satisfies
\begin{equation}
    \label{eq:spectral number}
    h_\sigma\le \dim\mathcal A_{B,N}=c_{d_B}(N).
\end{equation}
Set
$
\bar\omega:=\operatorname{id}_{R_0}\otimes\mathcal E_\sigma(\omega)$ and $
S_0:=\pi_{R_0}\otimes\sigma.$
Thus the states $\bar\omega$ and $S_0$ commute and are invariant under
$W_g$.
Write their complete joint spectral resolution as
\[
\bar\omega=\sum_{\ell=1}^v p_\ell t_\ell,
\qquad
S_0=\sum_{\ell=1}^v q_\ell t_\ell,
\]
where $t_\ell:=\Pi_\ell/\operatorname{Tr}(\Pi_\ell)$, the
$\Pi_\ell$ are orthogonal projections summing to $I_{R_0\otimes Y}$, and $(p_\ell)$, $(q_\ell)$ are probability vectors.
Each $\Pi_\ell$ is invariant on $R_0\otimes Y$.
Extending these projections by zero to $R\otimes Y$ gives nonzero,
mutually orthogonal projections in the permutation commutant on
$R\otimes Y\simeq(A\otimes B)^{\otimes N}$.
They are linearly independent, so the commutant dimension bound gives
\begin{equation}
\label{eq: joint number}
    v\le c_{d_Ad_B}(N).
\end{equation}
Moreover, the partial trace of each $\Pi_\ell$ commutes with the
irreducible representation on $R_0$.
Schur's lemma and normalization therefore imply
$(t_\ell)_{R_0}=\pi_{R_0}$.

We now apply Lemma~\ref{me:port} with target $\bar\omega$, marginal
$\pi_{R_0}$, and port state $\sigma$, and denote its output on
$\phi_{R_0X_0}$ by $\kappa_0$.
For $p_\ell q_\ell>0$, take $t=t_\ell$ in Lemma~\ref{me:entropy}.
On the support of $t_\ell$, we have $\bar\omega=p_\ell t_\ell$
and $S_0=q_\ell t_\ell$. Since $(t_\ell)_{R_0}=\pi_{R_0}$, it follows that
\[
\begin{aligned}
-\log F(\bar\omega,\kappa_0)
&\le D(t_\ell\|\bar\omega)
   + D((t_\ell)_{R_0}\|\pi_{R_0})
   + D(t_\ell\|S_0)
   - D\!\left(t_\ell\,\middle\|\,
       \frac{t_\ell+(M-1)S_0}{M}\right)\\
&= -\log p_\ell - \log q_\ell
   - \log\frac{M}{1+(M-1)q_\ell}\\
&= -\log\frac{p_\ell Mq_\ell}{1+(M-1)q_\ell}.
\end{aligned}
\]
Consequently, the same protocol satisfies
\begin{equation}
\label{me:irrep-port}
F(\bar\omega,\kappa_0)
\ge \max_\ell \frac{p_\ell Mq_\ell}{1+(M-1)q_\ell}
\ge \frac12\max_\ell p_\ell\min\{1,Mq_\ell\}.
\end{equation}
The first inequality holds also for $p_\ell q_\ell=0$, since the
corresponding term vanishes. The second uses
$\frac{Mq}{1+(M-1)q}\ge\frac12\min\{1,Mq\}$ for $0\le q\le1$.
Here the protocol is fixed by $\bar\omega$, $\pi_{R_0}$, and
$\sigma$; the spectral label $\ell$ selects only the auxiliary test
state in the entropy bound and is not a communicated message.

For the fixed state $\sigma$, define
\[
g_{M,\sigma}(\xi):=
\max_{\substack{
\tau\in\mathcal S(R_0\otimes Y)\\
\tau\le MS_0}}
F(\xi,\tau).
\]
Pinching a feasible state preserves feasibility because
$\operatorname{id}_{R_0}\otimes\mathcal E_\sigma(S_0)=S_0$.
Fidelity data processing therefore gives
$g_{M,\sigma}(\omega)\le g_{M,\sigma}(\bar\omega)$.
Next consider the measure-and-prepare channel
\[
\mathcal L(Z):=
\sum_{\ell=1}^v\operatorname{Tr}(\Pi_\ell Z)\,t_\ell.
\]
It fixes both
$\bar\omega$ and $S_0$.
Applying $\mathcal L$ to a feasible state preserves feasibility,
cannot decrease its fidelity with $\bar\omega$, and produces a
state of the form $\sum_\ell z_\ell t_\ell$, where
$\sum_\ell z_\ell=1$ and $0\le z_\ell\le Mq_\ell$.
Conversely, every such coefficient vector defines a feasible state.
Orthogonality of the supports thus yields
\begin{equation}
\begin{aligned}
g_{M,\sigma}(\omega)
&\le g_{M,\sigma}(\bar\omega)
\\
&=
\max_{\substack{
z_\ell\ge0,\ \sum_\ell z_\ell=1\\
z_\ell\le Mq_\ell}}
\left(\sum_\ell\sqrt{p_\ell z_\ell}\right)^2
\\
&\le
\left(
\sum_\ell\sqrt{p_\ell\min\{1,Mq_\ell\}}
\right)^2
\\
&\le
v^2\max_\ell p_\ell\min\{1,Mq_\ell\}.
\end{aligned}
\label{me:irrep-smoothing}
\end{equation}

Finally, Bob applies $\mathcal E_\sigma$ to the output and obtains
$\kappa:=\operatorname{id}_{R_0}\otimes\mathcal E_\sigma(\kappa_0)$.
Since $\operatorname{id}_{R_0}\otimes\mathcal E_\sigma(\kappa)=\kappa$,
Lemma~\ref{me:reverse-pinch}, fidelity data processing, Eqs.~\eqref{me:irrep-port},~\eqref{me:irrep-smoothing} and Eqs.~\eqref{eq:spectral number},~\eqref{eq: joint number} give
\[
\begin{aligned}
F(\omega,\kappa)
\ge \frac1{h_\sigma} F(\bar\omega,\kappa)
\ge \frac1{h_\sigma} F(\bar\omega,\kappa_0)
\ge \frac{g_{M,\sigma}(\omega)}{2h_\sigma v^2}
\ge
\frac{g_{M,\sigma}(\omega)}
{2c_{d_B}(N)c_{d_Ad_B}(N)^2}.
\end{aligned}
\]
Our choice of $\sigma$ ensures
$g_{M,\sigma}(\omega)=g_M(\omega)$, proving the claim.
\end{proof}

Having established the required preliminary results, we are
now ready to give the complete proof of Theorem~\ref{me:rounding}.
\begin{proof}[Proof of Theorem~\ref{me:rounding}]
Lemma~\ref{me:cap} proves the upper comparisons.
We now prove the lower bound.
The idea is first to construct a protocol
for each fixed permutation-invariant input by combining the
protocols supplied by Lemma~\ref{me:irreducible} for the individual
irreducible reference blocks.
The minimax lemma then yields a bound on the entanglement-assisted
value, and message thinning restores the original message budget.

Fix a permutation-invariant state $\rho\in\mathcal S(R)$, where $R\simeq A^{\otimes N}$.
Recall the decomposition \eqref{pre:sw-irrep-mixture} from
Section~\ref{sec:schur-weyl duality}:
\begin{equation}
\rho=\sum_{i=1}^L w_i\pi_i,
\qquad
\pi_i=\frac{P_i}{\operatorname{Tr}P_i},
\qquad
L\le\ell_A(N)\le c_{d_A}(N),
\label{me:schur}
\end{equation}
where the $P_i$ are mutually orthogonal projections onto irreducible
invariant subspaces $R_i\subseteq R$, their sum is the support
projection of $\rho$, and $w_i>0$ with $\sum_iw_i=1$.

Each $P_i$ commutes with the permutation representation.
Since the permutation matrices are real in the paired product
bases, the canonical purification $\phi^{\pi_i}$ is invariant under
$U_R(g)\otimes U_X(g)$.
Permutation covariance of $\mathcal N^{\otimes N}$ therefore makes
$\omega_i:=\omega_N(\pi_i)$ invariant under
$U_R(g)\otimes U_Y(g)$.
Moreover, every state satisfying
$\tau\le M\pi_i\otimes\sigma$ is supported on $R_i\otimes Y$.
Thus $g_{N,M}(\pi_i)$ is exactly the pointwise relaxation appearing
in Lemma~\ref{me:irreducible} for the reference block $R_i$.
Denote the resulting channel by
$\mathcal T_i\in\operatorname{EA}_N(M)$ and its output on
$\phi^{\pi_i}$ by
$\kappa_i:=
(\operatorname{id}_R\otimes\mathcal T_i)(\phi^{\pi_i})$.
Lemma~\ref{me:irreducible} gives
\begin{equation}
\begin{aligned}
F(\omega_i,\kappa_i)
\ge
\frac{g_{N,M}(\pi_i)}
{2c_{d_B}(N)c_{d_Ad_B}(N)^2}
\ge 
\frac{G_N(M)}
{2c_{d_B}(N)c_{d_Ad_B}(N)^2}.
\end{aligned}
\label{me:block-guarantee}
\end{equation}

We combine these block protocols into a protocol for the fixed
input $\rho$.
Choose finite realizations
$(\eta_i,\{\mathcal E_{ij}\}_{j=1}^M,
\{\mathcal D_{ij}\}_{j=1}^M)$ of $\mathcal T_i$, with shared
systems $L_iK_i$, and preshare
$\eta:=\bigotimes_{i=1}^L\eta_i$.
Set
$\mathbf L:=\bigotimes_iL_i$,
$\mathbf K:=\bigotimes_iK_i$, and
$P_0:=I_R-\sum_iP_i$.
Alice first measures the projections
$P_0^{\mathsf T},P_1^{\mathsf T},\ldots,P_L^{\mathsf T}$ on $X$.
On outcome $i\ge1$, she runs encoder $i$, obtains $j$, and sends
$(i,j)$.
On outcome $0$, she sends $(1,1)$.
More explicitly, her outcome functionals on
$\mathcal L(X\otimes\mathbf L)$ are
\begin{equation}
\begin{aligned}
\mathcal E^{(\rho)}_{ij}(Z)
:=
\mathcal E_{ij}\!\left(
\operatorname{Tr}_{L_{\ne i}}
\left[
(P_i^{\mathsf T}\otimes I_{\mathbf L})Z
(P_i^{\mathsf T}\otimes I_{\mathbf L})
\right]\right)
+
\delta_{i1}\delta_{j1}
\operatorname{Tr}\left[
(P_0^{\mathsf T}\otimes I_{\mathbf L})Z
\right],
\end{aligned}
\label{me:block-instrument}
\end{equation}
where $L_{\ne i}:=\bigotimes_{a\ne i}L_a$.
These functionals are completely positive and sum to the trace.
For the message $(i,j)$, Bob discards $K_{\ne i}$ and applies
$\mathcal D_{ij}$ to $K_i$.
The resulting $LM$-message protocol implements
\begin{equation}
\begin{aligned}
\mathcal T_\rho(Q)
=
\sum_{i=1}^L
\mathcal T_i(P_i^{\mathsf T}QP_i^{\mathsf T})
+
\operatorname{Tr}(P_0^{\mathsf T}Q)\,\xi,
\end{aligned}
\label{me:block-channel}
\end{equation}
where $\xi:=\mathcal D_{11}((\eta_1)_{K_1}).$

For the canonical purification of $\rho$, we have
$(I_R\otimes P_i^{\mathsf T})|\phi^\rho\rangle
=\sqrt{w_i}\,|\phi^{\pi_i}\rangle$,
and the $P_0$ outcome has zero probability.
Consequently, the output of this protocol is
\[
\kappa_\rho:=
(\operatorname{id}_R\otimes\mathcal T_\rho)(\phi^\rho)
=
\sum_{i=1}^L w_i\kappa_i.
\]
It remains to control the fidelity lost by measuring the reference
blocks.
On $\operatorname{supp}\rho\otimes Y$, let $\mathcal E_R$ be the
pinching defined by the $L$ projections $P_i\otimes I_Y$.
Then $\mathcal E_R(\kappa_\rho)=\kappa_\rho$, and
\begin{equation}
\mathcal E_R(\omega_N(\rho))
=
\sum_iw_i\omega_i.
\label{me:reference-blocks}
\end{equation}

Lemma~\ref{me:reverse-pinch}, the direct-sum fidelity formula, and Eqs~\eqref{me:schur},~\eqref{me:block-guarantee} now imply
\begin{equation*}
\begin{aligned}
F(\omega_N(\rho),\kappa_\rho)
\ge
\frac1L
F(\mathcal E_R(\omega_N(\rho)),\kappa_\rho)
=
\frac1L
\left(
\sum_iw_i\sqrt{F(\omega_i,\kappa_i)}
\right)^2
\ge
\frac{G_N(M)}
{2c_{d_A}(N)c_{d_B}(N)c_{d_Ad_B}(N)^2}.
\end{aligned}
\end{equation*}

The preceding protocol may depend on $\rho$.
To pass from these fixed-input constructions to the
entanglement-assisted value, set $K:=c_{d_A}(N)M$.
Since $LM\le K$, adding unused message labels makes every preceding
protocol a member of $\operatorname{EA}_N(K)$.
Thus
\[
b_K(\rho)\ge\sqrt{\frac{G_N(M)}
{2c_{d_A}(N)c_{d_B}(N)c_{d_Ad_B}(N)^2}}
\]
for every permutation-invariant $\rho$.
Lemma~\ref{me:minimax} then yields
\[
A_N(K)\ge\frac{G_N(M)}
{2c_{d_A}(N)c_{d_B}(N)c_{d_Ad_B}(N)^2}.
\]
Finally, Lemma~\ref{me:thinning} reduces the message budget to $M$
and gives
\[
A_N(M)
\ge
\frac M{K}A_N(K)
\ge
\frac{G_N(M)}
{2c_{d_A}(N)^2c_{d_B}(N)c_{d_Ad_B}(N)^2}
=
\frac{G_N(M)}{\mathfrak P_N}.
\]
Together with the upper comparisons, this proves the theorem.
\end{proof}

\subsection{Orthogonal Branch Decomposition and Operational Lower Bound}
\label{ms:section}
In this subsection, we partition $N$ copies of the channel $\mathcal N$
into blocks and decompose the Stinespring isometry of each block into
polynomially many orthogonal branches, each equipped with a Choi domination bound.
We then form product branches and combine them with coefficients chosen according to the message budget.
Together with the rounding theorem, this construction yields a lower bound on the optimal worst-input squared fidelity $A_N(M)$
and reduces the remaining analysis to bounding the smallest eigenvalue of a positive definite operator from below.

Recall that, for the channel $\mathcal N:A\to B$, $V_k:=V^{\otimes k}$ is a Stinespring isometry of $\mathcal N^{\otimes k}$, with its output regrouped as $B^{\otimes k}\otimes E^{\otimes k}$. Schur-Weyl decompositions of tensor-power Stinespring isometries have been developed in earlier work~\cite{Harrow2005,BennettEtAl2014}. Building on this representation-theoretic structure, the following proposition organizes the isometry into a polynomial-size family of mutually orthogonal branch operators, with the associated operators forming a POVM on the input system. Furthermore, Lemma~\ref{ms:flat} establishes an explicit Choi domination bound for each branch. The resulting orthogonal branch decomposition and the associated Choi domination bounds will be used directly in Lemma~\ref{mc:certificate} and may also be useful for finite-blocklength and asymptotic exponent analyses of other quantum information-processing tasks, such as channel interconversion~\cite{BennettEtAl2014,OufkirYaoBerta2026Interconversion}.

\begin{proposition}[Polynomial orthogonal branch decomposition]
\label{ms:decomposition}
There is a finite family of maps
$L_j:A^{\otimes k}\to B^{\otimes k}\otimes E^{\otimes k}$,
indexed by $\mathcal J$, such that
\begin{equation}
\label{ms:branches}
V_k=\sum_{j\in\mathcal J}L_j,
\qquad
L_j^\dagger L_{j'}=0\quad(j\ne j').
\end{equation}
The operators $R_j:=L_j^\dagger L_j$ satisfy $R_j\ge0$ and
$\sum_{j\in\mathcal J}R_j=I_{A^{\otimes k}}$,
so $\{R_j\}_{j\in\mathcal J}$ is a POVM on $A^{\otimes k}$.
Moreover, the number of branches satisfies
$L(k):=|\mathcal J|\le c_{d_Bd_E}(k)$.
\end{proposition}

\begin{proof}
The tensor-power isometry intertwines the permutation actions:
\[
V_kU_A(g)=(U_B(g)\otimes U_E(g))V_k,
\qquad \forall g\in\mathfrak S_k.
\]
Schur's lemma therefore gives
\[
V_k=
\bigoplus_{\lambda\in\mathcal Y_{d_A,k}}
T_\lambda\otimes I_{\mathcal V_\lambda},
\]
where $T_\lambda:U_\lambda^{(A)}\to U_\lambda^{(BE)}$.
Since $V_k$ is an isometry,
$T_\lambda^\dagger T_\lambda=I_{U_\lambda^{(A)}}$
for every $\lambda\in\mathcal Y_{d_A,k}$.

Comparing the Schur--Weyl decompositions of $B^{\otimes k}$,
$E^{\otimes k}$, and $(B\otimes E)^{\otimes k}$ identifies
\begin{equation}
\label{ms:intertwiners}
U_\lambda^{(BE)}
\cong
\bigoplus_{\mu,\nu}
U_\mu^{(B)}\otimes U_\nu^{(E)}
\otimes\mathbb C^{g_{\mu\nu\lambda}},
\end{equation}
where $\mu\in\mathcal Y_{d_B,k}$,
$\nu\in\mathcal Y_{d_E,k}$, and $g_{\mu\nu\lambda}$ is the
multiplicity of $\mathcal V_\lambda$ in
$\mathcal V_\mu\otimes\mathcal V_\nu$.
Choose isometric intertwiners
\[
C_{\mu\nu,\ell}^{\lambda}:
\mathcal V_\lambda\longrightarrow
\mathcal V_\mu\otimes\mathcal V_\nu,
\qquad
1\le\ell\le g_{\mu\nu\lambda},
\]
for all irreducible summands, with mutually orthogonal ranges
inside each $\mathcal V_\mu\otimes\mathcal V_\nu$.

Choose orthonormal bases $\{|b\rangle\}_b$ of $U_\mu^{(B)}$
and $\{|e\rangle\}_e$ of $U_\nu^{(E)}$, together with the
standard basis $\{|\ell\rangle\}_\ell$ of each
$\mathbb C^{g_{\mu\nu\lambda}}$.
Let $\mathcal J$ consist of the tuples
$j=(\lambda,\mu,b,\nu,e,\ell)$ with
$\lambda\in\mathcal Y_{d_A,k}$,
$\mu\in\mathcal Y_{d_B,k}$,
$\nu\in\mathcal Y_{d_E,k}$,
$1\le b\le m_\mu^{(B)}$,
$1\le e\le m_\nu^{(E)}$, and
$1\le\ell\le g_{\mu\nu\lambda}$.
We write $\lambda(j)$, $\mu(j)$, and $\nu(j)$ for the
corresponding representation labels.

For each such $j$, define
\begin{equation}
\label{ms:branch-definition}
\begin{aligned}
t_j
&:=
(\langle b|\otimes\langle e|\otimes\langle\ell|)
T_\lambda,
\\
W_jx
&:=
(|b\rangle\otimes I_{\mathcal V_\mu}
\otimes|e\rangle\otimes I_{\mathcal V_\nu})
C_{\mu\nu,\ell}^{\lambda}x,
\qquad x\in\mathcal V_\lambda.
\end{aligned}
\end{equation}
Here the bra defining $t_j$ acts on the corresponding
$(\mu,\nu)$-summand in \eqref{ms:intertwiners} and is extended
by zero on the other summands.
Thus $t_j:U_\lambda^{(A)}\to\mathbb C$ is a linear functional,
and
$W_j:\mathcal V_\lambda\to
B^{\otimes k}\otimes E^{\otimes k}$
is an isometry with
\(
\operatorname{Ran}W_j
\subseteq
(|b\rangle\otimes\mathcal V_\mu)
\otimes
(|e\rangle\otimes\mathcal V_\nu).
\)
Since the output Schur blocks, multiplicity basis vectors, and
chosen intertwiner ranges are mutually orthogonal,
it follows that
\[
W_j^\dagger W_j=I_{\mathcal V_{\lambda(j)}},
\qquad
W_j^\dagger W_{j'}=0\quad(j\ne j').
\]

Define $L_j$ to vanish outside the $\lambda$-th input Schur
block and to act on that block as
$W_j(t_j\otimes I_{\mathcal V_\lambda})$.
The isometric property of $W_j$ then gives
\begin{equation}
\label{ms:branch-form}
\begin{aligned}
L_j\big|_{U_\lambda^{(A)}\otimes\mathcal V_\lambda}
&=
W_j(t_j\otimes I_{\mathcal V_\lambda}),
\\
R_j\big|_{U_\lambda^{(A)}\otimes\mathcal V_\lambda}
&=
t_j^\dagger t_j\otimes I_{\mathcal V_\lambda}.
\end{aligned}
\end{equation}

For $u\in U_\lambda^{(A)}$ and $x\in\mathcal V_\lambda$,
expanding $T_\lambda u$ in the product bases of
\eqref{ms:intertwiners} yields
\[
V_k(u\otimes x)
=
\sum_{j:\lambda(j)=\lambda}(t_ju)W_jx
=
\sum_{j\in\mathcal J}L_j(u\otimes x).
\]
Hence $V_k=\sum_jL_j$ on the full input space.
The orthogonality of the ranges of $W_j$ also implies
$L_j^\dagger L_{j'}=0$ for $j\ne j'$.
Since $R_j=L_j^\dagger L_j\ge0$, we obtain
\[
\sum_jR_j
=
\Bigl(\sum_jL_j\Bigr)^\dagger
\Bigl(\sum_jL_j\Bigr)
=
V_k^\dagger V_k
=
I_{A^{\otimes k}},
\]
which proves \eqref{ms:branches} and the POVM property.

It remains to bound the number of branches.
We retain all the labels in $\mathcal J$, including those
corresponding to zero branch maps.
For fixed $\lambda$, \eqref{ms:intertwiners} gives
\[
\sum_{\mu,\nu}
m_\mu^{(B)}m_\nu^{(E)}g_{\mu\nu\lambda}
=
m_\lambda^{(BE)}.
\]
The left-hand side is precisely the number of
choices of \((\mu,b,\nu,e,\ell)\). Summing over $\lambda$ and using the fact that $\mathcal Y_{d_A,k}\subseteq\mathcal Y_{d_Bd_E,k}$ gives
\[
\begin{aligned}
L(k)
=
\sum_{\lambda\in\mathcal Y_{d_A,k}}
m_\lambda^{(BE)}
\le
\sum_{\lambda\in\mathcal Y_{d_Bd_E,k}}
\bigl(m_\lambda^{(BE)}\bigr)^2
=
c_{d_Bd_E}(k).
\end{aligned}
\]
This proves the claimed bound on the number of branches.
\end{proof}

The following lemma gives an explicit bound on the Choi operator
of each branch constructed in Proposition~\ref{ms:decomposition},
in terms of its POVM element and a normalized output state.

\begin{lemma}[Flat-branch certificate]
\label{ms:flat}
For each branch $j=(\lambda,\mu,b,\nu,e,\ell)\in\mathcal J$, define
\begin{equation}
\label{ms:cost}
d_j:=\frac{f_\lambda f_\mu}{f_\nu},\qquad
\sigma_j:=|b\rangle\langle b|\otimes\pi_\mu,
\end{equation}
where $\sigma_j$ is extended by zero outside its output Schur block.
Then
\begin{equation}
\label{ms:choi-cost}
J_{L_j}\le d_jR_j^{\mathsf T}\otimes\sigma_j,
\qquad 1\le d_j\le(d_Ad_B)^k.
\end{equation}
\end{lemma}

\begin{proof}
Use the conjugate reference space
$R_\lambda:=\overline{\mathcal V_\lambda}$ and define
$|\Phi_\lambda\rangle
:=f_\lambda^{-1/2}\sum_a|\overline a\rangle|a\rangle$,
$|\Psi_j\rangle:=(I_{R_\lambda}\otimes W_j)|\Phi_\lambda\rangle$,
and
$\tau_j:=\operatorname{Tr}_{E^{\otimes k}}
|\Psi_j\rangle\langle\Psi_j|$.
Since the permutation actions are trivial on the multiplicity
spaces, the intertwining property of
$C_{\mu\nu,\ell}^{\lambda}$ gives
$(U_B(g)\otimes U_E(g))W_j=W_jD_\lambda(g)$
for every $g\in\mathfrak S_k$.
Moreover, $|\Phi_\lambda\rangle$ is invariant under
$\overline{D_\lambda(g)}\otimes D_\lambda(g)$.
It follows that $|\Psi_j\rangle$ is invariant under
$\overline{D_\lambda(g)}\otimes U_B(g)\otimes U_E(g)$
for every $g\in\mathfrak S_k$.

The reference marginal of $\Psi_j$ is $I_{R_\lambda}/f_\lambda$.
Its other marginals are supported on
$|b\rangle\otimes\mathcal V_\mu$ and
$|e\rangle\otimes\mathcal V_\nu$.
Schur's lemma and normalization therefore give
\begin{equation}
\label{ms:marginals}
(\Psi_j)_B=|b\rangle\langle b|\otimes\pi_\mu=\sigma_j,
\qquad
(\Psi_j)_E=|e\rangle\langle e|\otimes\pi_\nu.
\end{equation}
Since $\Psi_j$ is pure, $\tau_j$ has the same nonzero eigenvalues
as its environment marginal. Hence
$\tau_j=P_j/f_\nu$, where $P_j$ is a projection satisfying
$\operatorname{rank}P_j=f_\nu$ and
$P_j\le I_{R_\lambda}\otimes
(|b\rangle\langle b|\otimes I_{\mathcal V_\mu})$.
In particular,
\[
J_{W_j}=f_\lambda\tau_j
\le d_j I_{R_\lambda}\otimes\sigma_j.
\]
Let $D_j:A^{\otimes k}\to\mathcal V_\lambda$ equal
$t_j\otimes I$ on the $\lambda$-th summand and zero elsewhere.
Then $L_j=W_jD_j$ and $R_j=L_j^\dagger L_j=D_j^\dagger D_j$.
The Choi congruence rule \eqref{mp:choi-rules} yields
\[
J_{L_j}
\le d_j D_j^{\mathsf T}\overline{D_j}\otimes\sigma_j
=d_jR_j^{\mathsf T}\otimes\sigma_j.
\]
The support bound $P_j\le I_{R_\lambda}\otimes
(|b\rangle\langle b|\otimes I_{\mathcal V_\mu})$ implies
$f_\nu\le f_\lambda f_\mu$, so $d_j\ge1$.
Also $f_\nu\ge1$, $f_\lambda\le d_A^k$, and
$f_\mu\le d_B^k$, proving the upper bound on $d_j$.
\end{proof}

We are now ready to construct an orthogonal branch decomposition
for $N$ copies of the channel $\mathcal N$.
Write $V_N:=V^{\otimes N}$ for a Stinespring isometry of
$\mathcal N^{\otimes N}$.
Choose a partition $N=\sum_{t=1}^T k_t$
and apply Proposition~\ref{ms:decomposition} to each block.
For a block of length $k$, write $L_{k,j}$ and $R_{k,j}$ for
the resulting branch maps and POVM effects, and write
$d_{k,j}$ and $\sigma_{k,j}$ for the corresponding quantities
from Lemma~\ref{ms:flat}.

For each $\mathbf j=(j_1,\ldots,j_T)$ with
$j_t\in[L(k_t)]$ for all $t\in[T]$, define
\begin{equation}
	\label{mc:product}
	\begin{aligned}
		L_{\mathbf j}:=\bigotimes_{t=1}^T L_{k_t,j_t},
		\qquad
		R_{\mathbf j}:=\bigotimes_{t=1}^T R_{k_t,j_t},
        \qquad
		d_{\mathbf j}:=\prod_{t=1}^T d_{k_t,j_t},
		\qquad
		\sigma_{\mathbf j}:=\bigotimes_{t=1}^T\sigma_{k_t,j_t}.
	\end{aligned}
\end{equation}
We further define the product of the universal states and
the associated normalization factor by
\begin{equation}
	\label{mc:product-universal}
	\sigma_{\mathrm p}
	:=\bigotimes_{t=1}^T\sigma_{\mathrm u,B,k_t},
	\qquad
	K_{\mathrm p}
	:=\prod_{t=1}^T\bigl[L(k_t)\ell_B(k_t)\bigr],
\end{equation}
where $\sigma_{\mathrm u,B,k}$ is the universal
permutation-invariant state defined in
\eqref{pre:sw-universal-state}.

The following lemma combines the product branches into a
contraction with a controlled Choi operator and an explicit
overlap with $V_N$.

\begin{lemma}[Product-branch certificate]
	\label{mc:certificate}
	For every $M\in\mathbb N$, define
	\begin{equation}
		\label{mc:weights}
		a_{\mathbf j}:=\min\left\{1,\frac{M}{d_{\mathbf j}}\right\},
		\qquad
		H_M:=\sum_{\mathbf j}a_{\mathbf j}R_{\mathbf j}.
	\end{equation}
	Then $H_M$ is positive definite. Moreover, the operators
	\begin{equation}
		\label{mc:certificate-operator}
		C_M:=
		\left(\sum_{\mathbf j}a_{\mathbf j}L_{\mathbf j}\right)
		H_M^{-1/2},
		\qquad
		\widehat C_M:=K_{\mathrm p}^{-1/2}C_M
	\end{equation}
	satisfy
	\begin{equation}
		\label{mc:certificate-bound}
		V_N^\dagger\widehat C_M
		=K_{\mathrm p}^{-1/2}H_M^{1/2},
		\qquad
		\widehat C_M^\dagger\widehat C_M\le I,
		\qquad
		J_{\widehat C_M}\le MI\otimes\sigma_{\mathrm p}.
	\end{equation}
\end{lemma}

\begin{proof}
Tensoring \eqref{ms:branches} gives
$V_N=\sum_{\mathbf j}L_{\mathbf j}$,
$L_{\mathbf j}^\dagger L_{\mathbf j'}
=\delta_{\mathbf j\mathbf j'}R_{\mathbf j}$, and
$\sum_{\mathbf j}R_{\mathbf j}=I$.
All $a_{\mathbf j}$ are positive, so
$H_M\ge(\min_{\mathbf j}a_{\mathbf j})I>0$.
Orthogonality then implies
\[
V_N^\dagger C_M=H_M^{1/2},\qquad
C_M^\dagger C_M
=H_M^{-1/2}\Bigl(\sum_{\mathbf j}
a_{\mathbf j}^2R_{\mathbf j}\Bigr)H_M^{-1/2}\le I,
\]
where $a_{\mathbf j}^2\le a_{\mathbf j}$.
Since $K_{\mathrm p}\ge1$, these prove the first two assertions.

For the Choi bound, first tensor \eqref{ms:choi-cost} to obtain
$
J_{L_{\mathbf j}}
\le
d_{\mathbf j}R_{\mathbf j}^{\mathsf T}
\otimes\sigma_{\mathbf j}.
$
Put
$\widehat R_{\mathbf j}
:=H_M^{-1/2}R_{\mathbf j}H_M^{-1/2}$,
so that
$\sum_{\mathbf j}a_{\mathbf j}\widehat R_{\mathbf j}=I$.
Applying the Choi congruence rule \eqref{mp:choi-rules}
to precomposition by $a_{\mathbf j}H_M^{-1/2}$ gives
\[
J_{a_{\mathbf j}L_{\mathbf j}H_M^{-1/2}}
\le
a_{\mathbf j}^2d_{\mathbf j}
\widehat R_{\mathbf j}^{\mathsf T}
\otimes\sigma_{\mathbf j}.
\]

For vectors $v_1,\ldots,v_D$, the operator Cauchy--Schwarz
inequality gives
\[
\left|\sum_{\ell=1}^D v_\ell\right\rangle
\left\langle\sum_{\ell=1}^D v_\ell\right|
\le
D\sum_{\ell=1}^D|v_\ell\rangle\langle v_\ell|.
\]
Apply this inequality to the unnormalized Choi vectors of the product branches
and then trace out
the environment.
Since the number of product branches is $\prod_tL(k_t)$, 
\[
J_{C_M}
\le
\left(\prod_tL(k_t)\right)
\sum_{\mathbf j}
J_{a_{\mathbf j}L_{\mathbf j}H_M^{-1/2}}.
\]
Since each $\sigma_{k,j}$ is permutation invariant, the universal-state domination property gives
$
\sigma_{k,j}
\le
\ell_B(k)\sigma_{\mathrm u,B,k}.
$
Taking tensor products yields
$\sigma_{\mathbf j}
\le(\prod_t\ell_B(k_t))\sigma_{\mathrm p}$.
Combining these bounds and using the definition of
$K_{\mathrm p}$ gives
\begin{align*}
J_{C_M}
&\le
K_{\mathrm p}
\sum_{\mathbf j}
a_{\mathbf j}^2d_{\mathbf j}
\widehat R_{\mathbf j}^{\mathsf T}
\otimes\sigma_{\mathrm p}
\\
&\le
M K_{\mathrm p}
\sum_{\mathbf j}
a_{\mathbf j}\widehat R_{\mathbf j}^{\mathsf T}
\otimes\sigma_{\mathrm p}
\\
&=
M K_{\mathrm p}I\otimes\sigma_{\mathrm p}.
\end{align*}
The second inequality uses
$a_{\mathbf j}d_{\mathbf j}\le M$.
Finally,
$J_{\widehat C_M}=K_{\mathrm p}^{-1}J_{C_M}
\le M I\otimes\sigma_{\mathrm p}$,
which proves the last assertion.
\end{proof}

The following proposition connects the product-branch construction
to the entanglement-assisted value $A_N(M)$ by applying the rounding theorem.
The resulting bound will be used in the next subsection, reducing
the remaining analysis to bounding the smallest eigenvalue of $H_M$
from below.

\begin{proposition}[Operational lower bound]
\label{mc:operational}
For any blocklength $N\in\mathbb N$ and message budget
$M\in\mathbb N$, let $H_M$ and $K_{\mathrm p}$ be the operator
and normalization factor defined in \eqref{mc:product}.
Then the entanglement-assisted value $A_N(M)$ satisfies
\begin{equation}
\label{mc:A-bound}
A_N(M)\ge
\frac{M}{M+1}
\frac{\lambda_{\min}(H_M)}{\mathfrak P_NK_{\mathrm p}},
\end{equation}
where $\mathfrak P_N$ is the polynomial factor
in Theorem~\ref{me:rounding}.
\end{proposition}

\begin{proof}
Set $D:=I-\widehat C_M^\dagger\widehat C_M$, so $0\le D\le I$.
The completion
\begin{equation}
\label{mc:completion}
\mathcal T_M(Q):=
\operatorname{Tr}_{E^{\otimes N}}(\widehat C_M Q\widehat C_M^\dagger)
+\operatorname{Tr}(DQ)\sigma_{\mathrm p}
\end{equation}
is CPTP, and
\[
J_{\mathcal T_M}=J_{\widehat C_M}
+D^{\mathsf T}\otimes\sigma_{\mathrm p}
\le(M+1)I\otimes\sigma_{\mathrm p}.
\]
Thus $\mathcal T_M\in\operatorname{NS}_N(M+1)$.

We next specify a Stinespring isometry for $\mathcal T_{M}$.
Choose a purification
$|\sigma_{\mathrm p}\rangle_{B^{\otimes N}E_{\mathrm f}}$
of $\sigma_{\mathrm p}$, and let $X'\simeq A^{\otimes N}$.
Define
\[
W_{\mathrm f}|\varphi\rangle
:=
|\sigma_{\mathrm p}\rangle_{B^{\otimes N}E_{\mathrm f}}
\otimes
\bigl(\sqrt D\,|\varphi\rangle\bigr)_{X'}.
\]
Then $W_{\mathrm f}^\dagger W_{\mathrm f}=D$, and tracing over
$E_{\mathrm f}X'$ gives
$\operatorname{Tr}_{E_{\mathrm f}X'}
(W_{\mathrm f}QW_{\mathrm f}^\dagger)
=\operatorname{Tr}(DQ)\sigma_{\mathrm p}$.
Define
\[
W_M
:=
\widehat C_M\oplus W_{\mathrm f}
:
A^{\otimes N}
\longrightarrow
B^{\otimes N}\otimes
\bigl(E^{\otimes N}\oplus(E_{\mathrm f}\otimes X')\bigr).
\]
Then
$W_M^\dagger W_M=\widehat C_M^\dagger\widehat C_M+D=I$,
and $W_M$ is a Stinespring isometry for $\mathcal T_{M}$.

Let $|\psi\rangle_{RA^{\otimes N}}$ be any normalized purified input,
and set
$\psi_{A^{\otimes N}}
:=\operatorname{Tr}_R|\psi\rangle\langle\psi|$.
Uhlmann's theorem and \eqref{mc:certificate-bound} give
\begin{align}
\label{mc:uniform-overlap}
F\bigl((\operatorname{id}_R\otimes\mathcal N^{\otimes N})(\psi),
(\operatorname{id}_R\otimes\mathcal T_M)(\psi)\bigr)
&\ge\bigl|\langle\psi|I_R\otimes
V_N^\dagger\widehat C_M|\psi\rangle\bigr|^2\notag\\
&=\frac{|\operatorname{Tr}(\psi_{A^{\otimes N}}H_M^{1/2})|^2}
{K_{\mathrm p}}
\ge\frac{\lambda_{\min}(H_M)}{K_{\mathrm p}}.
\end{align}
Here $V_N$ is embedded in the $E^{\otimes N}$ environmental
summand, which is orthogonal to the $E_{\mathrm f}\otimes X'$
summand associated with $W_{\mathrm f}$.
Thus $V_N^\dagger W_{\mathrm f}=0$.
Since the estimate is uniform in the input and $\mathcal T_M\in\operatorname{NS}_N(M+1)$, we have
$R_N(M+1)\ge\lambda_{\min}(H_M)/K_{\mathrm p}$.
Lemma~\ref{me:thinning} and Theorem~\ref{me:rounding} now yield
\[
A_N(M)\ge\frac{M}{M+1}A_N(M+1)
\ge\frac{M}{M+1}\frac{R_N(M+1)}{\mathfrak P_N},
\]
which proves \eqref{mc:A-bound}.
\end{proof}

\subsection{Uniform Operator Bounds and Finite-Blocklength Achievability}
\label{ma:section}
In this subsection, we present a uniform spectral bound for the
single-block moment operator in terms of the channel R\'enyi mutual information and a separate uniform bound for product POVMs
that remains valid when the input state is entangled across blocks.
Together with the operational lower bound established at the end of
the preceding subsection, we complete the achievability proof.
The proofs of the two uniform bounds are given in
Appendices~\ref{app:moment} and~\ref{app:adaptive}, respectively.

\begin{proposition}[Uniform single-block moment bound]
\label{ms:moment}
For the branch POVM $\{R_{k,j}\}_j$ from
Proposition~\ref{ms:decomposition} and the coefficients $d_{k,j}$
from Lemma~\ref{ms:flat}, set $J_k:=c_{d_Ad_B}(k)$.
Then, for every $0\le s\le1$,
\begin{equation}
\label{ms:moment-bound}
\Lambda_k(s):=\lambda_{\min}
\left(\sum_jd_{k,j}^{-s}R_{k,j}\right)
\ge J_k^{-s}2^{-kh(s)},
\end{equation}
where $h(s)=s\widetilde I_{1/(1+s)}(\mathcal N)$.
\end{proposition}

Let $H_1,\ldots,H_T$ be finite-dimensional Hilbert spaces,
and for each $t=1,\ldots,T$, let
$\{R_{t,j}\}_{j\in\mathcal J_t}$ be a finite POVM on $H_t$.
Associate with each outcome $j\in\mathcal J_t$ a real number
$c_{t,j}$ satisfying $0\le c_{t,j}\le C_t<\infty$.
For $s\in[0,1]$, define
$B_t(s):=\sum_j2^{-sc_{t,j}}R_{t,j}$.
For $b\in\mathbb R$, set
$e_t(b):=\max_{0\le s\le1}
\{-\log\lambda_{\min}(B_t(s))-sb\}$.
These maxima exist: $B_t(s)\ge2^{-sC_t}I$ and
$\lambda_{\min}(B_t(s))$ is positive and continuous on $[0,1]$.

\begin{proposition}[Uniform joint bound for product POVMs]
\label{ma:adaptive}
For every $\rho\in\mathcal S(\bigotimes_{t=1}^T H_t)$ and
$\mathbf b=(b_1,\ldots,b_T)\in\mathbb R^T$, define the joint outcome
distribution
$
P(j_1,\ldots,j_T):=
\operatorname{Tr}\left[\rho\bigotimes_{t=1}^T R_{t,j_t}\right].
$
Then
\begin{equation}
\label{ma:adaptive-bound}
\mathbb E_{\mathbf J\sim P}
2^{-\left[\sum_t(c_{t,J_t}-b_t)\right]_+}
\ge2^{-\sum_te_t(b_t)-\frac12\sqrt{\sum_tC_t^2}}.
\end{equation}
Equivalently, the operator
$
K(\mathbf b):=\sum_{\mathbf{j}}
2^{-\left[\sum_t(c_{t,j_t}-b_t)\right]_+}
\bigotimes_{t=1}^T R_{t,j_t}
$
satisfies
\begin{equation}
\label{ma:operator-bound}
K(\mathbf b)\ge
2^{-\sum_te_t(b_t)-\frac12\sqrt{\sum_tC_t^2}}I.
\end{equation}
\end{proposition}

We can now combine the operational lower bound in
Proposition~\ref{mc:operational} with these two estimates.
We first keep the block lengths arbitrary, which makes
the source of each finite-blocklength correction explicit,
and then choose a common maximal block length to recover
Theorem~\ref{ach:finite-blocklength}.

\begin{theorem}[Finite-length achievability]
\label{mc:finite}
Let \(r\ge0\) and \(N\in\mathbb N\). For any block decomposition
$
N=\sum_{t=1}^T k_t,
k_t\in\mathbb N,$ set $M_N:=\lfloor2^{Nr}\rfloor$.
Recall that $J_k=c_{d_Ad_B}(k)$ and
$L_0=\log(d_Ad_B)$.
Then the entanglement-assisted value $A_N(M_N)$ satisfies
the finite-blocklength bound
\begin{equation}
\label{mc:finite-bound}
\begin{aligned}
-\log A_N(M_N)
\le NE_*(r)
+\sum_{t=1}^T
\log\bigl[L(k_t)\ell_B(k_t)J_{k_t}\bigr]+\frac{L_0}{2}\sqrt{\sum_{t=1}^T k_t^2}
+\log\mathfrak P_N+2.
\end{aligned}
\end{equation}
Here $E_*(r)$ is defined in \eqref{mp:E},
$L(k)$ is the number of branches in the block decomposition,
$\ell_B(k)$ is the multiplicity sum for $B^{\otimes k}$,
and $\mathfrak P_N$ is the polynomial factor
in Theorem~\ref{me:rounding}.
\end{theorem}

\begin{proof}
Apply Proposition~\ref{ma:adaptive} to the branch POVMs on
$H_t=A^{\otimes k_t}$, taking
$R_{t,j}:=R_{k_t,j}$,
$c_{t,j}:=\log d_{k_t,j}$,
$C_t:=k_tL_0$, and $b_t:=k_tr$.
The POVM property follows from
Proposition~\ref{ms:decomposition}, and
$0\le c_{t,j}\le C_t$ follows from \eqref{ms:choi-cost}.
Since $\log d_{\mathbf j}=\sum_{t=1}^T c_{t,j_t}$
and $\sum_{t=1}^T b_t=Nr$, this gives
\begin{equation}
\label{mc:adaptive-application}
\sum_{\mathbf j}
2^{-[\log d_{\mathbf j}-Nr]_+}
\bigotimes_{t=1}^T R_{k_t,j_t}
\ge
2^{-\sum_{t=1}^T e_{t}(k_tr)
-\frac{L_0}{2}\sqrt{\sum_{t=1}^T k_t^2}}
I.
\end{equation}
With this choice, $\lambda_{\min}(B_t(s))=\Lambda_{k_t}(s)$. Proposition~\ref{ms:moment} therefore gives
\begin{equation}\label{mc:moment-legendre}
\begin{aligned}
e_t(k_tr)
&=\max_{0\le s\le1}
\{-\log\Lambda_{k_t}(s)-sk_tr\}\\
&\le\sup_{0\le s\le1}
\{k_t[h(s)-sr]+s\log J_{k_t}\}\le k_tE_*(r)+\log J_{k_t}.
\end{aligned}
\end{equation}

We extend the definition of $H_M$ from positive integers
to real $x>0$ by setting
\[
H_x:=
\sum_{\mathbf j}\min\{1,x/d_{\mathbf j}\}
\bigotimes_{t=1}^T R_{k_t,j_t}.
\]
For $x=2^{Nr}$, we have
\begin{align}
H_x
&=\sum_{\mathbf j}
2^{-[\log d_{\mathbf j}-Nr]_+}
\bigotimes_{t=1}^T R_{k_t,j_t}\notag\\
&\ge
2^{-\sum_{t=1}^T e_{t}(k_tr)
-\frac{L_0}{2}\sqrt{\sum_{t=1}^T k_t^2}}I\notag\\
&\ge
2^{-NE_*(r)-\sum_{t=1}^T\log J_{k_t}
-\frac{L_0}{2}\sqrt{\sum_{t=1}^T k_t^2}}I.
\label{mc:H-bound}
\end{align}
The first and second inequalities follow from
\eqref{mc:adaptive-application} and
\eqref{mc:moment-legendre}, respectively.

Write $M:=M_N=\lfloor x\rfloor$ and $\theta:=M/x$.
Since $x\ge1$, $1/2\le\theta\le1$, and, for every $d>0$,
\[
\min\{1,M/d\}\ge\theta\min\{1,x/d\}.
\]
It follows that $H_M\ge\theta H_x\ge H_x/2$.
Also $M/(M+1)\ge1/2$. Substituting \eqref{mc:H-bound}
into Proposition~\ref{mc:operational} therefore yields
\[
A_N(M)\ge
\frac{
2^{-NE_*(r)-\sum_{t=1}^T\log J_{k_t}
-\frac{L_0}{2}\sqrt{\sum_{t=1}^T k_t^2}}
}{
4\mathfrak P_N
\prod_{t=1}^T\bigl[L(k_t)\ell_B(k_t)\bigr]
}.
\]
Taking the negative logarithm proves \eqref{mc:finite-bound}.
\end{proof}

A suitable choice of block lengths yields
Theorem~\ref{ach:finite-blocklength}, the main result of this section,
and completes the achievability proof. 

\begin{proof}[Proof of Theorem~\ref{ach:finite-blocklength}]
The branch count satisfies $L(k)\le c_{d_Bd_E}(k)$,
and the multiplicity sum satisfies $\ell_B(k)\le c_{d_B}(k)$.
Together with $J_k=c_{d_Ad_B}(k)$, these bounds give
\[
L(k)\ell_B(k)J_k
\le c_{d_Bd_E}(k)c_{d_B}(k)c_{d_Ad_B}(k).
\]
Using $c_d(k)\le(k+1)^{d^2-1}$, we obtain
\begin{equation}
\label{mc:dimension-count}
\log\bigl[L(k)\ell_B(k)J_k\bigr]
\le\Gamma\log(k+1),
\end{equation}
where we recall that
$\Gamma=(d_Bd_E)^2+d_B^2+(d_Ad_B)^2-3$.

For $k\in\{1,\ldots,N\}$, set $T:=\lceil N/k\rceil$
and choose $k_t=k$ for $1\le t<T$ and
$k_T=N-(T-1)k$.
Then $1\le k_t\le k$, $\sum_{t=1}^T k_t=N$, and
\[
\sum_{t=1}^T
\log\bigl[L(k_t)\ell_B(k_t)J_{k_t}\bigr]
\le\Gamma\left\lceil\frac Nk\right\rceil\log(k+1),
\qquad
\sum_{t=1}^T k_t^2\le Nk.
\]
Substitution into \eqref{mc:finite-bound} proves \eqref{mp:finite}.
Finally, choose, for example, $k=\lceil\sqrt N\rceil$.
After division by $N$, all correction terms tend to zero
as $N\to\infty$.
This proves \eqref{ach:limsup} and completes
the achievability direction of Theorem~\ref{mp:main}.
\end{proof}

\section{Converse and Identification of the Exponents}
\label{mv:section}

This section proves the converse direction of Theorem~\ref{mp:main}
by bounding the simulation fidelity under non-signalling assistance.
Together with the achievability result, this identifies the exact strong-converse exponent.
We then derive consequences for the purified-distance error, non-signalling-assisted simulation,
and entanglement-assisted simulation using one-way quantum communication.

\begin{proposition}[Asymptotic converse]
\label{mv:finite}
Let $\mathcal N:A\to B$ be a finite-dimensional quantum channel.
For every classical communication rate $r\ge0$, the optimal
worst-input squared fidelity satisfies
\begin{equation}
\label{mv:asymptotic-converse}
\liminf_{N\to\infty}
-\frac1N\log A_N(\lfloor2^{Nr}\rfloor)
\ge E_*(r),
\end{equation}
where $E_*(r)$ is defined in \eqref{mp:E}.
\end{proposition}

\begin{proof}
We first establish a finite-blocklength bound on the
non-signalling-assisted value.
For every $N,M\in\mathbb N$ and $1/2\le\alpha\le 1$, we will show that
\begin{equation}
\label{mv:finite-result}
A_N(M)\le R_N(M)
\le
2^{-\frac{1-\alpha}{\alpha}
[N\widetilde I_\alpha(\mathcal N)-\log M]}.
\end{equation}
The first inequality follows from Lemma~\ref{me:cap}.

To prove the upper bound on $R_N(M)$, first fix
$1/2<\alpha<1$ and set
$\beta:=\alpha/(2\alpha-1)>1$ and
$s:=(1-\alpha)/\alpha=(\beta-1)/\beta\in(0,1)$. Consider an arbitrary channel
$\mathcal T\in\operatorname{NS}_N(M)$, and let
$R\simeq A^{\otimes N}$.
For each $\rho\in\mathcal S(R)$, recall that
$\omega_N(\rho)=
(\operatorname{id}_R\otimes\mathcal N^{\otimes N})(\phi^\rho)$
is the target output, and define the simulated output as
\[
\tau_\rho:=
(\operatorname{id}_R\otimes\mathcal T)(\phi^\rho).
\]
These two output states have the same reference marginal:
$(\omega_N(\rho))_R=(\tau_\rho)_R=\rho$.
The R\'enyi mutual-information inequality of
Leditzky, Wilde, and Datta
\cite[Proposition~2.8, Eq.~(2.17)]{LeditzkyWildeDatta2016}
therefore gives
\begin{equation}
\label{mv:holder-result}
\log F(\omega_N(\rho),\tau_\rho)
\le
-s\left[
\widetilde I_\alpha(R:B^{\otimes N})_{\omega_N(\rho)}
-
\widetilde I_\beta(R:B^{\otimes N})_{\tau_\rho}
\right].
\end{equation}
Here the inequality is expressed in our squared-fidelity convention.

It remains to bound the second mutual-information term
$\widetilde I_\beta(R:B^{\otimes N})_{\tau_\rho}$.
Since $\mathcal T\in\operatorname{NS}_N(M)$, there exists
$\sigma_{\mathcal T}\in\mathcal S(B^{\otimes N})$ such that
$J_{\mathcal T}\le M I_R\otimes\sigma_{\mathcal T}$.
This implies
\begin{equation}
\label{mv:state-cap}
\tau_\rho
=(\sqrt{\rho}\otimes I_{B^{\otimes N}})
J_{\mathcal T}
(\sqrt{\rho}\otimes I_{B^{\otimes N}})
\le M\rho\otimes\sigma_{\mathcal T}.
\end{equation}
We therefore obtain
\begin{equation}
\label{mv:domination-result}
\widetilde I_\beta(R:B^{\otimes N})_{\tau_\rho}
\le
\widetilde D_\beta
(\tau_\rho\|\rho\otimes\sigma_{\mathcal T})
\le
\widetilde D_\beta(\tau_\rho\|M^{-1}\tau_\rho)
=\log M.
\end{equation}
The first inequality follows from~\eqref{eq:ofstate},
using $(\tau_\rho)_R=\rho$.
The second follows from \eqref{mv:state-cap} and
\cite[Proposition~4]{MullerLennertEtAl2013}.

Combining \eqref{mv:holder-result} and
\eqref{mv:domination-result}, and taking the infimum over
the input marginal, gives
\begin{equation}
\label{mv:converse-chain}
\begin{aligned}
\inf_{\rho\in\mathcal S(R)}
F(\omega_N(\rho),\tau_\rho)
&\le
\inf_{\rho\in\mathcal S(R)}
2^{-s[
\widetilde I_\alpha(R:B^{\otimes N})_{\omega_N(\rho)}
-\log M]}\\
&=
2^{-s[
\widetilde I_\alpha(\mathcal N^{\otimes N})-\log M]}\\
&=
2^{-s[
N\widetilde I_\alpha(\mathcal N)-\log M]}.
\end{aligned}
\end{equation}
The first equality follows from~\eqref{mp:channelI}.
The second follows from Theorem~\ref{mp:additivity-theorem}.
The resulting upper bound is independent of $\mathcal T$.
Taking the supremum over
$\mathcal T\in\operatorname{NS}_N(M)$ therefore proves
\eqref{mv:finite-result} for $1/2<\alpha<1$.

To include $\alpha=1/2$, monotonicity in the R\'enyi order gives
$\widetilde I_\alpha(\mathcal N)
\ge\widetilde I_{1/2}(\mathcal N)$.
Thus, for every $1/2<\alpha<1$, we have
$R_N(M)\le
2^{-\frac{1-\alpha}{\alpha}
[N\widetilde I_{1/2}(\mathcal N)-\log M]}$.
Letting $\alpha$ approach $1/2$ from above establishes
\eqref{mv:finite-result} at the endpoint as well.
At $\alpha=1$, the upper bound in \eqref{mv:finite-result}
reduces to $R_N(M)\le1$ and therefore holds trivially.

Now fix $r\ge0$ and set $M_N:=\lfloor2^{Nr}\rfloor$.
Since $\log M_N\le Nr$, optimizing \eqref{mv:finite-result}
over $\alpha$ and using \eqref{mp:E} yields
\begin{equation}
\label{mv:optimized-converse}
A_N(M_N)\le R_N(M_N)
\le
\inf_{1/2\le\alpha\le 1}
2^{-N\frac{1-\alpha}{\alpha}
[\widetilde I_\alpha(\mathcal N)-r]}
=2^{-NE_*(r)}.
\end{equation}
Taking negative logarithms, dividing by $N$, and passing to
the lower limit proves \eqref{mv:asymptotic-converse}.
\end{proof}

Combining Proposition~\ref{mv:finite} with
Theorem~\ref{ach:finite-blocklength} establishes
Theorem~\ref{mp:main}: for every finite-dimensional quantum channel
$\mathcal N:A\to B$ and every classical communication rate $r\ge0$,
the limit exists and satisfies
\begin{equation}
\label{mv:exponent-limit}
E_{\mathrm{sc}}^{\mathrm{sim}}(\mathcal N,r)
=
\lim_{N\to\infty}
-\frac1N\log A_N(\lfloor2^{Nr}\rfloor)
=
\sup_{1/2\le\alpha\le1}
\frac{1-\alpha}{\alpha}
\bigl[\widetilde I_\alpha(\mathcal N)-r\bigr].
\end{equation}

We next record three consequences of this identification.
The first concerns the purified-distance error
$\varepsilon_N(M)$ defined in \eqref{mp:A}.
The relation $\varepsilon_N(M)=\sqrt{1-A_N(M)}$ implies
$1-\varepsilon_N(M)\in[A_N(M)/2,A_N(M)]$.
Thus, $1-\varepsilon_N(M)$ and $A_N(M)$ have the same
asymptotic exponential decay rate.
Together with Theorem~\ref{mp:main}, this gives the following corollary.

\begin{corollary}[Purified-distance strong-converse exponent]
\label{mv:purified-distance}
For every finite-dimensional quantum channel $\mathcal N:A\to B$
and every classical communication rate $r\ge0$,
\begin{equation}
\label{mv:purified-exponent}
\lim_{N\to\infty}
-\frac1N
\log\bigl(1-\varepsilon_N(\lfloor2^{Nr}\rfloor)\bigr)
=
\sup_{1/2\le\alpha\le1}
\frac{1-\alpha}{\alpha}
\bigl[\widetilde I_\alpha(\mathcal N)-r\bigr].
\end{equation}
\end{corollary}

The converse bound was established directly for the
non-signalling-assisted value.
Moreover, $A_N(M)\le R_N(M)$, since every entanglement-assisted
protocol is also non-signalling-assisted.
The achievability bound therefore applies under non-signalling
assistance as well, yielding the following corollary.

\begin{corollary}[Non-signalling-assisted strong-converse exponent]
\label{mv:ns-exponent}
Let $\mathcal N:A\to B$ be a finite-dimensional quantum channel.
Under non-signalling assistance, the optimal worst-input squared
fidelity for simulating $\mathcal N^{\otimes N}$ satisfies,
for every classical communication rate $r\ge0$,
\begin{equation}
\label{mv:ns-limit}
\lim_{N\to\infty}
-\frac1N\log R_N(\lfloor2^{Nr}\rfloor)
=
\sup_{1/2\le\alpha\le1}
\frac{1-\alpha}{\alpha}
\bigl[\widetilde I_\alpha(\mathcal N)-r\bigr].
\end{equation}
\end{corollary}

Finally, consider entanglement-assisted simulation using
one-way quantum communication.
For an integer $D\ge1$, Alice and Bob preshare a state
$\eta_{LK}$, with $L$ held by Alice and $K$ held by Bob.
Alice applies a CPTP encoding map
$\mathcal E:\mathcal L(A^{\otimes N}\otimes L)
\to\mathcal L(Q)$, where $\dim Q\le D$,
and sends $Q$ to Bob through a noiseless quantum channel.
Bob then applies a CPTP decoding map
$\mathcal D:\mathcal L(Q\otimes K)\to
\mathcal L(B^{\otimes N})$.
The resulting simulation channel is
\begin{equation}
\label{mv:quantum-protocol}
\mathcal T(Z)
=
\mathcal D\!\left[
(\mathcal E\otimes\operatorname{id}_K)
(Z\otimes\eta_{LK})
\right].
\end{equation}
Denote the class of such channels by
$\operatorname{EA}^{\mathrm q}_N(D)$ and define the optimal
worst-input squared fidelity as
\begin{equation}
\label{mv:quantum-value}
A_N^{\mathrm q}(D)
:=
\sup_{\mathcal T\in\operatorname{EA}^{\mathrm q}_N(D)}
\inf_{\rho\in\mathcal S(R)}F_\rho(\mathcal T).
\end{equation}
The quantum communication rate is $(\log D)/N$
qubits per channel use.
With free shared entanglement, teleportation
\cite{BennettEtAl1993Teleportation}
replaces the transmission of a $D$-dimensional quantum system
by a classical message with $D^2$ possible values.
Conversely, superdense coding
\cite{BennettWiesner1992DenseCoding}
transmits any of $D^2$ classical messages using
a $D$-dimensional quantum system.
Thus, quantum communication at rate $q$ corresponds to
classical communication at rate $2q$, and
Theorem~\ref{mp:main} yields the following corollary.

\begin{corollary}[Strong-converse exponent with quantum communication]
\label{mv:quantum-exponent}
Let $\mathcal N:A\to B$ be a finite-dimensional quantum channel.
Under entanglement assistance and one-way quantum communication,
the optimal worst-input squared fidelity for simulating
$\mathcal N^{\otimes N}$ satisfies,
for every quantum communication rate $q\ge0$,
\begin{equation}
\label{mv:quantum-limit}
\lim_{N\to\infty}
-\frac1N\log A_N^{\mathrm q}(\lfloor2^{Nq}\rfloor)
=
\sup_{1/2\le\alpha\le1}
\frac{1-\alpha}{\alpha}
\bigl[\widetilde I_\alpha(\mathcal N)-2q\bigr].
\end{equation}
\end{corollary}

\section{An Explicit Uniform Simulation Protocol}
\label{up:section}

In this section, we construct an explicit entanglement-assisted simulation protocol that works uniformly for all input states.
The shared entangled resource and Bob's decoding maps are fixed, while Alice's measurement is determined by a finite semidefinite program.
Its worst-input squared fidelity is within a factor polynomial in the blocklength of the optimal entanglement-assisted value.
The resulting protocol attains the optimal strong-converse exponent.

Let $\mathcal N:A\to B$ be a finite-dimensional quantum channel.
Fix $N,M\in\mathbb N$, where $N$ is the number of channel
copies to be simulated and $M$ is the number of available
classical messages.
The target channel $\mathcal N^{\otimes N}:X\to Y$ has input
system $X:=A^{\otimes N}$ and output system $Y:=B^{\otimes N}$.
Let $R\simeq X$ be the reference system.

We use the universal permutation-invariant state
$\sigma_{\mathrm u,B,N}$ and the Schur-block pinching map
$\mathcal E_{B,N}$ from \eqref{pre:sw-universal-state}
and \eqref{pre:sw-averaging}.
Bob holds $M$ port systems $Y_1,\ldots,Y_M$, each isomorphic
to $Y$.
Let $C$ be a system isomorphic to $Y$.
Alice holds $M$ copies $C_1,\ldots,C_M$ of $C$, with
$C_j$ paired with Bob's port $Y_j$.
Their total resource systems are
$\mathbf A_0:=C_1\otimes\cdots\otimes C_M$ and
$\mathbf Y:=Y_1\otimes\cdots\otimes Y_M$, respectively.
Set $\Sigma:=\sigma_{\mathrm u,B,N}^{\otimes M}$ and fix
paired product bases of $\mathbf A_0$ and $\mathbf Y$.
Alice and Bob preshare the fixed entangled resource state
\begin{equation}
|\eta_M\rangle_{\mathbf A_0\mathbf Y}
:=
(I_{\mathbf A_0}\otimes\Sigma^{1/2})
\sum_c|c\rangle_{\mathbf A_0}|c\rangle_{\mathbf Y}.
\label{cp:resource}
\end{equation}
We write $\eta_M:=|\eta_M\rangle\langle\eta_M|$ for its
density operator.
Equivalently, $|\eta_M\rangle$ is the tensor product of $M$
canonical purifications of $\sigma_{\mathrm u,B,N}$.
Upon receiving $j\in[M]$, Bob discards all ports except $Y_j$,
identifies the retained port with the output system $Y$,
and applies the Schur-block pinching map $\mathcal E_{B,N}$.
Thus his decoding map is
\begin{equation}
\mathcal D_j
:=
\mathcal E_{B,N}\circ
\operatorname{Tr}_{\mathbf Y\setminus Y_j},
\qquad j\in[M].
\label{cp:decoders}
\end{equation}
The shared state and decoding maps depend only on
$B$, $N$, and $M$.

Alice's POVM is the only variable in this protocol class.
The set of admissible measurements is
\begin{equation}
\mathcal P_M
:=\left\{
\Lambda=(\Lambda_1,\ldots,\Lambda_M):
\Lambda_j\ge0,\quad
\sum_{j=1}^M\Lambda_j=I_{X\mathbf A_0}
\right\}.
\label{cp:povm-domain}
\end{equation}
For $\Lambda\in\mathcal P_M$, Alice's outcome map is
$\mathcal E_{\Lambda,j}(Z):=\operatorname{Tr}(\Lambda_jZ)$.
The corresponding conditional maps before Bob's decoding
and the resulting simulation channel are
\begin{equation}
\begin{aligned}
\mathcal Z_{\Lambda,j}(Q)
&:=
(\mathcal E_{\Lambda,j}\otimes\operatorname{id}_{\mathbf Y})
(Q\otimes\eta_M),
\\
\mathcal T_\Lambda(Q)
&:=
\sum_{j=1}^M
\mathcal D_j\bigl(\mathcal Z_{\Lambda,j}(Q)\bigr).
\end{aligned}
\label{cp:channel}
\end{equation}
With the shared resource state and decoding maps fixed,
each protocol is specified by Alice's POVM.
We therefore identify this fixed-resource protocol class
with its POVM parameter set $\mathcal P_M$.
The set $\mathcal P_M$ is compact and convex, and
the induced map $\Lambda\mapsto\mathcal T_\Lambda$ is affine.

Define the optimal worst-input squared fidelity within the
fixed-resource protocol class $\mathcal P_M$ by
\begin{equation}
A_N^{\mathrm u}(M)
:=
\max_{\Lambda\in\mathcal P_M}
\min_{\rho\in\mathcal S(R)}
F_\rho(\mathcal T_\Lambda).
\label{cp:fixed-value}
\end{equation}
Continuity and compactness ensure that both extrema are attained. We establish the following bounds on $A_N^{\mathrm u}(M)$.
The proof is given in Appendix~\ref{app:fixed-resource-rounding}.

\begin{theorem}[Rounding within the fixed-resource class]
\label{cp:rounding}
For every finite-dimensional quantum channel $\mathcal N:A\to B$
and all $N,M\in\mathbb N$, the optimal worst-input squared
fidelity within the fixed-resource protocol class $\mathcal P_M$
satisfies
\begin{equation}
A_N(M)\ge A_N^{\mathrm u}(M)
\ge\frac{G_N(M)}{P_N^{\mathrm u}},
\label{cp:main-bound}
\end{equation}
where
$P_N^{\mathrm u}:=
2c_{d_A}(N)c_{d_B}(N)^2c_{d_Ad_B}(N)^2$.
Here $A_N(M)$ and $G_N(M)$ are, respectively,
the entanglement-assisted value and the pointwise-relaxed
value considered in Subsection~\ref{me:section}.
\end{theorem}

Next, we further characterize $A_N^{\mathrm u}(M)$ through a finite
semidefinite program
(SDP) and show how to recover an optimal measurement for Alice
from an optimal solution.
Relatedly, Fang, Wang, Tomamichel, and Berta~\cite{FangWangTomamichelBerta2019} also established an SDP characterization of the minimum error in quantum channel simulation under no-signalling assistance.

For an arbitrary $\Lambda\in\mathcal P_M$, Alice's outcome
$j$ induces the conditional map $\mathcal Z_{\Lambda,j}$.
Applying this map to the unnormalized Choi input
$|\Gamma_X\rangle_{RX}:=\sum_a|a\rangle_R|a\rangle_X$
gives its conditional Choi operator
\begin{equation}
X_j:=
(\operatorname{id}_R\otimes\mathcal Z_{\Lambda,j})
(|\Gamma_X\rangle\langle\Gamma_X|).
\label{cs:conditional-choi}
\end{equation}
To compute this operator, set $G:=I_R\otimes\Sigma^{1/2}$.
Regrouping the initial vector across
$R\mathbf Y:X\mathbf A_0$, we write
\[
|\Upsilon\rangle
:=
|\Gamma_X\rangle_{RX}
\otimes|\eta_M\rangle_{\mathbf A_0\mathbf Y}
=
(G\otimes I_{X\mathbf A_0})
\sum_{a,c}
|a,c\rangle_{R\mathbf Y}|a,c\rangle_{X\mathbf A_0}.
\]
Taking the partial trace after Alice's measurement gives
\begin{equation}
X_j
=
\operatorname{Tr}_{X\mathbf A_0}
\left[
(I_{R\mathbf Y}\otimes\sqrt{\Lambda_j})
|\Upsilon\rangle\langle\Upsilon|
(I_{R\mathbf Y}\otimes\sqrt{\Lambda_j})
\right]
=
G\Lambda_j^{\mathsf T}G.
\label{cs:forward-correspondence}
\end{equation}
Here and below, $\mathsf T$ denotes the full matrix transpose
in the paired bases of $X\mathbf A_0$ and $R\mathbf Y$.
Positivity and the POVM normalization imply
\[
X_j\ge0,
\qquad
\sum_{j=1}^MX_j
=
G\left(\sum_{j=1}^M\Lambda_j\right)^{\mathsf T}G
=
I_R\otimes\Sigma.
\]
This motivates the feasible set
\begin{equation}
\mathcal A_\Sigma
:=
\left\{
\mathbf X=(X_1,\ldots,X_M):
X_j\ge0,\quad
\sum_{j=1}^MX_j=I_R\otimes\Sigma
\right\}.
\label{cs:assemblages}
\end{equation}

In fact, describing Alice's measurement by its POVM
$\Lambda\in\mathcal P_M$ is equivalent to describing it
by its conditional Choi operators
$\mathbf X\in\mathcal A_\Sigma$.
Conversely, for any $\mathbf X\in\mathcal A_\Sigma$,
Alice's POVM is recovered by
\begin{equation}
\Lambda_j
=
\left(G^{-1}X_jG^{-1}\right)^{\mathsf T},
\qquad j\in[M].
\label{cs:povm-recovery}
\end{equation}
Since $\Sigma>0$, the operator $G$ is invertible.
The constraints defining $\mathcal A_\Sigma$ ensure that
$\Lambda_j\ge0$ and
$\sum_{j=1}^M\Lambda_j=I_{X\mathbf A_0}$.
Together with the fixed shared state \eqref{cp:resource}
and decoding maps \eqref{cp:decoders}, this POVM implements
a simulation channel $\mathcal T_{\mathbf X}:X\to Y$
whose Choi operator is
\begin{equation}
J_{\mathcal T_{\mathbf X}}
=
J(\mathbf X)
:=
\sum_{j=1}^M
(\operatorname{id}_R\otimes\mathcal D_j)(X_j).
\label{cs:choi-map}
\end{equation}

Let $J_0:=J_{\mathcal N^{\otimes N}}$ be the unnormalized
Choi operator of the target channel
$\mathcal N^{\otimes N}:X\to Y$.
Katariya and Wilde~\cite[Proposition~55]{KatariyaWilde2021}
established an SDP characterization of the root fidelity
between two quantum channels in terms of their Choi
operators.
Since $J(\mathbf X)$ depends linearly on $\mathbf X$,
we can incorporate the constraints characterizing the
fixed-resource class into their formulation and jointly
optimize over $\mathbf X$ and the fidelity variables.
This yields the following SDP:
\begin{equation}
\begin{aligned}
\text{maximize}\quad &t\\
\text{subject to}\quad
&X_j\ge0,\qquad j\in[M],\\
&\sum_{j=1}^MX_j=I_R\otimes\Sigma,\\
&\begin{pmatrix}
J_0&Z\\
Z^\dagger&J(\mathbf X)
\end{pmatrix}\ge0,\\
&\frac12\left[
\operatorname{Tr}_YZ+(\operatorname{Tr}_YZ)^\dagger
\right]\ge tI_R,
\qquad 0\le t\le1.
\end{aligned}
\label{cs:program}
\end{equation}
The variables are $X_1,\ldots,X_M\in\mathcal L(R\otimes\mathbf Y)$,
$Z\in\mathcal L(R\otimes Y)$, and $t\in\mathbb R$.
The coefficients of this SDP depend only on
$\mathcal N$, $N$, and $M$.

Each feasible solution of this SDP determines, through
\eqref{cs:povm-recovery}, an $M$-message
protocol in the fixed-resource class.
 The following theorem establishes the exact relation between
the optimal value of this SDP and $A_N^{\mathrm u}(M)$. The proof is given in Appendix~\ref{app:exact-sdp}.

\begin{theorem}[Exact SDP for the fixed-resource class]
\label{cs:exact}
The optimum $t_*$ of the semidefinite program
\eqref{cs:program} is attained and satisfies
\begin{equation}
t_*^2=A_N^{\mathrm u}(M).
\label{cs:exact-value}
\end{equation}
In particular, every optimal solution
$(\mathbf X_*,Z_*,t_*)$ yields an $M$-message protocol
$\mathcal T_{\mathbf X_*}$ whose worst-input squared
fidelity is $t_*^2$.
\end{theorem}

Choose an optimal solution $(\mathbf X_*,Z_*,t_*)$ and
recover the POVM $\Lambda_*$ using
\eqref{cs:povm-recovery}.
Fix this measurement and denote the resulting channel by
\begin{equation}
\mathcal T^{\mathrm u}_{N,M}:=\mathcal T_{\Lambda_*}.
\label{pr:channel}
\end{equation}
With the shared state $\eta_M$, the protocol proceeds as follows:
\begin{enumerate}
\item Alice measures $X\mathbf A_0$ with the POVM
$\{\Lambda_{*,j}\}_{j=1}^M$.
\item Alice sends the outcome $j\in[M]$ to Bob.
\item Bob retains $Y_j$, discards the other ports,
and applies $\mathcal E_{B,N}$ to the retained port.
\end{enumerate}
The shared state, measurement, and decoding maps are fixed
before the input is received. The protocol uses exactly
the message alphabet $[M]$.

The simulation protocol constructed above achieves the optimal
strong-converse exponent for entanglement-assisted channel simulation.

\begin{theorem}[Performance of the uniform simulation protocol]
\label{pr:theorem}
For every finite-dimensional quantum channel $\mathcal N:A\to B$
and all $N,M\in\mathbb N$, the protocol \eqref{pr:channel} satisfies
\begin{equation}
\frac{A_N(M)}{P_N^{\mathrm u}}
\le
\inf_{\rho\in\mathcal S(R)}
F_\rho(\mathcal T^{\mathrm u}_{N,M})
=A_N^{\mathrm u}(M)
\le A_N(M).
\label{pr:fidelity-bound}
\end{equation}
Moreover, for every classical communication rate $r\ge0$,
\begin{equation}
\lim_{N\to\infty}
-\frac1N\log\inf_{\rho\in\mathcal S(R)}
F_\rho(\mathcal T^{\mathrm u}_{N,\lfloor2^{Nr}\rfloor})
=\sup_{1/2\le\alpha\le1}
\frac{1-\alpha}{\alpha}
\bigl[\widetilde I_\alpha(\mathcal N)-r\bigr].
\label{pr:exponent}
\end{equation}
\end{theorem}

\begin{proof}
Theorems~\ref{cp:rounding} and~\ref{cs:exact}, together
with $A_N(M)\le G_N(M)$ from Lemma~\ref{me:cap}, give
\[
\frac{A_N(M)}{P_N^{\mathrm u}}
\le\frac{G_N(M)}{P_N^{\mathrm u}}
\le A_N^{\mathrm u}(M)
=\inf_\rho F_\rho(\mathcal T^{\mathrm u}_{N,M})
\le A_N(M).
\]

For $r\ge0$, set $M_N:=\lfloor2^{Nr}\rfloor$.
Equation~\eqref{pr:fidelity-bound} gives
\[
-\frac1N\log A_N(M_N)
\le
-\frac1N\log\inf_\rho
F_\rho(\mathcal T^{\mathrm u}_{N,M_N})
\le
-\frac1N\log A_N(M_N)
+\frac{\log P_N^{\mathrm u}}N.
\]
Since $\log P_N^{\mathrm u}=O(\log(N+1))$,
taking limits and applying \eqref{mv:exponent-limit}
proves \eqref{pr:exponent}.
\end{proof}

\section*{Acknowledgments}
This research was supported by the National Natural Science Foundation of China under Grant No. 62571166.

\bigskip

\noindent\textbf{Use of generative AI.}
We used ChatGPT 6 Astra for literature searches, interactive discussions, proof exploration, and manuscript drafting and revision. We formulated the research questions, set the research direction, and devised the methods. We determined the structure and presentation of the manuscript, reviewed and revised the text, and verified the mathematical content. We take full responsibility for the final manuscript.

\appendix

\subsection{Auxiliary Results for Polynomial Rounding}
\label{app:rounding}

\subsubsection{Message thinning}
\label{app:thinning}

\begin{proof}[Proof of Lemma~\ref{me:thinning}]
Write a $K$-message realization of $\mathcal T$ as
$\mathcal T=\sum_{j=1}^K\mathcal D_j\circ\mathcal Z_j$.
For each $m$-element subset $J\subseteq[K]$, choose $j_0(J)\in J$.
Alice retains outcomes in $J$ and assigns every other outcome to
$j_0(J)$; Bob uses the original decoder for the resulting label.
After identifying $J$ with $[m]$, this is an $m$-message protocol
with channel
\[
\mathcal T_J
=\sum_{j\in J}\mathcal D_j\circ\mathcal Z_j
+\mathcal D_{j_0(J)}\circ
\left(\sum_{j\notin J}\mathcal Z_j\right)
\ge_{\mathrm{CP}}
\sum_{j\in J}\mathcal D_j\circ\mathcal Z_j.
\]
Use shared randomness to choose $J$ uniformly. This finite random
choice is included in the preshared state, and the averaged channel
$\mathcal T'=\binom{K}{m}^{-1}\sum_{|J|=m}\mathcal T_J$
belongs to $\operatorname{EA}_N(m)$.
Every $j\in[K]$ occurs in $\binom{K-1}{m-1}$ subsets, so
\[
\begin{aligned}
\mathcal T'
\ge_{\mathrm{CP}}
\binom{K}{m}^{-1}
\sum_{\substack{J\subseteq[K]\\ |J|=m}}
\sum_{j\in J}\mathcal D_j\circ\mathcal Z_j
=
\frac{\binom{K-1}{m-1}}{\binom{K}{m}}
\sum_{j=1}^K\mathcal D_j\circ\mathcal Z_j
=\frac mK\mathcal T.
\end{aligned}
\]

For every input $\rho\in\mathcal S(R)$, define the output states
$\kappa_\rho:=(\operatorname{id}_R\otimes\mathcal T)(\phi^\rho)$
and
$\kappa'_\rho:=(\operatorname{id}_R\otimes\mathcal T')(\phi^\rho)$.
The CP domination above implies
$\kappa'_\rho\ge(m/K)\kappa_\rho$.
Operator monotonicity of the square root gives
\[
\begin{aligned}
\sqrt{F_\rho(\mathcal T')}
&=\operatorname{Tr}\sqrt{
\sqrt{\omega_N(\rho)}\,
\kappa'_\rho\sqrt{\omega_N(\rho)}}
\\
&\ge\sqrt{\frac mK}\,
\operatorname{Tr}\sqrt{
\sqrt{\omega_N(\rho)}\,
\kappa_\rho\sqrt{\omega_N(\rho)}}
=\sqrt{\frac mK F_\rho(\mathcal T)}.
\end{aligned}
\]
Squaring, taking the infimum over input states, and then taking
the supremum over $\mathcal T\in\operatorname{EA}_N(K)$
proves $A_N(m)\ge(m/K)A_N(K)$.
\end{proof}

\subsubsection{Root-fidelity minimax and symmetric inputs}
\label{app:minimax}

\begin{proof}[Proof of Lemma~\ref{me:minimax}]
The first equality in \eqref{me:minimax-eq} follows from the
root-fidelity minimax result of
\cite[Lemma~1 and Eq.~(7)]{CaoJainTomamichel2024}, applied to the
target $\mathcal N^{\otimes N}$ and the protocol class
$\operatorname{EA}_N(K)$.

It remains to show that the infimum can be restricted to
permutation-invariant input states.
Permutation covariance of
\(\mathcal N^{\otimes N}\), closure of
\(\operatorname{EA}_N(K)\) under the corresponding input and output
permutations, and unitary invariance of fidelity
 imply
$b_K(U_R(g)\rho U_R(g)^\dagger)=b_K(\rho)$ for
$g\in\mathfrak S_N$. By the input convexity in
\cite[Lemma~1]{CaoJainTomamichel2024}, each function
$\rho\mapsto\sqrt{F_\rho(\mathcal T)}$ is convex. Their pointwise
supremum $b_K$ is therefore convex as well.
The averaged state
$\bar\rho=(N!)^{-1}\sum_{g\in\mathfrak S_N}
U_R(g)\rho U_R(g)^\dagger$ is permutation invariant and satisfies
\[
b_K(\bar\rho)
\le\frac1{N!}\sum_{g\in\mathfrak S_N}
b_K(U_R(g)\rho U_R(g)^\dagger)
=b_K(\rho).
\]
Every input can therefore be replaced by an invariant input without
increasing its value, proving the second equality in
\eqref{me:minimax-eq}.
\end{proof}

\subsubsection{Entropy bound for the port protocol}
\label{app:entropy}

\begin{proof}[Proof of Lemma~\ref{me:entropy}]
Define
$
\Omega_t:=
\frac1M\sum_{j=1}^M
t_{RB_j}\otimes\sigma_{B_{\ne j}}.
$
The entropy--fidelity inequality
\cite[Lemma~31]{LiYao2024} states that
\begin{equation}
-\log F(\xi,\zeta)
\le D(\tau\|\xi)+D(\tau\|\zeta)
\label{me:entropy-fidelity}
\end{equation}
for states $\xi,\zeta,\tau$.
Apply it with
$(\xi,\zeta,\tau)=(\Omega_\omega,S,\Omega_t)$.
For fixed $\sigma$ and $M$, appending $M-1$ copies of $\sigma$
and placing the input $B$ register uniformly among the $M$ ports
defines a CPTP map that leaves $R$ unchanged.
This map sends $t$ to $\Omega_t$ and $\omega$ to $\Omega_\omega$.
Data processing therefore gives
$D(\Omega_t\|\Omega_\omega)\le D(t\|\omega)$.
Since $(\Omega_t)_R=t_R$, adding and subtracting
$\log(t_R\otimes\sigma^{\otimes M})$ gives
\begin{align}
D(\Omega_t\|S)
&=
\operatorname{Tr}\Omega_t
\left[
\log\Omega_t
-\log\bigl(t_R\otimes\sigma^{\otimes M}\bigr)
\right]
+
\operatorname{Tr}\Omega_t
\left[
\log\bigl(t_R\otimes\sigma^{\otimes M}\bigr)
-\log\bigl(\rho\otimes\sigma^{\otimes M}\bigr)
\right]
\notag\\
&=
D\bigl(\Omega_t\|t_R\otimes\sigma^{\otimes M}\bigr)
+D(t_R\|\rho).
\end{align}
It follows that
\begin{equation}
-\log F(\Omega_\omega,S)
\le D(t\|\omega)+D(t_R\|\rho)
+D(\Omega_t\|t_R\otimes\sigma^{\otimes M}).
\label{me:entropy-intermediate}
\end{equation}

It remains to control the final term in
\eqref{me:entropy-intermediate}. Put $Y_j:=t_{RB_j}\otimes\sigma_{B_{\ne j}}$ and
$S_t:=t_R\otimes\sigma^{\otimes M}$, so that
$\Omega_t=M^{-1}\sum_jY_j$.
Applying Donald's identity to the uniform ensemble $\{M^{-1}, Y_j\}_{j=1}^M$ gives
\begin{equation}
\frac1M\sum_jD(Y_j\|S_t)
=D(\Omega_t\|S_t)+\frac1M\sum_jD(Y_j\|\Omega_t).
\label{me:donald-identity}
\end{equation}
Tensor-product additivity gives
\(D(Y_j\|S_t)=D(t\|t_R\otimes\sigma)\) for every \(j\), while
permutation symmetry among the ports gives
\(D(Y_j\|\Omega_t)=D(Y_1\|\Omega_t)\). Substituting these relations into
\eqref{me:donald-identity} yields
\begin{equation}
\label{eq:Donald}
    D(t\|t_R\otimes\sigma)
=
D(\Omega_t\|S_t)
+
D(Y_1\|\Omega_t).
\end{equation}

Taking the partial trace over all port systems except the first gives
$
\operatorname{Tr}_{B_{\ne1}}Y_1=t$ and $
\operatorname{Tr}_{B_{\ne1}}\Omega_t
=
\frac{t+(M-1)t_R\otimes\sigma}{M}.
$
Data processing therefore implies
\[
D(Y_1\|\Omega_t)
\ge
D\left(
t\middle\|
\frac{t+(M-1)t_R\otimes\sigma}{M}
\right).
\]
Combining this inequality with \eqref{eq:Donald} gives
\[
D\bigl(
\Omega_t\|t_R\otimes\sigma^{\otimes M}
\bigr)
\le
D(t\|t_R\otimes\sigma)
-
D\left(
t\middle\|
\frac{t+(M-1)t_R\otimes\sigma}{M}
\right).
\]
Substitution into \eqref{me:entropy-intermediate} proves
\eqref{me:entropy-difference}.
\end{proof}

\subsection{Proof of the Uniform Single-Block Moment Bound}
\label{app:moment}

This appendix proves Proposition~\ref{ms:moment}.
We first relate the branch coefficients to the spectrum of
a channel output after Schur-block pinching.
The auxiliary spectral statement is used only in the proof
of the moment bound.

Throughout this appendix, fix a blocklength $k\ge1$ and use
the branch construction in the proof of
Proposition~\ref{ms:decomposition}.
We suppress the blocklength index and write
$R_j:=R_{k,j}$ and $d_j:=d_{k,j}$.
The maps $t_j,W_j$ are defined in \eqref{ms:branch-definition},
and the coefficients $d_j$ are given by \eqref{ms:cost}.

Fix an input Schur label $\lambda$ and a unit vector
$u\in U_\lambda^{(A)}$.
Set $R:=R_\lambda=\overline{\mathcal V_\lambda}$ and
consider the physical input state
$\rho_{\lambda,u}:=|u\rangle\langle u|\otimes\pi_\lambda$.
With corresponding orthonormal bases of $\mathcal V_\lambda$ and $R$,
choose its purification
\[
|\Phi_{\lambda,u}\rangle
:=\frac1{\sqrt{f_\lambda}}
\sum_a|\overline a\rangle_R\otimes|u\rangle\otimes|a\rangle.
\]
For every branch with $\lambda(j)=\lambda$, write
\[
|\Psi_j\rangle
:=\frac1{\sqrt{f_\lambda}}
\sum_a|\overline a\rangle_R\otimes W_j|a\rangle.
\]
The branch construction gives
\begin{equation}
\begin{aligned}
|\Omega\rangle
&:=(I_R\otimes V_k)|\Phi_{\lambda,u}\rangle
=\sum_{j:\lambda(j)=\lambda}(t_ju)|\Psi_j\rangle,\\
\omega
&:=\operatorname{Tr}_{E^{\otimes k}}|\Omega\rangle\langle\Omega|,
\qquad
\rho_R:=\omega_R=I_R/f_\lambda.
\end{aligned}
\label{app:moment-input}
\end{equation}
The intertwining property of $V_k$ also implies
\begin{equation}
\bigl(\overline{D_\lambda(g)}\otimes U_B(g)\otimes U_E(g)\bigr)
|\Omega\rangle=|\Omega\rangle,
\qquad g\in\mathfrak S_k.
\label{app:moment-invariance}
\end{equation}

Fix $0<s\le1$ and put $\alpha=1/(1+s)$.
For positive operators $\eta$ and $\zeta$, define
\[
Q_\alpha(\eta\|\zeta)
:=\operatorname{Tr}(\zeta^{s/2}\eta\zeta^{s/2})^\alpha,
\qquad
g_\alpha(\eta,\zeta):=Q_\alpha(\eta\|\zeta)^{1/\alpha}.
\]
For states, these definitions give
$g_\alpha(\eta,\zeta)=2^{-s\widetilde D_\alpha(\eta\|\zeta)}$,
with the value zero when the divergence is infinite.

Recall that the Schur-block pinching and the permutation average
on $B^{\otimes k}$ are
\[
\mathcal E_{B,k}(Z)
=\sum_\mu P_\mu^{(B)}ZP_\mu^{(B)},
\qquad
\mathcal W_{B,k}(Z)
=\frac1{k!}\sum_{g\in\mathfrak S_k}
U_B(g)ZU_B(g)^\dagger.
\]

\begin{lemma}[Universal-state comparison and spectral identities]
\label{ms:spectral}
Set $\xi:=\rho_R\otimes\sigma_{\mathrm u,B,k}$ and define
$\overline\omega
:=(\operatorname{id}_R\otimes\mathcal E_{B,k})(\omega)$.
Recall that $J_k=c_{d_Ad_B}(k)$.
Then
\begin{equation}
g_\alpha(\omega,\xi)
\ge\ell_B(k)^{-s}
2^{-s\widetilde I_\alpha(\mathcal N^{\otimes k})}.
\label{ms:center-chain}
\end{equation}
Moreover, there exist $v\le J_k$, positive weights
$w_1,\ldots,w_v$ summing to one, and pairwise orthogonal
projections $\Pi_1,\ldots,\Pi_v$ with
$\operatorname{rank}\Pi_a=f_{\nu(a)}$ for each $a$, such that
\begin{equation}
\begin{aligned}
\overline\omega
&=\sum_{a=1}^v\frac{w_a}{f_{\nu(a)}}\Pi_a,\\
\sum_{a=1}^v w_a
\left(\frac{f_\lambda f_{\mu(a)}}{f_{\nu(a)}}\right)^{-s}
&=\sum_{j:\lambda(j)=\lambda}d_j^{-s}|t_ju|^2.
\end{aligned}
\label{ms:spectral-identities}
\end{equation}
Here $\mu(a)$ is the output Schur label of $\Pi_a$, and
$\nu(a)$ is its joint $RB$ irreducible-representation label.
\end{lemma}

\begin{proof}
\emph{Comparison with the universal state.}
For $\sigma\in\mathcal S(B^{\otimes k})$, set
\[
X_\sigma
:=\omega^{1/2}(\rho_R^s\otimes\sigma^s)\omega^{1/2}.
\]
The operators
$
X_\sigma$ and $
(\rho_R^{s/2}\otimes\sigma^{s/2})\omega
(\rho_R^{s/2}\otimes\sigma^{s/2})
$
have the same nonzero eigenvalues. Consequently,
\[
Q_\alpha(\omega\|\rho_R\otimes\sigma)
=\operatorname{Tr}X_\sigma^\alpha.
\]
For $0<s\le1$, the operator concavity of $x\mapsto x^s$ gives
$X_{t\sigma+(1-t)\tau}\ge tX_\sigma+(1-t)X_\tau$
for $0\le t\le1$.
Operator monotonicity and concavity of the $\alpha$-power then yield
\[
\operatorname{Tr}X_{t\sigma+(1-t)\tau}^\alpha
\ge t\operatorname{Tr}X_\sigma^\alpha
+(1-t)\operatorname{Tr}X_\tau^\alpha.
\]
Thus $\sigma\mapsto Q_\alpha(\omega\|\rho_R\otimes\sigma)$ is
concave. Joint invariance of $\omega$ and invariance of $\rho_R$
imply that its value is unchanged when $\sigma$ is replaced by
$U_B(g)\sigma U_B(g)^\dagger$. Consequently,
\begin{equation}
\begin{aligned}
Q_\alpha
\bigl(
\omega\|\rho_R\otimes\mathcal W_{B,k}(\sigma)
\bigr)
\ge
\frac{1}{k!}\sum_{g\in\mathfrak S_k}
Q_\alpha
\bigl(
\omega\|\rho_R\otimes
U_B(g)\sigma U_B(g)^\dagger
\bigr)=
Q_\alpha(\omega\|\rho_R\otimes\sigma).
\end{aligned}
\end{equation}
We may therefore maximize $g_\alpha$ over permutation-invariant
output states. Every such state satisfies
$\sigma\le\ell_B(k)\sigma_{\mathrm u,B,k}$
by the universal-state domination property following
\eqref{pre:sw-universal-state}. Hence
$X_\sigma\le\ell_B(k)^sX_{\sigma_{\mathrm u,B,k}}$ and
\[
g_\alpha(\omega,\rho_R\otimes\sigma)
\le\ell_B(k)^s g_\alpha(\omega,\xi).
\]
It follows that
\[
\ell_B(k)^s g_\alpha(\omega,\xi)
\ge\max_\sigma g_\alpha(\omega,\rho_R\otimes\sigma)
=2^{-s\widetilde I_\alpha(R:B^{\otimes k})_\omega}
\ge2^{-s\widetilde I_\alpha(\mathcal N^{\otimes k})}.
\]
The last inequality follows because the input
\(\rho_{\lambda,u}\) is among the inputs over which
\(\widetilde I_\alpha(\mathcal N^{\otimes k})\) is optimized.
This proves \eqref{ms:center-chain}.

\emph{Spectral decomposition and polynomial count.}
Output Schur pinching preserves the joint $RB$ invariance.
For each output label $\mu$, decompose the joint representation as
\[
R\otimes\operatorname{Ran}P_\mu^{(B)}
\cong\bigoplus_\nu
\mathcal M_{\mu\nu}\otimes\overline{\mathcal V_\nu},
\]
where $\mathcal M_{\mu\nu}$ is the corresponding multiplicity
space. Schur's lemma gives
\[
\overline\omega
=\bigoplus_{\mu,\nu}X_{\mu\nu}\otimes
\frac{I_{\overline{\mathcal V_\nu}}}{f_\nu},
\qquad X_{\mu\nu}\ge0,
\qquad\sum_{\mu,\nu}\operatorname{Tr}X_{\mu\nu}=1.
\]
Diagonalize the multiplicity operators and retain their positive
eigenvalues. On their supports, write
\[
X_{\mu\nu}=\sum_r w_{\mu\nu r}
|x_{\mu\nu r}\rangle\langle x_{\mu\nu r}|.
\]
The projections
\[
\Pi_{\mu\nu r}
:=|x_{\mu\nu r}\rangle\langle x_{\mu\nu r}|
\otimes I_{\overline{\mathcal V_\nu}}
\]
are invariant, pairwise orthogonal, and have rank $f_\nu$.
Consequently,
\begin{equation}
\overline\omega
=
\sum_{\mu,\nu,r}
\frac{w_{\mu\nu r}}{f_\nu}
\bigl(
|x_{\mu\nu r}\rangle\langle x_{\mu\nu r}|
\otimes I_{\overline{\mathcal V_\nu}}
\bigr)
=
\sum_{\mu,\nu,r}
\frac{w_{\mu\nu r}}{f_\nu}\Pi_{\mu\nu r}.
\label{ms:omega-spectral-decomposition}
\end{equation}
Relabeling $(\mu,\nu,r)$ by $a$ gives the first line of
\eqref{ms:spectral-identities}.

To bound their number, embed the reference into
$\overline A^{\otimes k}$ using the intertwining isometry
\[
\iota:R\longrightarrow\overline A^{\otimes k},
\qquad
\iota|\overline a\rangle
=|\overline u\rangle\otimes|\overline a\rangle.
\]
The range of $\iota$ is an invariant copy of
$\overline{\mathcal V_\lambda}$.
Extending each $\Pi_a$ by zero gives
\[
\widehat\Pi_a
:=(\iota\otimes I_{B^{\otimes k}})\Pi_a
(\iota^\dagger\otimes I_{B^{\otimes k}}).
\]
These are nonzero pairwise orthogonal projections commuting with
$\overline{U_A(g)}\otimes U_B(g)$.
Under the canonical regrouping, this is the permutation
representation on $(\overline A\otimes B)^{\otimes k}$.
The commutant dimension bound from the preliminaries therefore gives
\begin{equation}
v\le\dim\mathcal A_{\overline A\otimes B,k}
=c_{d_Ad_B}(k)=J_k.
\label{ms:compressed-count}
\end{equation}

\emph{Pairing spectral weights with branch coefficients.}
Let $Q_\nu^{RB}$ be the orthogonal projection on
$R\otimes B^{\otimes k}$ onto the isotypic component
$\bigoplus_\mu\mathcal M_{\mu\nu}\otimes
\overline{\mathcal V_\nu}$.
Recall that $P_\nu^{(E)}$ is the orthogonal projection on
$E^{\otimes k}$ onto the Schur block
$U_\nu^{(E)}\otimes\mathcal V_\nu$.

An invariant vector in
$\overline{\mathcal V_\gamma}\otimes\mathcal V_\nu$
corresponds to an intertwiner from $\mathcal V_\gamma$ to
$\mathcal V_\nu$.
Schur's lemma therefore implies that no nonzero invariant
vector exists in this space unless $\gamma=\nu$.
Consequently, the invariance in \eqref{app:moment-invariance}
ensures that $|\Omega\rangle$ has components only where the
joint $RB$ representation label matches the environment
Schur label.
Selecting the label $\nu$ on either side thus retains
the same component of $|\Omega\rangle$, giving
\begin{equation}
(Q_\nu^{RB}\otimes I_{E^{\otimes k}})|\Omega\rangle
=
(I_{RB^{\otimes k}}\otimes P_\nu^{(E)})|\Omega\rangle.
\label{ms:projector-pairing}
\end{equation}

Consider the spectral decomposition of $\overline\omega$ in
\eqref{ms:omega-spectral-decomposition}.
The operator $(I_R\otimes P_\mu^{(B)})Q_\nu^{RB}$ acts as
the identity on the ranges of the projectors $\Pi_a$ satisfying
$(\mu(a),\nu(a))=(\mu,\nu)$ and vanishes on the ranges of
the remaining projectors.
Therefore,
\begin{align}
\sum_{\substack{a:\,\mu(a)=\mu\\ \nu(a)=\nu}}w_a
&=
\operatorname{Tr}\bigl[
(I_R\otimes P_\mu^{(B)})Q_\nu^{RB}\overline\omega
\bigr]\notag\\
&=
\operatorname{Tr}\bigl[
(I_R\otimes P_\mu^{(B)})Q_\nu^{RB}\omega
\bigr]
\notag\\
&=
\langle\Omega|
\bigl[
(I_R\otimes P_\mu^{(B)})Q_\nu^{RB}
\otimes I_{E^{\otimes k}}
\bigr]
|\Omega\rangle
\notag\\
&=
\langle\Omega|
I_R\otimes P_\mu^{(B)}\otimes P_\nu^{(E)}
|\Omega\rangle
\notag\\
&=
\sum_{\substack{
j:\,\lambda(j)=\lambda\\
\mu(j)=\mu,\ \nu(j)=\nu
}}
|t_ju|^2.
\label{ms:weight-pairing}
\end{align}
The first equality uses
$\operatorname{rank}\Pi_a=f_{\nu(a)}$.
The second equality uses
\(\overline\omega=\mathcal E_{B,k}(\omega)\), the self-adjointness of
\(\mathcal E_{B,k}\), and
$
\mathcal E_{B,k}
\bigl(
(I_R\otimes P_\mu^{(B)})Q_\nu^{RB}
\bigr)
=
(I_R\otimes P_\mu^{(B)})Q_\nu^{RB}.
$
The third equality follows from
$\omega=\operatorname{Tr}_{E^{\otimes k}}
|\Omega\rangle\langle\Omega|$,
and the fourth follows from the projector pairing in
\eqref{ms:projector-pairing}.
Finally, \eqref{app:moment-input} shows that
$I_R\otimes P_\mu^{(B)}\otimes P_\nu^{(E)}$
retains exactly the branches with labels $(\lambda,\mu,\nu)$.
These branch vectors are orthonormal because
$\langle\Psi_j|\Psi_{j'}\rangle
=f_\lambda^{-1}\operatorname{Tr}(W_j^\dagger W_{j'})
=\delta_{jj'}$
for $j,j'$ with input label $\lambda$, which gives
the last equality.

Multiplying \eqref{ms:weight-pairing} by
$(f_\lambda f_\mu/f_\nu)^{-s}$ and summing over $(\mu,\nu)$,
we obtain
\[
\sum_{a=1}^v
w_a
\left(
\frac{f_\lambda f_{\mu(a)}}{f_{\nu(a)}}
\right)^{-s}
=
\sum_{j:\,\lambda(j)=\lambda}
d_j^{-s}|t_ju|^2.
\]
Here we used
$d_j=f_\lambda f_{\mu(j)}/f_{\nu(j)}$
for $\lambda(j)=\lambda$.
This establishes the second identity in
\eqref{ms:spectral-identities}.
\end{proof}

\begin{proof}[Proof of Proposition~\ref{ms:moment}]
Fix $0<s\le1$, put $\alpha=1/(1+s)$, and use the preceding
construction for an arbitrary input label $\lambda$ and unit vector
$u\in U_\lambda^{(A)}$.
Since output Schur pinching fixes $\xi$, data processing gives
\[
g_\alpha(\overline\omega,\xi)\ge g_\alpha(\omega,\xi).
\]
On the output Schur block with label $\mu$, the state $\xi$ is
the scalar operator $[f_\lambda\ell_B(k)f_\mu]^{-1}I$.
Thus, each projector $\Pi_a$ contributes the eigenvalue
$\frac{w_a}{f_{\nu(a)}}
[f_\lambda\ell_B(k)f_{\mu(a)}]^{-s}$
with multiplicity $f_{\nu(a)}$ to the spectrum of
$\xi^{s/2}\overline\omega\xi^{s/2}$.
Writing $d_a:=f_\lambda f_{\mu(a)}/f_{\nu(a)}$ and using
$1-\alpha=s\alpha$, we therefore obtain
\begin{equation}
\begin{aligned}
g_\alpha(\overline\omega,\xi)
&=\left[
\sum_a f_{\nu(a)}
\left(
\frac{w_a}{f_{\nu(a)}}
[f_\lambda\ell_B(k)f_{\mu(a)}]^{-s}
\right)^\alpha
\right]^{1/\alpha}\\
&=\ell_B(k)^{-s}
\left[\sum_a(w_ad_a^{-s})^\alpha\right]^{1/\alpha}\\
&\le\ell_B(k)^{-s}J_k^s\sum_a w_ad_a^{-s}.
\end{aligned}
\label{ms:spectral-moment}
\end{equation}
The last inequality follows from
$(\sum_{a=1}^v x_a^\alpha)^{1/\alpha}
\le v^{1/\alpha-1}\sum_{a=1}^v x_a$ for $x_a\ge0$,
together with $v\le J_k$ and $1/\alpha-1=s$.
Combining \eqref{ms:center-chain}, \eqref{ms:spectral-identities},
and \eqref{ms:spectral-moment} yields
\begin{align}
\sum_{j:\lambda(j)=\lambda}d_j^{-s}|t_ju|^2
&\ge\ell_B(k)^sJ_k^{-s}
g_\alpha(\overline\omega,\xi)\notag\\
&\ge\ell_B(k)^sJ_k^{-s}
g_\alpha(\omega,\xi)\notag\\
&\ge J_k^{-s}
2^{-s\widetilde I_\alpha(\mathcal N^{\otimes k})}
=J_k^{-s}2^{-kh(s)}.
\label{ms:moment-chain}
\end{align}
The final equality follows from Theorem~\ref{mp:additivity-theorem}
applied repeatedly to $\mathcal N^{\otimes k}$, together with
the definition $h(s)=s\widetilde I_{1/(1+s)}(\mathcal N)$.

By \eqref{ms:branch-form}, on
$U_\lambda^{(A)}\otimes\mathcal V_\lambda$ the branch effects satisfy
\[
\left.\sum_jd_j^{-s}R_j
\right|_{U_\lambda^{(A)}\otimes\mathcal V_\lambda}
=
\left(
\sum_{j:\lambda(j)=\lambda}d_j^{-s}t_j^\dagger t_j
\right)\otimes I_{\mathcal V_\lambda}.
\]
Taking the minimum of \eqref{ms:moment-chain} over all $\lambda$
and all unit $u$ proves
$\Lambda_k(s)\ge J_k^{-s}2^{-kh(s)}$ for $0<s\le1$.
At $s=0$, the completeness relation $\sum_jR_j=I$
gives $\Lambda_k(0)=1$.
Since $h(0)=0$, the right-hand side of
\eqref{ms:moment-bound} also equals one, so the bound
holds with equality at this endpoint.
\end{proof}

\subsection{Proof of the Uniform Joint Bound for Product POVMs}
\label{app:adaptive}

\begin{proof}[Proof of Proposition~\ref{ma:adaptive}]
Fix $\rho\in\mathcal S(\bigotimes_{t=1}^T H_t)$ and
$\mathbf b=(b_1,\ldots,b_T)\in\mathbb R^T$.
Throughout this proof, write $\mathbf j=(j_1,\ldots,j_T)$
for a complete outcome sequence and
$j_{<t}=(j_1,\ldots,j_{t-1})$ for its prefix of length $t-1$.
Let $J_t$ denote the random variable recording the outcome
of the $t$-th local measurement, and write
$\mathbf J=(J_1,\ldots,J_T)$ and
$J_{<t}=(J_1,\ldots,J_{t-1})$.

\emph{Single-system variational estimate.}
For a probability distribution $p$ on a finite alphabet
and finite real numbers $u_j$, set
$Z:=\sum_jp_j2^{-u_j}$ and $p_j^u:=p_j2^{-u_j}/Z$.
For every probability distribution $q$ whose support is contained
in $\operatorname{supp}p$ (denoted by $q\ll p$),
\begin{equation}
D(q\|p^u)=D(q\|p)+\sum_jq_ju_j+\log Z.
\end{equation}
Since $D(q\|p^u)\ge0$, we have
$-\log Z\le D(q\|p)+\sum_jq_ju_j$.
Equality is attained at $q=p^u$. Hence,
\begin{equation}
-\log Z
=
\min_{q\ll p}
\left\{D(q\|p)+\sum_jq_ju_j\right\}.
\label{app:adaptive-gibbs}
\end{equation}

The set of probability distributions supported on
$\operatorname{supp}p$ is compact and convex. We obtain
\begin{align}
v_t(p,b_t)
&:=
\min_{q\ll p}
\left\{
D(q\|p)+\left[\sum_jq_jc_{t,j}-b_t\right]_+
\right\}
\label{app:adaptive-variational}\\
&=
\min_{q\ll p}\max_{0\le s\le1}
\left\{
D(q\|p)+s\sum_jq_jc_{t,j}-sb_t
\right\}
\notag\\
&=
\max_{0\le s\le1}\min_{q\ll p}
\left\{
D(q\|p)+s\sum_jq_jc_{t,j}-sb_t
\right\}
\notag\\
&=
\max_{0\le s\le1}
\left\{
-\log\sum_jp_j2^{-sc_{t,j}}-sb_t
\right\}.
\notag
\end{align}
The first equality uses $[x]_+=\max_{0\le s\le1}sx$.
The second follows from Sion's minimax theorem~\cite{Sion1958},
since the objective is continuous, convex in $q$, and affine
in $s$.
The last equality applies \eqref{app:adaptive-gibbs} with
$u_j=sc_{t,j}$.

If $p_j=\operatorname{Tr}(\eta R_{t,j})$ for a state $\eta$ on $H_t$,
then
$\sum_jp_j2^{-sc_{t,j}}
=\operatorname{Tr}(\eta B_t(s))
\ge\lambda_{\min}(B_t(s))$
for every $s\in[0,1]$. Hence,
\begin{equation}
v_t(p,b_t)\le e_t(b_t).
\label{app:adaptive-single-step}
\end{equation}

\emph{Conditional quantum states and outcome distributions.}
Let $P$ be the joint outcome distribution in
Proposition~\ref{ma:adaptive}.
For an outcome prefix $j_{<t}=(j_1,\ldots,j_{t-1})$,
the corresponding measurement effect is
\[
A_{j_{<t}}
:=
\left(\bigotimes_{i<t}R_{i,j_i}\right)
\otimes I_{H_t\otimes\cdots\otimes H_T}.
\]
The probability of this prefix is
$P(j_{<t})=\operatorname{Tr}(\rho A_{j_{<t}})$.
When $P(j_{<t})>0$, define the conditional states
\[
\begin{aligned}
\rho_{\ge t\mid j_{<t}}
:=
\frac{
\operatorname{Tr}_{H_1\cdots H_{t-1}}
\bigl(A_{j_{<t}}^{1/2}\rho A_{j_{<t}}^{1/2}\bigr)
}{
P(j_{<t})
},\qquad
\eta_{t\mid j_{<t}}
:=
\operatorname{Tr}_{H_{t+1}\cdots H_T}
\rho_{\ge t\mid j_{<t}}.
\end{aligned}
\]
Then, conditioned on the prefix $j_{<t}$, the probability of
obtaining outcome $j$ on the $t$-th system is
\[
p_t(j\mid j_{<t})
:=
\frac{P(j_{<t},j)}{P(j_{<t})}
=
\operatorname{Tr}\bigl(\eta_{t\mid j_{<t}}R_{t,j}\bigr),
\]
where $P(j_{<t},j)$ denotes the probability of the extended
prefix $(j_1,\ldots,j_{t-1},j)$.
At the first and last steps, the definitions are understood
with the usual conventions for empty tensor products and
partial traces.

\emph{Construction of the auxiliary distribution $Q$.}
For every prefix $j_{<t}$ with $P(j_{<t})>0$,
choose a distribution attaining the minimum in
\eqref{app:adaptive-variational}:
\[
q_t(\cdot\mid j_{<t})
\in
\underset{q\ll p_t(\cdot\mid j_{<t})}{\operatorname{argmin}}
\left\{
D\bigl(q\|p_t(\cdot\mid j_{<t})\bigr)
+
\left[\sum_jq_jc_{t,j}-b_t\right]_+
\right\}.
\]
Set
\[
\begin{aligned}
\mu_t(j_{<t})
:=\sum_jq_t(j\mid j_{<t})c_{t,j},\qquad
\delta_t(j_{<t})
:=
D\bigl(q_t(\cdot\mid j_{<t})
\|p_t(\cdot\mid j_{<t})\bigr).
\end{aligned}
\]
Equation~\eqref{app:adaptive-single-step} gives
\begin{equation}
\delta_t(j_{<t})+[\mu_t(j_{<t})-b_t]_+
\le e_t(b_t),
\label{app:adaptive-kernels}
\end{equation}
for every prefix $j_{<t}$ with
$P(j_{<t})>0$.
At prefixes with $P(j_{<t})=0$, define
$p_t(\cdot\mid j_{<t})$ and $q_t(\cdot\mid j_{<t})$
to be the same arbitrary probability distribution on
$\mathcal J_t$, and define $\mu_t(j_{<t})$ and
$\delta_t(j_{<t})$ by the same formulas.
These conditional distributions define the joint distribution
\[
Q(\mathbf j)
:=
\prod_{t=1}^Tq_t(j_t\mid j_{<t}).
\]
Since $q_t(\cdot\mid j_{<t})\ll p_t(\cdot\mid j_{<t})$
at every prefix and
$P(\mathbf j)=\prod_{t=1}^Tp_t(j_t\mid j_{<t})$,
we have $Q\ll P$.
Consequently, $Q$ assigns zero probability to every prefix
of zero $P$-probability, so the choices at these prefixes
do not affect $Q$.
In particular, \eqref{app:adaptive-kernels} holds
$Q$-almost surely.

\emph{Martingale estimate under $Q$.}
Let $(\mathcal F_t)_{t=0}^T$ be the natural filtration
generated by $(J_t)_{t=1}^T$, where
$\mathcal F_t:=\sigma(J_1,\ldots,J_t)$ for $1\le t\le T$
and $\mathcal F_0$ is trivial.
Define
$
Z_t:=c_{t,J_t}-\mu_t(J_{<t}).
$
By construction of $Q$, conditionally on $\mathcal F_{t-1}$,
the random variable $J_t$ has distribution
$q_t(\cdot\mid J_{<t})$. Thus,
\[
\mu_t(J_{<t})
=
\sum_jq_t(j\mid J_{<t})c_{t,j}
=
\mathop{\mathbb E}_Q
[c_{t,J_t}\mid\mathcal F_{t-1}].
\]
Consequently,
\begin{align*}
\mathop{\mathbb E}_Q[Z_t\mid\mathcal F_{t-1}]
&=
\sum_jq_t(j\mid J_{<t})
\bigl(c_{t,j}-\mu_t(J_{<t})\bigr)\\
&=
\sum_jq_t(j\mid J_{<t})c_{t,j}
-
\mu_t(J_{<t})\sum_jq_t(j\mid J_{<t})
=0,
\\[2mm]
\mathop{\mathbb E}_Q[Z_t^2\mid\mathcal F_{t-1}]
&=
\sum_jq_t(j\mid J_{<t})
\bigl(c_{t,j}-\mu_t(J_{<t})\bigr)^2\\
&=
\operatorname{Var}_Q
(c_{t,J_t}\mid\mathcal F_{t-1})\\
&\le
\sum_jq_t(j\mid J_{<t})
\bigl(c_{t,j}-C_t/2\bigr)^2\\
&\le \frac{C_t^2}{4}.
\end{align*}
The first inequality follows because the conditional expectation
minimizes the conditional expected squared deviation.
The last inequality follows from $0\le c_{t,j}\le C_t$,
which implies $|c_{t,j}-C_t/2|\le C_t/2$ for every $j$.

For $i<t$, the random variable $Z_i$ is
$\mathcal F_{t-1}$-measurable. Hence,
\[
\begin{aligned}
\mathop{\mathbb E}_Q[Z_iZ_t]
=
\mathop{\mathbb E}_Q\!\left[
\mathop{\mathbb E}_Q[Z_iZ_t\mid\mathcal F_{t-1}]
\right]=
\mathop{\mathbb E}_Q\!\left[
Z_i\,\mathop{\mathbb E}_Q[Z_t\mid\mathcal F_{t-1}]
\right]
=0.
\end{aligned}
\]
Applying the Cauchy--Schwarz inequality, expanding the square,
and using the preceding identities and the conditional
second-moment bound, we obtain
\begin{equation}
\begin{aligned}
\mathop{\mathbb E}_Q
\left|\sum_{t=1}^T Z_t\right|
&\le
\left[
\mathop{\mathbb E}_Q
\left(\sum_{t=1}^T Z_t\right)^2
\right]^{1/2}\\
&=
\left[
\sum_{t=1}^T\mathop{\mathbb E}_Q Z_t^2
+
2\sum_{1\le i<t\le T}\mathop{\mathbb E}_Q[Z_iZ_t]
\right]^{1/2}\\
&=
\left[
\sum_{t=1}^T\mathop{\mathbb E}_Q Z_t^2
\right]^{1/2}\\
&=
\left[
\sum_{t=1}^T
\mathop{\mathbb E}_Q\!\left[
\mathop{\mathbb E}_Q[Z_t^2\mid\mathcal F_{t-1}]
\right]
\right]^{1/2}\\
&\le
\frac12\sqrt{\sum_{t=1}^T C_t^2}.
\end{aligned}
\label{app:adaptive-fluctuation}
\end{equation}

\emph{Chain rule and combination of the preceding bounds.}
The relative-entropy chain rule gives
\[
D(Q\|P)
=\mathop{\mathbb E}_Q
\sum_{t=1}^T\delta_t(J_{<t}).
\]
For
$\Delta(\mathbf j):=[\sum_{t=1}^T(c_{t,j_t}-b_t)]_+$,
the elementary inequalities
$[x+y]_+\le[x]_++|y|$ and
$[\sum_t x_t]_+\le\sum_t[x_t]_+$ imply
\[
\Delta(\mathbf J)
\le
\sum_{t=1}^T[\mu_t(J_{<t})-b_t]_+
+\left|\sum_{t=1}^T Z_t\right|.
\]
Applying \eqref{app:adaptive-gibbs} on the full outcome space
and evaluating the objective at $Q$ therefore gives
\begin{align*}
-\log\mathop{\mathbb E}_P2^{-\Delta(\mathbf J)}
&\le D(Q\|P)+\mathop{\mathbb E}_Q\Delta(\mathbf J)\\
&\le
\mathop{\mathbb E}_Q
\sum_{t=1}^T
\bigl\{
\delta_t(J_{<t})+[\mu_t(J_{<t})-b_t]_+
\bigr\}
+
\mathop{\mathbb E}_Q
\left|\sum_{t=1}^T Z_t\right|\\
&\le
\sum_{t=1}^T e_t(b_t)
+\frac12\sqrt{\sum_{t=1}^T C_t^2},
\end{align*}
where the last step uses \eqref{app:adaptive-kernels}
and \eqref{app:adaptive-fluctuation}. Exponentiating the last inequality yields \eqref{ma:adaptive-bound}.

\emph{Lifting the probabilistic bound to an operator inequality.}
Finally, by the definition of $K(\mathbf b)$,
\[
\operatorname{Tr}(\rho K(\mathbf b))
=
\mathop{\mathbb E}_P
2^{-\left[\sum_{t=1}^T(c_{t,J_t}-b_t)\right]_+}.
\]
Equation~\eqref{ma:adaptive-bound} implies that
\[
\operatorname{Tr}(\rho K(\mathbf b))
\ge
2^{-\sum_{t=1}^T e_t(b_t)
-\frac12\sqrt{\sum_{t=1}^T C_t^2}}
\]
for every $\rho\in\mathcal S(\bigotimes_{t=1}^T H_t)$.
Therefore, \eqref{ma:operator-bound} follows from the
characterization of the positive-semidefinite order
by expectation values.
\end{proof}

\subsection{Proof of Theorem~\ref{cp:rounding}}
\label{app:fixed-resource-rounding}

Throughout this appendix, the shared state, decoding maps,
and protocol class are those defined in
\eqref{cp:resource}--\eqref{cp:channel}.
Write $U_X(g)$ and $U_Y(g)$ for the permutation
representations on the input system $X=A^{\otimes N}$
and the output system $Y=B^{\otimes N}$, respectively,
and let $U_R(g)$ denote the corresponding permutation
representation on the reference system $R\simeq X$.
In the paired product bases, these matrices are real
and satisfy $U_R(g)=\overline{U_X(g)}$ under this identification.

We first compare the relaxation with an arbitrary output state
to the one using the universal permutation-invariant state
$\sigma_{\mathrm u,B,N}$.

\begin{lemma}[Comparison with the universal permutation-invariant state]
\label{cp:replacement}
Let $R_0\subseteq R$ be an irreducible invariant subspace,
and let $\omega\in\mathcal S(R_0\otimes Y)$ be invariant under
$U_{R_0}(g)\otimes U_Y(g)$ for every $g\in\mathfrak S_N$.
Then $\omega_{R_0}=\pi_{R_0}:=I_{R_0}/\dim R_0$.
For an integer $M\ge1$, define
\[
\begin{aligned}
g_M(\omega)
&:=\max_{\substack{
\sigma\in\mathcal S(Y),\ \tau\in\mathcal S(R_0\otimes Y)\\
\tau\le M\pi_{R_0}\otimes\sigma}}
F(\omega,\tau),\\
g_{M,\sigma_{\mathrm u,B,N}}(\omega)
&:=\max_{\substack{
\tau\in\mathcal S(R_0\otimes Y)\\
\tau\le M\pi_{R_0}\otimes\sigma_{\mathrm u,B,N}}}
F(\omega,\tau).
\end{aligned}
\]
These quantities satisfy
\begin{equation}
g_{M,\sigma_{\mathrm u,B,N}}(\omega)
\ge\frac{1}{\ell_B(N)}g_M(\omega).
\label{cp:same-budget}
\end{equation}
\end{lemma}

\begin{proof}
The reference marginal follows from Schur's lemma.
Choose a maximizing pair $(\tau,\sigma)$ for $g_M(\omega)$.
Averaging $\tau$ under the joint representation and $\sigma$
under the output representation preserves the constraint
$\tau\le M\pi_{R_0}\otimes\sigma$.
Concavity of root fidelity and invariance of $\omega$
show that this averaging does not decrease fidelity.
We may therefore take $\sigma$ to be permutation invariant.
The domination property of the universal state in
\eqref{pre:sw-universal-state} gives
\[
\tau\le M\pi_{R_0}\otimes\sigma
\le M\ell_B(N)\pi_{R_0}\otimes\sigma_{\mathrm u,B,N}.
\]
Set $L:=\ell_B(N)$ and
$S:=\pi_{R_0}\otimes\sigma_{\mathrm u,B,N}$.
If $ML=1$, then $M=L=1$ and the last bound implies
$\tau=S$, so the conclusion is immediate.
Otherwise, define
\[
\tau_{\mathrm u}
:=\frac{(M-1)\tau+M(L-1)S}{ML-1}.
\]
This is a normalized state, and
\[
MS-\tau_{\mathrm u}
=\frac{M-1}{ML-1}(MLS-\tau)\ge0.
\]
Thus $\tau_{\mathrm u}$ is feasible for
$g_{M,\sigma_{\mathrm u,B,N}}(\omega)$.

Moreover,
\[
\tau_{\mathrm u}-\frac{\tau}{L}
=\frac{L-1}{L(ML-1)}(MLS-\tau)\ge0.
\]
Operator monotonicity of the square root therefore yields
\[
\begin{aligned}
F(\omega,\tau_{\mathrm u})
=\left(\operatorname{Tr}
\sqrt{\sqrt\omega\,\tau_{\mathrm u}\sqrt\omega}\right)^2\ge\frac1L
\left(\operatorname{Tr}
\sqrt{\sqrt\omega\,\tau\sqrt\omega}\right)^2
=\frac1L F(\omega,\tau).
\end{aligned}
\]
Since $(\tau,\sigma)$ is a maximizing pair, this proves
\eqref{cp:same-budget}.
\end{proof}

\begin{lemma}[Port bound within the fixed-resource class]
\label{cp:irrep}
Let $P_i$ project onto an irreducible invariant subspace of $R$,
and set $\pi_i:=P_i/\operatorname{Tr}P_i$.
There exists $\Lambda^{(i)}\in\mathcal P_M$ such that
\begin{equation}
F_{\pi_i}(\mathcal T_{\Lambda^{(i)}})
\ge
\frac{g_{N,M}(\pi_i)}
{2c_{d_B}(N)^2c_{d_Ad_B}(N)^2}.
\label{cp:irrep-bound}
\end{equation}
\end{lemma}

\begin{proof}
Work on $R_i:=\operatorname{Ran}P_i$.
Recall that
$\omega_N(\pi_i)
=(\operatorname{id}_{R_i}\otimes\mathcal N^{\otimes N})
(\phi^{\pi_i})$
is the target output on the canonical purification of $\pi_i$.
Set
\[
\omega_i:=\omega_N(\pi_i),
\qquad
\bar\omega_i:=(\operatorname{id}_{R_i}\otimes
\mathcal E_{B,N})(\omega_i),
\qquad
S_i:=\pi_i\otimes\sigma_{\mathrm u,B,N}.
\]
The state $\omega_i$ is jointly permutation invariant by
permutation covariance of $\mathcal N^{\otimes N}$.
The same is true of $\bar\omega_i$ and $S_i$.
Moreover, $S_i$ is scalar on each output Schur block:
\[
S_i\big|_{R_i\otimes\operatorname{Ran}P_\mu^{(B)}}
=\frac{I}{(\operatorname{Tr}P_i)\ell_B(N)f_\mu}.
\]
Consequently, $[\bar\omega_i,S_i]=0$.
Let $\Pi_1,\ldots,\Pi_v$ be their nonzero joint spectral
projections, and write
\[
\bar\omega_i=\sum_{a=1}^v p_a t_a,
\qquad
S_i=\sum_{a=1}^v q_a t_a,
\qquad
t_a:=\frac{\Pi_a}{\operatorname{Tr}\Pi_a}.
\]
Each $t_a$ is jointly invariant, so Schur's lemma gives
$(t_a)_{R_i}=\pi_i$.
Extending the $\Pi_a$ by zero to $R\otimes Y$ gives
nonzero, mutually orthogonal projections in the permutation
commutant on $(A'\otimes B)^{\otimes N}$, where $A'\simeq A$.
The commutant dimension formula from the preliminaries therefore
implies $v\le c_{d_Ad_B}(N)$.

Apply Lemma~\ref{me:port} with $Y=B^{\otimes N}$
as its output system, target $\bar\omega_i$,
input purification $\phi^{\pi_i}$, and
$\sigma_{\mathrm u,B,N}$ as the marginal state
on each of Bob's ports.
Choose the canonical purifications used in \eqref{cp:resource},
so that the shared state is exactly $\eta_M$.
As in the proof of Lemma~\ref{me:port}, the Uhlmann
isometry can be extended to the whole space $X\mathbf A_0$
by enlarging only Alice's discarded auxiliary space.
It therefore induces a POVM
$\Lambda^{(i)}\in\mathcal P_M$.
Let $\kappa_{i,0}$ be its output after port selection and before
the application of $\mathcal E_{B,N}$.

For every $a$ with $p_a>0$, Lemma~\ref{me:entropy}, applied
with test state $t_a$, gives
\[
F(\bar\omega_i,\kappa_{i,0})
\ge\frac{p_aMq_a}{1+(M-1)q_a}
\ge\frac12p_a\min\{1,Mq_a\}.
\]
Here $q_a>0$ because $S_i$ is strictly positive on $R_i\otimes Y$.
When $p_a=0$, the same bound follows from nonnegativity.

The measure-and-prepare channel
$Z\mapsto\sum_a\operatorname{Tr}(\Pi_a Z)t_a$
fixes $\bar\omega_i$ and $S_i$.
Applying it to an admissible approximating state preserves
the constraint and does not decrease fidelity with $\bar\omega_i$.
Hence
\[
\begin{aligned}
g_{M,\sigma_{\mathrm u,B,N}}(\bar\omega_i)
=\max_{\substack{z_a\ge0,\ \sum_a z_a=1\\z_a\le Mq_a}}
\left(\sum_a\sqrt{p_a z_a}\right)^2\le v^2\max_a p_a\min\{1,Mq_a\}.
\end{aligned}
\]
Also,
$g_{M,\sigma_{\mathrm u,B,N}}(\omega_i)
\le g_{M,\sigma_{\mathrm u,B,N}}(\bar\omega_i)$
by fidelity data processing, since
$\operatorname{id}_{R_i}\otimes\mathcal E_{B,N}$
fixes $S_i$ and preserves the constraint.
We obtain
\[
F(\bar\omega_i,\kappa_{i,0})
\ge
\frac{g_{M,\sigma_{\mathrm u,B,N}}(\omega_i)}
{2c_{d_Ad_B}(N)^2}.
\]

After the fixed output pinching, the output is
\[
\kappa_i:=(\operatorname{id}_{R_i}\otimes\mathcal E_{B,N})
(\kappa_{i,0})
=(\operatorname{id}_R\otimes\mathcal T_{\Lambda^{(i)}})
(\phi^{\pi_i}).
\]
Lemma~\ref{me:reverse-pinch} and fidelity data processing give
\[
\begin{aligned}
F(\omega_i,\kappa_i)
&\ge\frac1{h_B(N)}F(\bar\omega_i,\kappa_i)\\
&\ge\frac1{h_B(N)}F(\bar\omega_i,\kappa_{i,0})\\
&\ge
\frac{g_{M,\sigma_{\mathrm u,B,N}}(\omega_i)}
{2h_B(N)c_{d_Ad_B}(N)^2}\\
&\ge
\frac{g_{N,M}(\pi_i)}
{2\ell_B(N)h_B(N)c_{d_Ad_B}(N)^2}\\
&\ge
\frac{g_{N,M}(\pi_i)}
{2c_{d_B}(N)^2c_{d_Ad_B}(N)^2}.
\end{aligned}
\]
The penultimate inequality follows from \eqref{cp:same-budget}
and $g_M(\omega_i)=g_{N,M}(\pi_i)$.
The latter identity holds because the domination constraint
restricts every admissible state to $R_i\otimes Y$.
The last inequality uses
$h_B(N)\le\ell_B(N)\le c_{d_B}(N)$.
\end{proof}

\begin{lemma}[Rounding without communicating the input block label]
\label{cp:combine}
Let $R\simeq A^{\otimes N}$ be the reference system.
For every permutation-invariant state $\rho\in\mathcal S(R)$,
there exists $\Lambda^{(\rho)}\in\mathcal P_M$ such that
\begin{equation}
F_\rho(\mathcal T_{\Lambda^{(\rho)}})
\ge\frac{G_N(M)}{P_N^{\mathrm u}},
\label{cp:symmetric-bound}
\end{equation}
where
$P_N^{\mathrm u}
=2c_{d_A}(N)c_{d_B}(N)^2c_{d_Ad_B}(N)^2$.
\end{lemma}

\begin{proof}
By \eqref{pre:sw-irrep-mixture}, write
\[
\rho=\sum_{i=1}^L w_i\pi_i,
\qquad
\pi_i=\frac{P_i}{\operatorname{Tr}P_i},
\qquad
w_i>0,\quad\sum_iw_i=1,
\]
where the $P_i$ are mutually orthogonal projections onto
irreducible invariant subspaces and $L\le\ell_A(N)$.
Put $P_0:=I_R-\sum_iP_i$.
Choose the POVMs $\Lambda^{(i)}$ from Lemma~\ref{cp:irrep}
and define, for $j\in[M]$,
\begin{equation}
\Lambda_j^{(\rho)}
:=\sum_{i=1}^L
(P_i^{\mathsf T}\otimes I_{\mathbf A_0})\Lambda_j^{(i)}
(P_i^{\mathsf T}\otimes I_{\mathbf A_0})
+\delta_{j1}P_0^{\mathsf T}\otimes I_{\mathbf A_0}.
\label{cp:block-povm}
\end{equation}
These operators are positive and sum to $I_{X\mathbf A_0}$,
so $(\Lambda_j^{(\rho)})_{j=1}^M\in\mathcal P_M$.
Operationally, Alice may implement this POVM by first
measuring the input block label and, upon obtaining
$i\in[L]$, applying the corresponding POVM $\Lambda^{(i)}$.
The block label $i$ remains local to Alice; only the
measurement outcome $j$ is communicated to Bob, since
all blocks use the same shared resource and the same
decoding map $\mathcal D_j$.

For every input operator $Q$, the induced channel satisfies
\[
\mathcal T_{\Lambda^{(\rho)}}(Q)
=\sum_{i=1}^L\mathcal T_{\Lambda^{(i)}}
(P_i^{\mathsf T}QP_i^{\mathsf T})
+\operatorname{Tr}(P_0^{\mathsf T}Q)\sigma_{\mathrm u,B,N}.
\]
Indeed, on the last branch Alice sends $j=1$ and
$\mathcal D_1(\Sigma)=\sigma_{\mathrm u,B,N}$.
Set
$\omega_i:=\omega_N(\pi_i)$ and
$\kappa_i:=(\operatorname{id}_R\otimes\mathcal T_{\Lambda^{(i)}})
(\phi^{\pi_i})$.
The canonical purifications satisfy
\[
(I_R\otimes P_i^{\mathsf T})|\phi^\rho\rangle
=\sqrt{w_i}\,|\phi^{\pi_i}\rangle.
\]
Let $\mathcal Q_R$ be the pinching by $P_1,\ldots,P_L$
on $\operatorname{supp}\rho$, acting trivially on $Y$.
It follows that
\[
\kappa_\rho
:=(\operatorname{id}_R\otimes\mathcal T_{\Lambda^{(\rho)}})
(\phi^\rho)
=\sum_iw_i\kappa_i,
\qquad
\mathcal Q_R(\omega_N(\rho))=\sum_iw_i\omega_i,
\qquad
\mathcal Q_R(\kappa_\rho)=\kappa_\rho.
\]
Both compared states are supported on
$\operatorname{supp}\rho\otimes Y$.
Lemma~\ref{me:reverse-pinch} and the direct-sum formula for
root fidelity therefore yield
\[
\begin{aligned}
F_\rho(\mathcal T_{\Lambda^{(\rho)}})
&\ge\frac1L
F\bigl(\mathcal Q_R(\omega_N(\rho)),\kappa_\rho\bigr)\\
&=\frac1L
\left(\sum_iw_i\sqrt{F(\omega_i,\kappa_i)}\right)^2\\
&\ge\frac{G_N(M)}
{2L c_{d_B}(N)^2c_{d_Ad_B}(N)^2}\\
&\ge\frac{G_N(M)}{P_N^{\mathrm u}}.
\end{aligned}
\]
The second inequality uses Lemma~\ref{cp:irrep} and
$g_{N,M}(\pi_i)\ge G_N(M)$.
The last inequality uses $L\le\ell_A(N)\le c_{d_A}(N)$
and the definition of $P_N^{\mathrm u}$.
\end{proof}

\begin{lemma}[Covariance of the fixed protocol class]
\label{cp:covariance}
For $g\in\mathfrak S_N$, set
$U_{\mathbf Y}(g):=U_Y(g)^{\otimes M}$ and
$V_{\mathbf A_0}(g):=\overline{U_{\mathbf Y}(g)}$
in the paired bases of $\mathbf A_0$ and $\mathbf Y$.
For every $\Lambda\in\mathcal P_M$, the operators
\begin{equation}
\Lambda_j^g
:=(U_X(g)\otimes V_{\mathbf A_0}(g))^\dagger
\Lambda_j(U_X(g)\otimes V_{\mathbf A_0}(g)),
\qquad j\in[M],
\label{cp:covariant-povm}
\end{equation}
form a POVM in $\mathcal P_M$, and
\begin{equation}
\mathcal T_{\Lambda^g}
=\operatorname{Ad}_{U_Y(g)^\dagger}
\circ\mathcal T_\Lambda\circ\operatorname{Ad}_{U_X(g)}.
\label{cp:covariant-channel}
\end{equation}
Here $\operatorname{Ad}_U(Q):=UQU^\dagger$.
\end{lemma}

\begin{proof}
Unitary conjugation preserves positivity and POVM normalization.
Since $\sigma_{\mathrm u,B,N}$ commutes with $U_Y(g)$,
its canonical purification is invariant under
$\overline{U_Y(g)}\otimes U_Y(g)$.
Consequently,
\[
(V_{\mathbf A_0}(g)\otimes U_{\mathbf Y}(g))\eta_M
(V_{\mathbf A_0}(g)\otimes U_{\mathbf Y}(g))^\dagger
=\eta_M.
\]
Conjugating this identity by
$I_{\mathbf A_0}\otimes U_{\mathbf Y}(g)^\dagger$ gives
\[
(V_{\mathbf A_0}(g)\otimes I_{\mathbf Y})\eta_M
(V_{\mathbf A_0}(g)^\dagger\otimes I_{\mathbf Y})
=(I_{\mathbf A_0}\otimes U_{\mathbf Y}(g)^\dagger)\eta_M
(I_{\mathbf A_0}\otimes U_{\mathbf Y}(g)).
\]
Substituting \eqref{cp:covariant-povm} into the conditional
output map and using cyclicity of the partial trace gives
\[
\mathcal Z_{\Lambda^g,j}(Q)
=U_{\mathbf Y}(g)^\dagger
\mathcal Z_{\Lambda,j}
\bigl(U_X(g)QU_X(g)^\dagger\bigr)
U_{\mathbf Y}(g).
\]
The fixed decoding maps satisfy
\[
\mathcal D_j\circ\operatorname{Ad}_{U_{\mathbf Y}(g)}
=\operatorname{Ad}_{U_Y(g)}\circ\mathcal D_j,
\]
because the Schur projections commute with $U_Y(g)$.
Applying these maps and summing over $j$ proves
\eqref{cp:covariant-channel}.
\end{proof}

\begin{proof}[Proof of Theorem~\ref{cp:rounding}]
Define
\[
b_{\mathrm u}(\rho)
:=\max_{\Lambda\in\mathcal P_M}
\sqrt{F_\rho(\mathcal T_\Lambda)}.
\]
For every fixed $\Lambda\in\mathcal P_M$, the function
$\rho\mapsto\sqrt{F_\rho(\mathcal T_\Lambda)}$
is convex by \cite[Lemma~1]{CaoJainTomamichel2024}.
For fixed $\rho$, it is concave in $\Lambda$
by concavity of root fidelity and the affine dependence
of the output state on the POVM.
The objective is jointly continuous, and
$\mathcal S(R)$ and $\mathcal P_M$ are compact and convex.
Sion's minimax theorem~\cite{Sion1958} therefore gives
\begin{equation}
\sqrt{A_N^{\mathrm u}(M)}
=\max_{\Lambda\in\mathcal P_M}
\min_{\rho\in\mathcal S(R)}
\sqrt{F_\rho(\mathcal T_\Lambda)}
=\min_{\rho\in\mathcal S(R)}b_{\mathrm u}(\rho).
\label{cp:compact-minimax}
\end{equation}
The extrema are attained by compactness and continuity.

For $g\in\mathfrak S_N$, set
$\rho^g:=\overline{U_X(g)}\rho U_X(g)^{\mathsf T}$.
The canonical purifications obey
\[
|\phi^{\rho^g}\rangle
=(\overline{U_X(g)}\otimes U_X(g))|\phi^\rho\rangle.
\]
Permutation covariance of $\mathcal N^{\otimes N}$,
unitary invariance of fidelity, and Lemma~\ref{cp:covariance}
give
\[
F_{\rho^g}(\mathcal T_\Lambda)
=F_\rho\bigl(
\operatorname{Ad}_{U_Y(g)^\dagger}\circ\mathcal T_\Lambda
\circ\operatorname{Ad}_{U_X(g)}\bigr)
=F_\rho(\mathcal T_{\Lambda^g}).
\]
Since $\Lambda\mapsto\Lambda^g$ is a bijection of $\mathcal P_M$,
we have $b_{\mathrm u}(\rho^g)=b_{\mathrm u}(\rho)$.
Also, $b_{\mathrm u}$ is convex as a pointwise maximum
of convex functions. Thus
\[
b_{\mathrm u}\left(\frac1{N!}\sum_{g\in\mathfrak S_N}\rho^g\right)
\le\frac1{N!}\sum_{g\in\mathfrak S_N}b_{\mathrm u}(\rho^g)
=b_{\mathrm u}(\rho).
\]
The averaged state is permutation invariant, so the minimum
in \eqref{cp:compact-minimax} may be restricted to permutation-invariant states.
Lemma~\ref{cp:combine} then implies
\[
\sqrt{A_N^{\mathrm u}(M)}
=\min_{\substack{\rho\in\mathcal S(R)\\
[\rho,U_R(g)]=0\ \forall g\in\mathfrak S_N}}
b_{\mathrm u}(\rho)
\ge\sqrt{\frac{G_N(M)}{P_N^{\mathrm u}}}.
\]
Squaring proves the lower bound in \eqref{cp:main-bound}.
The upper bound follows because every channel in the fixed
protocol class is an admissible $M$-message
entanglement-assisted simulation.
\end{proof}

\subsection{Proof of Theorem~\ref{cs:exact}}
\label{app:exact-sdp}
\begin{proof}
Fix $\mathbf X\in\mathcal A_\Sigma$. The target channel
$\mathcal N^{\otimes N}$ and the simulation channel
$\mathcal T_{\mathbf X}$ have Choi operators $J_0$ and
$J(\mathbf X)$, respectively. By the SDP for the root fidelity
of two quantum channels~\cite[Proposition~55]{KatariyaWilde2021},
\[
\min_{\rho\in\mathcal S(R)}
\sqrt{F_\rho(\mathcal T_{\mathbf X})}
=
\sup_{\substack{t\ge0,\, Z\in\mathcal L(R\otimes Y)}}
\left\{
t\,\middle|\,
\begin{pmatrix}
J_0 & Z\\
Z^\dagger & J(\mathbf X)
\end{pmatrix}\ge0,\quad
\frac{\operatorname{Tr}_Y Z+(\operatorname{Tr}_Y Z)^\dagger}{2}
\ge tI_R
\right\}.
\]
Since root fidelity is at most one, we may also impose $t\le1$.
By \eqref{cs:forward-correspondence} and \eqref{cs:povm-recovery},
the correspondence between $\Lambda\in\mathcal P_M$ and
$\mathbf X\in\mathcal A_\Sigma$ is bijective. Hence
\[
\sqrt{A_N^{\mathrm u}(M)}
=
\max_{\mathbf X\in\mathcal A_\Sigma}
\min_{\rho\in\mathcal S(R)}
\sqrt{F_\rho(\mathcal T_{\mathbf X})}.
\]
Substituting the fixed-channel SDP into this expression and using
the linearity of $J(\mathbf X)$ gives precisely
\eqref{cs:program}.

The feasible set of \eqref{cs:program} is closed and contains
the point $X_j=(I_R\otimes\Sigma)/M$ for all $j$, $Z=0$, and
$t=0$. It is also bounded. Indeed,
$0\le X_j\le I_R\otimes\Sigma$ and $0\le t\le1$.
Moreover, both Choi operators have trace $\dim R$, so the positive
block matrix above has trace $2\dim R$. Its operator norm is
therefore at most $2\dim R$, which also bounds $\|Z\|_\infty$.
The feasible set is thus compact, and the optimum $t_*$ is attained.

Let $(\mathbf X_*,Z_*,t_*)$ be any optimal solution.
By \eqref{cs:povm-recovery}, Alice's POVM is given by
\[
\Lambda_{*,j}
=\bigl(G^{-1}X_{*,j}G^{-1}\bigr)^{\mathsf T},
\qquad j\in[M].
\]
Together with the fixed shared state and decoding maps, this POVM
implements $\mathcal T_{\mathbf X_*}$. We have
\[
t_*
\le \min_{\rho\in\mathcal S(R)}
       \sqrt{F_\rho(\mathcal T_{\mathbf X_*})}
\le \sqrt{A_N^{\mathrm u}(M)}
= t_*.
\]
The first inequality holds because $(Z_*,t_*)$ is feasible for
the fixed-channel SDP at $\mathbf X_*$. The second follows because
$\mathcal T_{\mathbf X_*}$ belongs to the fixed-resource protocol
class. Squaring gives
\[
\min_{\rho\in\mathcal S(R)}F_\rho(\mathcal T_{\mathbf X_*})
=t_*^2=A_N^{\mathrm u}(M),
\]
as claimed.
\end{proof}


\begin{thebibliography}{99}

\bibitem{BennettEtAl2014}
C.~H.~Bennett, I.~Devetak, A.~W.~Harrow, P.~W.~Shor,
and A.~Winter,
``The quantum reverse Shannon theorem and resource tradeoffs
for simulating quantum channels,''
\emph{IEEE Transactions on Information Theory},
vol.~60, no.~5, pp.~2926--2959, 2014.
\href{https://doi.org/10.1109/TIT.2014.2309968}
{doi:10.1109/TIT.2014.2309968}.

\bibitem{BertaChristandlRenner2011}
M.~Berta, M.~Christandl, and R.~Renner,
``The quantum reverse Shannon theorem based on one-shot
information theory,''
\emph{Communications in Mathematical Physics},
vol.~306, no.~3, pp.~579--615, 2011.
\href{https://doi.org/10.1007/s00220-011-1309-7}
{doi:10.1007/s00220-011-1309-7}.

\bibitem{BennettEtAl1999}
C.~H.~Bennett, P.~W.~Shor, J.~A.~Smolin,
and A.~V.~Thapliyal,
``Entanglement-assisted classical capacity of noisy quantum
channels,''
\emph{Physical Review Letters},
vol.~83, no.~15, pp.~3081--3084, 1999.
\href{https://doi.org/10.1103/PhysRevLett.83.3081}
{doi:10.1103/PhysRevLett.83.3081}.

\bibitem{Holevo2002}
A.~S.~Holevo,
``On entanglement-assisted classical capacity,''
\emph{Journal of Mathematical Physics},
vol.~43, no.~9, pp.~4326--4333, 2002.
\href{https://doi.org/10.1063/1.1495877}
{doi:10.1063/1.1495877}.

\bibitem{LiYao2025Reliability}
K.~Li and Y.~Yao,
``Reliable simulation of quantum channels: The error exponent,''
\emph{IEEE Transactions on Information Theory},
vol.~71, no.~1, pp.~518--529, 2025.
\href{https://doi.org/10.1109/TIT.2024.3487417}
{doi:10.1109/TIT.2024.3487417}.

\bibitem{LiYao2024}
K.~Li and Y.~Yao,
``Operational interpretation of the sandwiched R\'enyi
divergence of order $1/2$ to $1$ as strong converse exponents,''
\emph{Communications in Mathematical Physics},
vol.~405, no.~2, Art.~no.~22, 2024.
\href{https://doi.org/10.1007/s00220-023-04890-8}
{doi:10.1007/s00220-023-04890-8}.

\bibitem{CaoJainTomamichel2024}
M.~X.~Cao, R.~Jain, and M.~Tomamichel,
``Quantum channel simulation in fidelity is no more difficult
than state splitting,''
in \emph{Proceedings of the 2024 IEEE International Symposium
on Information Theory (ISIT)},
Athens, Greece, 2024, pp.~1421--1425.
\href{https://doi.org/10.1109/ISIT57864.2024.10619461}
{doi:10.1109/ISIT57864.2024.10619461}.

\bibitem{LeditzkyWildeDatta2016}
F.~Leditzky, M.~M.~Wilde, and N.~Datta,
``Strong converse theorems using R\'enyi entropies,''
\emph{Journal of Mathematical Physics},
vol.~57, no.~8, Art.~no.~082202, 2016.
\href{https://doi.org/10.1063/1.4960099}
{doi:10.1063/1.4960099}.

\bibitem{OufkirEtAl2024Classical}
A.~Oufkir, M.~X.~Cao, H.-C.~Cheng, and M.~Berta,
``Exponents for shared randomness-assisted channel simulation,''
\emph{IEEE Transactions on Information Theory},
vol.~72, no.~5, pp.~2624--2640, 2026.
\href{https://doi.org/10.1109/TIT.2026.3665384}
{doi:10.1109/TIT.2026.3665384}.

\bibitem{LiLiYu2025}
S.-B.~Li, K.~Li, and L.~Yu,
``Large deviation analysis for the reverse Shannon theorem,''
\emph{IEEE Transactions on Information Theory},
vol.~72, no.~8, pp.~5335--5355, 2026.
\href{https://doi.org/10.1109/TIT.2026.3696715}
{doi:10.1109/TIT.2026.3696715}.

\bibitem{OufkirYaoBerta2026}
A.~Oufkir, Y.~Yao, and M.~Berta,
``Exponents for classical--quantum channel simulation
in purified distance,''
\emph{IEEE Transactions on Information Theory},
vol.~72, no.~7, pp.~4537--4554, 2026.
\href{https://doi.org/10.1109/TIT.2026.3690906}
{doi:10.1109/TIT.2026.3690906}.

\bibitem{OufkirFawziBerta2026}
A.~Oufkir, O.~Fawzi, and M.~Berta,
``Optimality of meta-converse for channel simulation,''
\emph{IEEE Transactions on Information Theory},
vol.~72, no.~7, pp.~4522--4536, 2026.
\href{https://doi.org/10.1109/TIT.2026.3689356}
{doi:10.1109/TIT.2026.3689356}.

\bibitem{LiXu2026}
K.~Li and Q.~Xu,
``Completely bounded qusi-norms, their mutiplicativity,
and new additivity results of quantum channels,''
preprint, 2026.
\href{https://arxiv.org/abs/2603.16722}
{arXiv:2603.16722}.

\bibitem{MullerLennertEtAl2013}
M.~M\"uller-Lennert, F.~Dupuis, O.~Szehr, S.~Fehr,
and M.~Tomamichel,
``On quantum R\'enyi entropies: A new generalization
and some properties,''
\emph{Journal of Mathematical Physics},
vol.~54, no.~12, Art.~no.~122203, 2013.
\href{https://doi.org/10.1063/1.4838856}
{doi:10.1063/1.4838856}.

\bibitem{WildeWinterYang2014}
M.~M.~Wilde, A.~Winter, and D.~Yang,
``Strong converse for the classical capacity of
entanglement-breaking and Hadamard channels via a sandwiched
R\'enyi relative entropy,''
\emph{Communications in Mathematical Physics},
vol.~331, no.~2, pp.~593--622, 2014.
\href{https://doi.org/10.1007/s00220-014-2122-x}
{doi:10.1007/s00220-014-2122-x}.

\bibitem{FrankLieb2013}
R.~L.~Frank and E.~H.~Lieb,
``Monotonicity of a relative R\'enyi entropy,''
\emph{Journal of Mathematical Physics},
vol.~54, no.~12, Art.~no.~122201, 2013.
\href{https://doi.org/10.1063/1.4838835}
{doi:10.1063/1.4838835}.

\bibitem{FultonHarris1991}
W.~Fulton and J.~Harris,
\emph{Representation Theory: A First Course},
Graduate Texts in Mathematics, vol.~129.
New York: Springer-Verlag, 1991.
\href{https://doi.org/10.1007/978-1-4612-0979-9}
{doi:10.1007/978-1-4612-0979-9}.

\bibitem{Hayashi2017Representation}
M.~Hayashi,
\emph{Group Representation for Quantum Theory}.
Cham: Springer, 2017.
\href{https://doi.org/10.1007/978-3-319-44906-7}
{doi:10.1007/978-3-319-44906-7}.

\bibitem{Hayashi2017GroupTheoretic}
M.~Hayashi,
\emph{A Group Theoretic Approach to Quantum Information}.
Cham: Springer, 2017.
\href{https://doi.org/10.1007/978-3-319-45241-8}
{doi:10.1007/978-3-319-45241-8}.

\bibitem{DuanWinter2016}
R.~Duan and A.~Winter,
``No-signalling-assisted zero-error capacity of quantum channels
and an information theoretic interpretation of the
Lov\'asz number,''
\emph{IEEE Transactions on Information Theory},
vol.~62, no.~2, pp.~891--914, 2016.
\href{https://doi.org/10.1109/TIT.2015.2507979}
{doi:10.1109/TIT.2015.2507979}.

\bibitem{AnshuDevabathiniJain2017}
A.~Anshu, V.~K.~Devabathini, and R.~Jain,
``Quantum communication using coherent rejection sampling,''
\emph{Physical Review Letters},
vol.~119, no.~12, Art.~no.~120506, 2017.
\href{https://doi.org/10.1103/PhysRevLett.119.120506}
{doi:10.1103/PhysRevLett.119.120506}.

\bibitem{IshizakaHiroshima2008}
S. Ishizaka and T. Hiroshima,
``Asymptotic teleportation scheme as a universal programmable quantum processor,''
\textit{Physical Review Letters},
vol. 101, no. 24, Art. no. 240501, 2008.
doi:10.1103/PhysRevLett.101.240501.

\bibitem{IshizakaHiroshima2009}
S. Ishizaka and T. Hiroshima,
``Quantum teleportation scheme by selecting one of multiple output ports,''
\textit{Physical Review A},
vol. 79, no. 4, Art. no. 042306, 2009.
doi:10.1103/PhysRevA.79.042306.

\bibitem{PirandolaEtAl2019}
S. Pirandola, R. Laurenza, C. Lupo, and J. L. Pereira,
``Fundamental limits to quantum channel discrimination,''
\textit{npj Quantum Information},
vol. 5, Art. no. 50, 2019.
doi:10.1038/s41534-019-0162-y.

\bibitem{Barnum1996}
H.~Barnum, C.~M.~Caves, C.~A.~Fuchs, R.~Jozsa, and B.~Schumacher,
``Noncommuting mixed states cannot be broadcast,''
\emph{Phys. Rev. Lett.}, vol.~76, no.~15, pp.~2818--2821, 1996.
\href{https://doi.org/10.1103/PhysRevLett.76.2818}{doi:10.1103/PhysRevLett.76.2818}.

\bibitem{Harrow2005}
A.~W. Harrow,
\textit{Applications of Coherent Classical Communication
and the Schur Transform to Quantum Information Theory},
Ph.D. thesis, Massachusetts Institute of Technology, 2005.

\bibitem{OufkirYaoBerta2026Interconversion}
A.~Oufkir, Y.~Yao, and M.~Berta,
``Strong converse exponent of channel interconversion,''
\emph{Annales Henri Poincar\'e},
published online September~17, 2026.
\href{https://doi.org/10.1007/s00023-026-01758-0}
{doi:10.1007/s00023-026-01758-0}.

\bibitem{BennettEtAl1993Teleportation}
C.~H.~Bennett, G.~Brassard, C.~Cr\'epeau, R.~Jozsa,
A.~Peres, and W.~K.~Wootters,
``Teleporting an unknown quantum state via dual classical
and Einstein-Podolsky-Rosen channels,''
\emph{Physical Review Letters},
vol.~70, no.~13, pp.~1895--1899, 1993.
\href{https://doi.org/10.1103/PhysRevLett.70.1895}
{doi:10.1103/PhysRevLett.70.1895}.

\bibitem{BennettWiesner1992DenseCoding}
C.~H.~Bennett and S.~J.~Wiesner,
``Communication via one- and two-particle operators
on Einstein-Podolsky-Rosen states,''
\emph{Physical Review Letters},
vol.~69, no.~20, pp.~2881--2884, 1992.
\href{https://doi.org/10.1103/PhysRevLett.69.2881}
{doi:10.1103/PhysRevLett.69.2881}.

\bibitem{FangWangTomamichelBerta2019}
K. Fang, X. Wang, M. Tomamichel, and M. Berta,
``Quantum Channel Simulation and the Channel's Smooth Max-Information,''
\textit{IEEE Transactions on Information Theory},
vol. 66, no. 4, pp. 2129--2140, 2020.

\bibitem{KatariyaWilde2021}
V.~Katariya and M.~M.~Wilde,
``Geometric distinguishability measures limit quantum channel
estimation and discrimination,''
\emph{Quantum Information Processing},
vol.~20, Art.~no.~78, 2021.
\href{https://doi.org/10.1007/s11128-021-02992-7}
{doi:10.1007/s11128-021-02992-7}.

\bibitem{Sion1958}
M.~Sion,
``On general minimax theorems,''
\emph{Pacific Journal of Mathematics},
vol.~8, no.~1, pp.~171--176, 1958.
\href{https://doi.org/10.2140/pjm.1958.8.171}
{doi:10.2140/pjm.1958.8.171}.

\bibitem{Watrous2018}
J.~Watrous,
\emph{The Theory of Quantum Information}.
Cambridge: Cambridge University Press, 2018.
\href{https://doi.org/10.1017/9781316848142}
{doi:10.1017/9781316848142}.

\end{thebibliography}
\end{document}